\documentclass[10pt,reqno]{amsart}
\usepackage[letterpaper,textwidth=5.0in,textheight=8.2in,centering]{geometry}
\usepackage[T1]{fontenc}
\usepackage{lmodern}
\usepackage[expansion=false]{microtype}
\usepackage{amsmath,amssymb,amsthm,mathtools,booktabs,array,multirow,url,cite}
\usepackage{float,longtable}
\floatstyle{ruled}
\newfloat{algorithm}{t}{loa}
\floatname{algorithm}{Algorithm}
\newcommand{\algsetup}{\small\raggedright\setlength{\parindent}{0pt}\setlength{\parskip}{1pt}}
\newcommand{\algdata}[2]{\noindent\makebox[4.5em][l]{\textbf{#1}}#2\par}
\newcommand{\algline}[3]{\noindent\makebox[1.2em][r]{\scriptsize #1}\hspace{.8em}\hspace{#2}#3\par}
\usepackage{graphicx}
\usepackage[hidelinks,pdftitle={Algebraic constructions of subinterval trace code families},pdfauthor={Majid Nasiri Khormuji and Reza Dianat}]{hyperref}
\newtheorem{theorem}{Theorem}[section]
\newtheorem{lemma}[theorem]{Lemma}
\newtheorem{proposition}[theorem]{Proposition}
\newtheorem{corollary}[theorem]{Corollary}
\theoremstyle{definition}
\newtheorem{definition}[theorem]{Definition}
\theoremstyle{remark}

\newcommand{\F}{\mathbb F}
\newcommand{\Tr}{\operatorname{Tr}}
\newcommand{\wt}{\operatorname{wt}}
\newcommand{\rk}{\operatorname{rank}}
\newcommand{\Span}{\operatorname{span}_{\F_2}}
\newcommand{\one}{\mathbf 1}

\newcommand{\C}{\mathcal C}
\newcommand{\D}{\mathcal D}

\newcommand{\E}{\mathbb E}
\allowdisplaybreaks[1]
\makeatletter
\renewcommand{\section}{\@startsection{section}{1}{\z@}%
 {1.0\linespacing\@plus.3\linespacing}{.35\linespacing}{\normalfont\bfseries\raggedright}}
\makeatother
\title[Subinterval trace code families]{Algebraic Constructions of Subinterval\\Trace Code Families}
\author[M. Nasiri Khormuji]{Majid Nasiri Khormuji}
\author[R. Dianat]{Reza Dianat}
\thanks{Corresponding author: Majid Nasiri Khormuji.}
\makeatletter
\let\preprintauthors\@setauthors
\renewcommand{\@setauthors}{%
  \preprintauthors
  \begingroup\centering\footnotesize
  Department of Electrical Engineering, Persian Gulf University\\
  Davvas, Bushehr, Iran\par
  \smallskip
  \href{mailto:majid.n.k@ieee.org}{\texttt{majid.n.k@ieee.org}}\qquad
  \href{mailto:dianat@pgu.ac.ir}{\texttt{dianat@pgu.ac.ir}}\par
  \endgroup}
\makeatother
\begin{document}
\lefthyphenmin=3\relax
\righthyphenmin=3\relax
\raggedbottom
\begingroup
\spaceskip=2.83pt plus 1.9pt minus 0.94pt\relax
\begin{abstract}
We develop algebraic constructions of binary trace-evaluation codes and characterize their realization through consecutive rows of ordered trace bases. For inverses of quadratic almost-bent permutations, a common affine Walsh support yields exact parameters $[7q,3s+4,3q]$ and $[7(q-1),3s+3,3q-4]$ for two infinite families, where $q=2^s$ and $s\geq5$ is odd. Under almost perfect nonlinear block labelling, the extended weight distribution is independent of the admissible map space, while three dual coefficients determine the unextended distribution. In degree five, we classify 25 attainable unextended distributions for the inverse Gold permutation $y\mapsto y^{13}$. We characterize subinterval admissibility through subgroup avoidance and matrix-rank conditions and establish single-interval existence with logarithmic dimension loss in a suitably chosen primitive-power basis and constant loss in a shifted basis. Explicit certificates attain full mixed dimension at twenty degrees. Finally, a strict $[217,18,92]$ code, its $[224,19,96]$ extension and their descendants exceed documented December 2026 Grassl reference lower bounds at 37 distinct length--dimension pairs.
\end{abstract}
\endgroup
\maketitle

\section{Introduction}\label{sec:intro}
Given a length and a dimension, how can one select rows of a trace basis so that the resulting binary linear code has a large minimum distance? The minimum-distance problem is classical \cite{huff,ms}. Fixing the trace basis adds a constraint on the choice of generators. A coefficient space that gives a good distance may require many disjoint runs of rows, or may fail to be spanned by a subset of the prescribed basis.

The trace representation in \cite{tracepaper} groups the rows into constituents indexed by binary cyclotomic cosets. The subinterval construction of \cite{intervalpaper} selects consecutive rows within each constituent and varies the endpoints to optimize the low-weight spectrum. Here we ask which algebraic properties of a selection determine its minimum distance and weight distribution, and when an interval selection has those properties. We first analyze the evaluation code with an arbitrary admissible coefficient space. We then test whether that space, or one meeting the same rank condition, can be realized in the chosen basis.
Ding \cite{ding,dingdesign}, Tang, Carlet and Zhou \cite{tang}, and Wang, Zheng and Ding \cite{wang} construct and analyze linear codes through Boolean functions, defining sets, and restrictions of evaluation domains. Xiang and Song \cite{xiangsong} use a Gold-type norm function to obtain binary self-orthogonal codes with explicit weight distributions. Yang and Zhuo \cite{yangzhuo} construct Boolean functions with few-valued Walsh spectra through modified semi-direct sums and apply them to linear codes with explicitly determined distributions. Zhang and Zhu \cite{zhangzhu} construct binary cyclic families and shortened codes, proving distance optimality under their stated hypotheses.

Linearized polynomials supply spaces of maps with a prescribed minimum rank \cite{delsarte,gabidulin}, and the Walsh transforms of quadratic almost-bent functions have a well-understood structure \cite{carlet,bapic}. After a coordinate permutation, our principal evaluation family also has a generalized-concatenation description in the sense of Blokh and Zyablov \cite{blokh}. Section~\ref{sec:concat} makes this relationship explicit and identifies what follows from the ordinary component-distance bound. For the extended family with $2^a-1$ blocks of length $2^s$ in Theorem~\ref{thm:coupled}, the componentwise lower bound equals the minimum distance for odd $s\ge2a+1$ and is strictly smaller at $s=2a-1$. The same linear coefficient occurs in every block. Its Walsh support restricts how many blocks can simultaneously contribute to a low-weight word. For seven blocks, the geometry of the active labels also determines the absolute character sums, even when the signs of the individual Walsh coefficients vary. We use these two facts to obtain the boundary distances and the extended weight distribution. A separate incidence calculation describes the distributions after deletion.

Let $a,s\geq 2$ be integers, and let $A=\F_{2^a}$ and $K=\F_{2^s}$. Write $A^*$ and $K^*$ for their sets of nonzero elements. The coordinates of the unextended code are indexed by pairs $(x,y)\in A^*\times K^*$. Each $x$ identifies one of $2^a-1$ blocks, and $y$ indexes the $2^s-1$ positions within that block. To extend the code, we include the evaluation at $y=0$ in each block and adjoin the all-one generator row. For $a=3$ and $s=5$, the seven blocks thus give lengths $7\cdot31=217$ and $7\cdot32=224$, respectively.

A selection of rows in the mixed constituent restricts its trace coefficient to a binary subspace. Each coefficient defines a linear map from $A$ to $K$. Its kernel specifies the blocks on which the mixed term vanishes. On the other blocks the weight depends on Walsh coefficients. For a fixed nonzero linear coefficient and the inverse of a quadratic almost-bent permutation, all blocks use the same affine Walsh support. Its inverse image under the linear map is empty or has $2^{a-1}$ elements. This restriction is decisive at $s=2a-1$, in particular at $(a,s)=(3,5)$.

For seven blocks the assignment of labels also determines which sign patterns occur in the weight calculation. Under almost perfect nonlinear (APN) labelling, the four contributing labels cannot form an affine plane. Their character sums determine the extended weight distribution independently of the individual Walsh signs. Deleting the seven positions with $y=0$ breaks this symmetry because the weight loss depends on the label character.
\par\medskip\noindent\textit{Contributions and organization.}
Section~\ref{sec:trace} defines the ordered basis, strict selections and the more general evaluation model. The five main contributions are as follows.
\begin{enumerate}
\item \emph{Minimum distances.} Section~\ref{sec:rank} relates minimum distance to the ranks of the mixed maps and the common Walsh support. Theorem~\ref{thm:coupled} gives the exact parameters of both families. For the length-224 code, the support estimate improves the generalized-concatenation bound from 84 to the exact minimum distance 96.
\item \emph{Weight distributions.} Section~\ref{sec:enumerator} gives the extended enumerator for every admissible space of dimension $2s$ under APN labelling. A cubic trace criterion, Fano-plane incidences and the MacWilliams identities classify the 5040 labellings in a fixed length-224 embedding into five distributions. We characterize the unextended enumerator by three dual coefficients. For $G(z)=z^{12}$ in degree five, we determine all attainable values of the single remaining incidence parameter. We also determine the distance for each degree-five monomial class and the coset minima for a fixed mixed map under the stated hypotheses.
\item \emph{Block restrictions and dual codes.} Section~\ref{sec:fibers} treats restrictions to complete and partial evaluation blocks and gives minimum-distance formulas using the Fourier coefficients of the selected coordinate sets. These restrictions include a binary $[128,18,48]$ code with 496 minimum-weight codewords, whereas every 18-dimensional subcode of the extended BCH code $[128,22,48]$ specified in Section~\ref{sec:fibers} has at least 2352 such codewords. We also construct high-rate dual codes of minimum distance six and determine their low-weight multiplicities through the incidence structure of the selected block labels.
\item \emph{Subinterval realizations.} We characterize admissible subinterval selections through multiplicative subgroup avoidance and derive an equivalent matrix-rank criterion. Section~\ref{sec:interval} gives a strict single interval with dimension loss $\log_2 s+\log_2\log s+O(1)$ and a randomized construction in a shifted basis with loss three and fewer than eight trials on average. Theorem~\ref{thm:scaled}, Corollary~\ref{cor:constant} and Proposition~\ref{prop:randomshift} allow the initial power to change. They give no guarantee of a strict interval of that dimension among the original $3s$ powers. Testing all length-$2s$ intervals in a fixed basis requires $O(s^4)$ binary operations after the coordinate arrays have been formed. A proper nonzero $K$-linear space requires at least $s$ runs when spanned by selected powers. At 20 degrees, separate power bases give single intervals attaining dimension $2s$ for minimum rank two and dimension $s$ for minimum rank three.
\item \emph{Finite-length constructions.} Section~\ref{sec:finite} constructs a strict $[217,18,92]$ code and its $[224,19,96]$ extension, exceeding the respective reference lower bounds 90 and 92 in Grassl's tables \cite{grassl}. We optimize the mixed selection in the prescribed basis and determine how the unextended spectrum varies with the primitive polynomial. Shortening at one coordinate and puncturing triples whose column sums equal the shortened column gives $[214,18,90]$ and $[220,18,94]$. These two constructions account, by elementary propagation, for the six parameter triples that exceed the guarantees from both parents and both external lists.
\end{enumerate}
Table~\ref{tab:records} counts 37 distinct length--dimension pairs above the dated references. The table includes the extended parent and 36 descendants. Of these, 20 meet its elementary guarantee and 17 exceed it. Allowing the strict parent as well leaves 11 above both guarantees. Shortening, puncturing and extension need not preserve a strict subinterval representation.

The references comprise 36 direct Grassl checks and one value reported by Li, Li and Sun~\cite{kloo} for $(212,19)$. At the six pairs shared with their list our distances are smaller in four cases and equal in two. Section~\ref{sec:finite} compares all 37 pairs with elementary descendants of the reported lists of Li, Li and Sun and of Duplichan~\cite{duplichan}. These comparisons measure the guarantees of specified constructions.

Section~\ref{sec:conclusion} summarizes the results and open questions. Appendices~\ref{app:cert} and~\ref{app:checks} give the interval and computational certificates. Appendix~\ref{sec:kloo} represents the block labels of \cite{kloo} in the general trace model. Sections~\ref{supp:parent}--\ref{supp:run} give the reconstruction recipes, spectra and verification procedures.

\section{Trace Bases and Code Construction}\label{sec:trace}

\subsection{Notation and Ordered Trace-Sequence Bases}\label{sec:notation}
Unless otherwise stated, all vector spaces are over the binary field $\F_2$, and we compute ranks and dimensions over this field. The field $\F_{2^e}$ has $2^e$ elements, and $K^*=K\setminus\{0\}$ for any field $K$. For $e\geq1$, write $\Tr_e(z)=\sum_{i=0}^{e-1}z^{2^i}$ for the absolute trace on $\F_{2^e}$. For a field extension $E/K$, write $\Tr_{E/K}$ for the relative trace. We use $\wt$ for Hamming weight, $\rk$ for the dimension of the image of a linear map or matrix, and $\Span$ for binary linear span. The symbol $\one\{\mathcal P\}$ is one when the condition $\mathcal P$ holds and zero otherwise. The notation $[l:u]$ denotes all integers between $l$ and $u$, inclusive.
We use $[n,k,d]$ for a binary linear code of length $n$, dimension $k$ and minimum distance $d$. The notation $[n,k,\ge d]$ indicates a lower bound.
Let $N>1$ be odd, let $m=\operatorname{ord}_N(2)$ be the multiplicative order of 2 modulo $N$, and let $\omega$ have order $N$ in $\F_{2^m}$. A binary cyclotomic coset modulo $N$ is an orbit under multiplication by 2. Choose one representative $j$ from each such coset. Let $e_j$ be its cardinality and choose a primitive element $\beta_j$ of $\F_{2^{e_j}}$. For $0\leq i<e_j$ define
\begin{equation}\label{eq:basis}
F_{i,j}[t]=\Tr_{e_j}(\beta_j^i\omega^{jt}),\quad 0\leq t<N.
\end{equation}
Since $\omega^j$ lies in the corresponding subfield, the trace is well defined. The sequences for all $(i,j)$ form a basis of $\F_2^N$. We recall the dimension argument for the trace representation in \cite{tracepaper}.
\begin{lemma}\label{lem:basis}
If $U_j\subseteq\F_{2^{e_j}}$ is a binary coefficient space, the code
\begin{equation}\label{eq:constituents}
\left\{\left(\sum_j\Tr_{e_j}(z_j\omega^{jt})\right)_{t=0}^{N-1}:z_j\in U_j\right\}
\end{equation}
has dimension $\sum_j\dim U_j$.
\end{lemma}
\begin{proof}
Expand each trace as a polynomial in $X=\omega^t$. Its exponents are precisely the elements of the corresponding cyclotomic coset, with coefficients $z_j^{2^l}$. Distinct cosets have disjoint supports. After reduction modulo $X^N-1$ the polynomial has degree at most $N-1$. If it vanishes at all $N$ distinct roots, it is zero, forcing every $z_j=0$. This proves injectivity. Taking all $U_j=\F_{2^{e_j}}$ gives dimension $\sum_j e_j=N$; since $1,\beta_j,\ldots,\beta_j^{e_j-1}$ are a basis, \eqref{eq:basis} follows.
\end{proof}

\subsection{Subinterval Trace Codes}\label{sec:strict}
\begin{definition}[Strict subinterval trace code]\label{def:strict}
Fix the representatives, coordinate order and primitive elements in \eqref{eq:basis}. For each $j$, select a disjoint union $I_j$ of integer intervals contained in $[0:e_j-1]$, and set
\begin{equation}\label{eq:selection}
 U_j=\Span\{\beta_j^i:i\in I_j\}.
\end{equation}
The resulting code \eqref{eq:constituents} is a strict subinterval trace code. We define the \emph{number of selected intervals} as the total number of maximal runs of consecutive indices in the sets $I_j$, counted separately for each constituent. An empty selection contributes zero.
\end{definition}
In matrix form, stack the rows in \eqref{eq:basis} in the prescribed order to obtain $F_N$. If $\mathcal I$ is the set of retained row indices, the generator is $F_N[\mathcal I,:]$. Lemma~\ref{lem:basis} gives dimension $\sum_j|I_j|$. Thus the number of selected rows determines dimension, while their locations determine the coefficient spaces used in the distance calculation.
Two runs in adjacent constituents may merge when the rows are stacked. Thus the number of selected intervals bounds the number of runs in the stacked matrix from above. Throughout, we count runs within each constituent relative to its ordered basis. Any row selection can be expressed as a union of singleton intervals. The structural restriction is a bound on the number of runs. Changing the primitive element changes the ordered basis. Multiplying all basis elements of a constituent by a common nonzero scalar also gives a basis, but generally not the prescribed primitive-power basis. We call this the \emph{shifted-basis} or \emph{scaled-basis} variant, since every nonzero scalar is a power of the primitive element.

\subsection{Generalized Trace-Evaluation Codes}\label{sec:general}
For a domain $D$ contained in the $N$-point evaluation set, a binary coefficient subspace $U$ of the direct sum of all constituents, and a binary linear map $\Lambda:U\to\F_2^\ell$, define
\begin{equation}\label{eq:general}
\C(D,U,\Lambda)=\{(f_z|_D,\Lambda(z)):z\in U\},
\end{equation}
where $f_z$ is the trace polynomial in \eqref{eq:constituents}. This model admits coupling between constituents, evaluation-domain restriction, and linear auxiliary coordinates. Its dimension is $\dim U$ if the combined map is injective. Under that condition its distance is
\begin{equation}\label{eq:generalwt}
\min_{z\in U\setminus\{0\}}\big\{\wt(f_z|_D)+\wt(\Lambda(z))\big\}.
\end{equation}
Since the full trace basis spans all binary vectors, every binary linear code has a representation in \eqref{eq:general}. The constructions below restrict the coefficient spaces and the number of selected intervals.

\subsection{Composite-Field Construction}\label{sec:composite}
Let $a,s\geq2$, $\gcd(a,s)=1$, $P=2^a$, $q=2^s$, $A=\F_P$, $K=\F_q$ and $E=\F_{2^{as}}$. View $A,K$ as subfields of $E$. Since $\gcd(P-1,q-1)=1$, an element $\omega$ of order $N=(P-1)(q-1)$ parametrizes the product $A^*\times K^*$ through
\begin{equation}\label{eq:crt}
 x=\omega^{(q-1)t},\qquad y=\omega^{(P-1)t}.
\end{equation}
Let $\lambda,\mu$ be positive integers with $\gcd(\lambda,P-1)=\gcd(\mu,q-1)=1$. Set $\pi(y)=y^\mu$, including $\pi(0)=0$. Let $\Theta\subseteq E$ be a binary subspace of dimension $r$. We define the evaluation polynomial
\begin{equation}\label{eq:f}
 f_{u,v,\theta}(x,y)=\Tr_a(ux)+\Tr_s(vy)+\Tr_{as}(\theta x^\lambda\pi(y)),
\end{equation}
where $u\in A$, $v\in K$, $\theta\in\Theta$. Two principal codes are
\begin{align}
\C_0(\Theta)&=\{(f_{u,v,\theta}(x,y))_{A^*\times K^*}\},\label{eq:c0}\\
\C_1(\Theta)&=\{(f_{u,v,\theta}(x,y)+\epsilon)_{A^*\times K}:\epsilon\in\F_2\}.\label{eq:c1}
\end{align}
All coefficients in \eqref{eq:f} vary independently. For nonzero mixed space the first code uses precisely three constituents: $j_x=q-1$, $j_y=P-1$ and
\begin{equation}\label{eq:j}
 j_m\equiv(q-1)\lambda+(P-1)\mu\pmod N.
\end{equation}
Their degrees are $a,s,as$, respectively. Indeed, $j_m$ is relatively prime to $N$, and the order of 2 modulo $N$ is $as$. The other exponents have disjoint, smaller cosets. They are full in their respective subfields, whereas the mixed constituent has coefficient space $\Theta$. Thus $\C_0$ has dimension $a+s+r$ by Lemma~\ref{lem:basis}. The second code adjoins $P-1$ coordinates at $y=0$ and a constant row. If $f+\epsilon$ vanishes on $A^*\times K$, evaluation at $y=0$ implies $\Tr_a(ux)+\epsilon=0$ for all $x\ne0$, whence $u=\epsilon=0$ for $a\geq2$. Restriction to $A^*\times K^*$ then gives $v=\theta=0$. Hence
\begin{equation}\label{eq:nk}
 n_\eta=(P-1)(q-1+\eta),\quad k_\eta=a+s+r+\eta,
 \quad \eta\in\{0,1\}.
\end{equation}
The $y=0$ coordinates carry only the $x$-linear constituent and the constant bit. In particular they are not a parity extension in general.
When the two linear constituents are complete, the only row-selection problem is to choose $\Theta$ in the mixed constituent. We first determine which properties of $\Theta$ control the distance. Section~\ref{sec:interval} then tests these properties directly on the selected row indices.

\section{Code Families and Minimum-Distance Analysis}\label{sec:rank}
Two estimates enter the distance calculation. Rank controls the blocks with zero mixed coefficient. For a nonzero linear coefficient, the Walsh transform controls the remaining sum. We first bound the blocks separately and then use their common support to obtain equality at the boundary $s=2a-1$.

\subsection{Linear-Map Representation of Mixed Trace Coefficients}\label{sec:maps}
Throughout this subsection, we retain the notation and assumptions of Section~\ref{sec:composite}. In particular, $A=\F_{2^a}$, $K=\F_{2^s}$ and $E=\F_{2^{as}}$, where $\gcd(a,s)=1$. The product $x^\lambda\pi(y)$ in \eqref{eq:f} separates the small-field and large-field variables. Trace transitivity allows us to keep the first variable fixed and evaluate a single component over $K$.
For $\theta\in E$, define the binary bilinear form
\begin{equation}\label{eq:bilinear}
 B_\theta(X,Y)=\Tr_{as}(\theta XY),\quad X\in A,\ Y\in K.
\end{equation}
Let $M(\theta)$ be its $a\times s$ matrix in any fixed binary bases of $A$ and $K$. Equivalently define the map
\begin{equation}\label{eq:T}
 T_\theta(X)=\Tr_{E/K}(\theta X)\in K.
\end{equation}
Trace transitivity gives $B_\theta(X,Y)=\Tr_s(T_\theta(X)Y)$. Nondegeneracy of the trace pairing on $K$ implies $R(\theta):=\rk M(\theta)=\rk T_\theta$. The coefficient on block $x$ is $T_\theta(x^\lambda)$. As $x\mapsto x^\lambda$ permutes $A^*$, precisely $2^{a-R(\theta)}-1$ blocks have zero mixed coefficient. This count explains the role of minimum rank in the distance problem.
\begin{lemma}[Matrix-space isomorphism]\label{lem:iso}
The map $\theta\mapsto M(\theta)$ is a binary linear isomorphism from $E$ onto $\F_2^{a\times s}$. Moreover, $R(\theta)=1$ if and only if
\begin{equation}\label{eq:H}
 \theta\in H=A^*K^*,\quad |H|=(P-1)(q-1).
\end{equation}
\end{lemma}
\begin{proof}
Let $(a_i)$ and $(b_j)$ be binary bases of $A$ and $K$. Coprimality gives $[AK:\F_2]=as$, so the $as$ products $a_i b_j$ form a basis of $E$. If $M(\theta)=0$, the trace functional $z\mapsto\Tr_{as}(\theta z)$ vanishes on this basis. Hence $\theta=0$, and equality of dimensions gives surjectivity. For $c\in A^*$ and $d\in K^*$ the $q$-Frobenius permutes the binary conjugates of $cX$. Consequently
\begin{align*}
 B_{cd}(X,Y)&=\Tr_s\!\left(dY\Tr_{E/K}(cX)\right)\\
 &=\Tr_a(cX)\Tr_s(dY).
\end{align*}
Both factors are nonzero linear functionals. Conversely, a rank-one form is a product of two such functionals. The trace pairings on $A$ and $K$ represent them uniquely by some $c,d$, so injectivity gives $\theta=cd$. Finally $A^*\cap K^*=\{1\}$, which proves the order formula.
\end{proof}

\begin{lemma}[Rank-dimension bound]\label{lem:singleton}
Suppose $a\leq s$ and $R(\theta)\geq\rho$ for all nonzero $\theta\in\Theta$, where $1\leq\rho\leq a$. Then
\begin{equation}\label{eq:rankdim}
 r\leq s(a-\rho+1).
\end{equation}
If $r>s(a-\rho)$, the minimum nonzero rank is exactly $\rho$.
\end{lemma}
\begin{proof}
Project $M(\Theta)$ onto any $a-\rho+1$ rows. Two matrices with the same projection differ on at most $\rho-1$ rows. Their difference has rank below $\rho$ and must be zero. Counting the remaining entries proves \eqref{eq:rankdim}. Replacing $\rho$ by $\rho+1$ rules out a larger minimum when $r>s(a-\rho)$, with $\rho=a$ immediate. This is the rank-metric Singleton argument \cite{delsarte,gabidulin}.
\end{proof}

\subsection{Walsh Transforms and Almost-Bent Permutations}\label{sec:transforms}
Within a complete block the terms depending on $y$ are $\Tr_s(vy+b\pi(y))$, with $b=T_\theta(x^\lambda)$. The same $v$ occurs in every block. We therefore keep $v$ fixed when describing the support in the second argument.
For a permutation $\pi:K\to K$ with $\pi(0)=0$, put
\begin{equation}\label{eq:walsh}
 W_\pi(v,b)=\sum_{y\in K}(-1)^{\Tr_s(vy+b\pi(y))}.
\end{equation}
The Walsh support for fixed $v$ is the set of $b$ for which $W_\pi(v,b)\ne0$. Let $L_\pi=\max_{v\ne0,\,b\ne0}|W_\pi(v,b)|$. Since $\pi$ is a permutation, $W_\pi(0,b)=0$ for $b\ne0$, and $W_\pi(v,0)=0$ for $v\ne0$; $W_\pi(0,0)=q$. For odd $s$, a permutation is almost bent (AB) when $W_\pi(v,b)\in\{0,\pm2^{(s+1)/2}\}$ for every $v\in K$ and $b\ne0$; then $L_\pi=\sqrt{2q}$. A map is quadratic when its binary coordinate functions have algebraic degree at most two. For clarity, the APN condition on a map $F:K\to K$ is that $F(y+h)+F(y)=z$ has at most two solutions for every $h\ne0$ and every $z\in K$. The Gold permutation $\pi(y)=y^3$ is a convenient example, with an elementary proof as follows.

\begin{lemma}[Gold spectrum]\label{lem:gold}
For odd $s$, $\pi(y)=y^3$ is a permutation, and $W_\pi(v,b)\in\{0,\pm2^{(s+1)/2}\}$ for $b\ne0$. It is also APN.
\end{lemma}
\begin{proof}
The permutation property follows from $\gcd(3,2^s-1)=1$. Squaring the Walsh sum and substituting the pair $(y,y+h)$ gives
\[
 W_\pi(v,b)^2=\sum_{h\in K}(-1)^{\Tr_s(vh+bh^3)}
 \sum_{y\in K}(-1)^{\Tr_s(bhy^2+bh^2y)}.
\]
The inner sum is $q$ exactly when $(bh)^{2^{s-1}}+bh^2=0$ and is zero otherwise. For $h\ne0$, squaring this condition gives $bh+b^2h^4=0$, equivalently $h^3=b^{-1}$. There is exactly one such $h$. Thus $W_\pi^2$ equals $0$ or $2q$. For APN, expanding the derivative gives $hy^2+h^2y+h^3$; the linear part has kernel $\{0,h\}$, so any nonempty solution set has size two.
\end{proof}
For the estimate in Section~\ref{sec:rankbounds}, only the magnitude bound $L_\pi$ is needed. The location of the nonzero Walsh coefficients enters in Section~\ref{sec:coupled}. In particular the permutation $y^{13}$ used at $s=5$ has inverse $z^{12}$, a Frobenius power of the Gold cube.

\subsection{Rank-Based Minimum-Distance Bounds}\label{sec:rankbounds}
We now derive the Hamming weights of the codewords of $\C_0(\Theta)$ and $\C_1(\Theta)$ in terms of the Walsh transform introduced in Section~\ref{sec:transforms}. For fixed $x$ the signed sum over $y\in K$ is $(-1)^{\Tr_a(ux)}W_\pi(v,T_\theta(x^\lambda))$.
Define the character sum on the extended evaluation domain, excluding the constant bit, by
\begin{align}\label{eq:S}
 S(u,v,\theta)&=\sum_{x\in A^*}\!(-1)^{\Tr_a(ux)}
 W_\pi(v,T_\theta(x^\lambda)).
\end{align}
The constant bit multiplies the sum by $(-1)^\epsilon$. Since a binary word of length $n$ and weight $w$ has signed sum $n-2w$, we obtain
\begin{equation}\label{eq:wt}
 w_1(u,v,\theta,\epsilon)=\frac{(P-1)q-(-1)^\epsilon S(u,v,\theta)}{2}.
\end{equation}
At $\epsilon=0$ deleting the $y=0$ coordinates removes the values $\Tr_a(ux)$ for $x\in A^*$. A nonzero binary functional takes the value one on exactly $P/2$ of these arguments. Hence
\begin{equation}\label{eq:w0}
 w_0=w_1(u,v,\theta,0)-\frac{P}{2}\one\{u\ne0\}.
\end{equation}
In particular, attainment of the lower bound after deletion may require a nonzero choice of $u$.

\paragraph{\textit{The separate block estimate.}}
For $v=0$ only the kernel of the mixed map contributes to \eqref{eq:S}. For $v\ne0$ a first estimate bounds every block separately. The following condition makes the latter bound no larger than the former.
\begin{theorem}[Rank--Walsh distance]\label{thm:rankwalsh}
Assume $2\leq\rho\leq a-1$, $a\leq s$, and $R(\theta)\geq\rho$ for all nonzero $\theta\in\Theta$. Suppose
\begin{equation}\label{eq:walshcond}
 (P-1)L_\pi\leq (2^{a-\rho}-1)q.
\end{equation}
Set $D_\rho=(P-2^{a-\rho})q/2$. The codes \eqref{eq:c0}--\eqref{eq:c1} satisfy
\begin{equation}\label{eq:boundrho}
 d(\C_1)\geq D_\rho,\qquad d(\C_0)\geq D_\rho-P/2.
\end{equation}
If the minimum nonzero rank equals $\rho$, equality holds for $\C_1$. Equality also holds for $\C_0$ if there exists a rank-$\rho$ coefficient $\theta$ for which the set $\{x\in A^*:T_\theta(x^\lambda)=0\}$ has binary span strictly smaller than $A$. In particular the latter condition holds for $\lambda=1$ or $\rho=a-1$.
\end{theorem}
\begin{proof}
First consider $\theta\ne0$. When $v=0$, the permutation property implies that only the fibers indexed by $x$ satisfying $T_\theta(x^\lambda)=0$ contribute to \eqref{eq:S}. The power map on $A^*$ is bijective, so their number is $2^{a-R(\theta)}-1$. Consequently
\begin{equation}\label{eq:v0}
 |S(u,0,\theta)|\leq (2^{a-R(\theta)}-1)q
 \leq (2^{a-\rho}-1)q.
\end{equation}
For $v\ne0$, each fiber contributes at most $L_\pi$ in absolute value and \eqref{eq:walshcond} gives the same bound. For $\theta=0$, $v\ne0$ gives zero, and $v=0$, $u\ne0$ gives $S=-q$ by additive-character orthogonality on $A$. Since $\rho\leq a-1$, this also satisfies the bound. The all-zero coefficient triple contributes only the zero word and, in $\C_1$, the all-one word. Substitution in \eqref{eq:wt} and \eqref{eq:w0} proves \eqref{eq:boundrho}.

For equality, choose $R(\theta)=\rho$ and set $u=v=\epsilon=0$. All zero-fiber terms have positive sign, so $S=(2^{a-\rho}-1)q$ and $w_1=D_\rho$. To attain the unextended bound, let $u\ne0$ be trace-orthogonal to every member of the specified zero-fiber set, and keep $v=0$. Then the same equality holds for $S$, while \eqref{eq:w0} subtracts exactly $P/2$. Such $u$ exists by the span hypothesis. If $\lambda=1$, the zero-fiber set lies in the proper kernel of $T_\theta$; if $\rho=a-1$, it is a singleton. These suffice.
\end{proof}
\begin{corollary}[Principal parameter families]\label{cor:main}
Let $a=3$, let $s\geq7$ be odd with $3\nmid s$, and take an AB power permutation on $K$. If $s<r\leq2s$ and $\Theta$ contains no nonzero rank-one coefficient, then
\begin{equation}\label{eq:main}
 \boxed{[n_\eta,k_\eta,d_\eta]=[7(q-1+\eta),s+r+3+\eta,3q-4(1-\eta)]}
\end{equation}
for $\eta=0,1$.
\end{corollary}
\begin{proof}
By Lemma~\ref{lem:singleton}, the minimum rank is exactly two when $r>s$. For odd $s\geq7$, $7\sqrt{2q}\leq q$ since $q\geq128>98$. Apply Theorem~\ref{thm:rankwalsh} with $P=8$, $\rho=2$ and \eqref{eq:nk}. The rank-two zero-fiber set has one member, so equality holds for both codes.
\end{proof}
At $r=2s$ the dimensions are $3s+3$ and $3s+4$. At $s=5$ the separate block estimate gives $7L_\pi=56$ for an AB permutation, whereas the rank-two term is only $q=32$. It suffices to show that at most four blocks contribute, since $4L_\pi=32$. We establish this for inverses of quadratic AB permutations.

\subsection{Common Walsh Support}\label{sec:coupled}
Let $P=2^a$, $q=2^s$, $A=\F_P$, and $K=\F_q$. The weight calculation in Section~\ref{sec:rankbounds} uses the map $T_\theta$ only through its values on the block labels. We can thus work directly with maps and allow arbitrary permutations of the labels fixing zero. This also removes the coprimality assumption on $a$ and $s$ for the evaluation codes.

Assume $a\ge2$ and $s\ge2a-1$ odd. Let $\mathcal T\subseteq\operatorname{Hom}_{\F_2}(A,K)$ be a binary space of dimension $2s$ whose nonzero members have rank at least $a-1$. Let $\psi$ permute $A$ and $G$ be a quadratic AB permutation of $K$, both fixing zero. Set $\pi=G^{-1}$ and define
\begin{equation}\label{eq:mapcode}
 f(x,y)=\Tr_a(ux)+\Tr_s(vy+T(\psi(x))\pi(y))+\varepsilon.
\end{equation}
Here $u\in A$, $v\in K$, $T\in\mathcal T$, and $\varepsilon\in\F_2$ vary independently. The bit $\varepsilon$ plays the role of $\epsilon$ in \eqref{eq:c1}. Write $C^+(\mathcal T,\psi,G)$ for evaluation on $A^*\times K$, and $C^-(\mathcal T,\psi,G)$ for evaluation on $A^*\times K^*$ with $\varepsilon=0$.
For coprime degrees, $\psi(x)=x^\lambda$, $\pi(y)=y^\mu$ and $\mathcal T=\{T_\theta:\theta\in\Theta\}$, these are precisely $\C_1(\Theta)$ and $\C_0(\Theta)$, respectively. A strict realization of the latter additionally requires a selection as in Definition~\ref{def:strict}.

\par\medskip\noindent\textit{Connection to the general support-code construction.}
The extended evaluation code also admits a representation in the framework of Tang, Carlet and Zhou~\cite{tang}. Choose a binary basis $T_1,\ldots,T_{2s}$ of $\mathcal T$, put $\delta(x)=\one\{x\ne0\}$, and define on the binary input space $A\times K$
\[
 \Phi(x,y)=\bigl(\delta(x),
   (\Tr_s(T_i(\psi(x))\pi(y)))_{i=1}^{2s}\bigr).
\]
The support of its selector component $\delta$ is $A^*\times K$. Evaluating all binary linear functions of the input and all components of $\Phi$ on that support gives exactly $C^+$: the input functions give $\Tr_a(ux)+\Tr_s(vy)$, the mixed components give $T\in\mathcal T$, and $\delta$ gives the constant. This correspondence concerns the extended evaluation code. The coefficient selections, their distance and distribution analysis, and their realization in the prescribed ordered trace basis require the arguments below.
\begin{lemma}[Evaluation and rank counts]\label{lem:mapcounts}
For distinct nonzero $x_1,x_2\in A$, evaluation $T\mapsto(T(x_1),T(x_2))$ is a bijection $\mathcal T\to K^2$. Individual evaluations are onto. If $a=3$, precisely $7(q-1)$ nonzero maps have rank two, and $(q-1)(q-6)$ have rank three. For every nonzero binary functional $h:K\to\F_2$, the map $T\mapsto h\circ T$ is onto the dual of $A$.
\end{lemma}
\begin{proof}
A map in the kernel of the pair evaluation vanishes on a two-dimensional subspace, so has rank at most $a-2$. The minimum-rank assumption makes the kernel zero; equality of dimensions proves bijectivity. For $a=3$, each of seven individual evaluations has $q-1$ nonzero elements in its kernel; every rank-two map is counted once and rank-three maps are never counted. Subtract from $q^2-1$ to obtain the second count. Finally, if the image of $T\mapsto h\circ T$ were proper, some nonzero $x\in A$ would annihilate it. Surjectivity of evaluation at $x$ would then force $h=0$, a contradiction.
\end{proof}

\begin{lemma}[Common Walsh support]\label{lem:affinewalsh}
For $v\ne0$, there is an affine hyperplane $H_v\subset K$ avoiding zero such that $W_\pi(v,b)$ vanishes outside $H_v$ and has magnitude $L=2^{(s+1)/2}$ on $H_v$. For every linear $T:A\to K$, the set $T^{-1}(H_v)$ is empty or an affine hyperplane avoiding zero. Consequently at most $2^{a-1}$ fibers contribute to the character sum of \eqref{eq:mapcode}.
\end{lemma}
\begin{proof}
Put $Q_v(z)=\Tr_s(vG(z))$ and let $R_v$ be the radical of its polar form $B_v(r,z)=Q_v(r+z)+Q_v(r)+Q_v(z)$. Substituting $y=G(z)$ and grouping pairs in the square of the transform by their difference $r$ gives
\[
 W_\pi(v,b)^2=q\sum_{r\in R_v}(-1)^{Q_v(r)+\Tr_s(br)}.
\]
Indeed the inner character sum over $z$ is zero unless $B_v(r,\cdot)=0$. On $R_v$ the function $Q_v$ is linear, so each nonzero square is $q|R_v|$. Parseval ensures a nonzero value, and almost bentness gives $|R_v|=2$. Write $R_v=\{0,r_v\}$. Balance gives $W_\pi(v,0)=0$ and thus $Q_v(r_v)=1$. Consequently
\[
 H_v=\{b:h_v(b)=1\},\qquad h_v(b)=\Tr_s(br_v).
\]
The functional $h_v\circ T$ either vanishes or takes the value one exactly $P/2$ times. Relabelling by $\psi$ preserves this count.

We shall also use the APN property of $G$. Every nonzero direction $r$ belongs to the kernel of $z\mapsto G(z+r)+G(z)+G(r)$, so some nonzero component annihilates its image. Since there are exactly $q-1$ pairs $(v,r_v)$, each direction occurs once. The linear part of each derivative therefore has rank $s-1$. These facts agree with the classical quadratic Walsh theory \cite{bapic,carlet}.
\end{proof}

\subsection{Principal Code Families and Exact Parameters}\label{sec:families}
The support is common to all blocks for a fixed $v$. This is the additional information needed when the separate estimates in \eqref{eq:walshcond} fail.
\begin{theorem}[Exact coupled distance]\label{thm:coupled}
Under the hypotheses of Section~\ref{sec:coupled}, let $P=2^a$. The codes defined by \eqref{eq:mapcode} have parameters
\begin{align}
 C^+&=[(P-1)q,\,3s+a+1,\,(P/2-1)q],\label{eq:pluscoupled}\\
 C^-&=[(P-1)(q-1),\,3s+a,\,(P/2-1)q-P/2].\label{eq:minuscoupled}
\end{align}
Both distances and dimensions are exact. A strict realization by intervals of primitive powers requires a separate basis selection.
\end{theorem}
\begin{proof}
Before adding the constant, the character sum is
\[
 S=\sum_{x\in A^*}(-1)^{\Tr_a(ux)}W_\pi(v,T(\psi(x))).
\]
If $v\ne0$, Lemma~\ref{lem:affinewalsh} gives $|S|\le(P/2)L\le q$, where the last inequality is exactly $s\ge2a-1$. If $v=0$, permutation orthogonality gives $W_\pi(0,b)=q\mathbf1_{b=0}$. For $T\ne0$ its kernel has at most one nonzero point, hence $|S|\le q$. If $T=v=0$ and $u\ne0$, $S=-q$. The zero parameter triple alone gives $S=(P-1)q$.

The extended weight is $((P-1)q-(-1)^\varepsilon S)/2$. Every nonconstant word therefore has weight at least $(P/2-1)q$. Taking $T=v=0$, $u\ne0$, $\varepsilon=1$ attains this value. The same positive bound proves that the parameter map has zero kernel, giving dimension $3s+a+1$.

Removing $y=0$ changes the character sum to $S-(P-1)$ when $u=0$, and to $S+1$ otherwise. Every nonzero unextended parameter tuple consequently gives character sum at most $q+1$, yielding \eqref{eq:minuscoupled}. To attain it, choose a nonzero $T$ with $T(z_0)=0$ for a prescribed $z_0\ne0$. Such a map exists by Lemma~\ref{lem:mapcounts}; its kernel is exactly $\{0,z_0\}$. Set $v=0$, let $x_0=\psi^{-1}(z_0)$, and choose $u\ne0$ with $\Tr_a(ux_0)=0$. Then $S=q$ and the unextended sum is $q+1$. The lower bound is positive, proving injectivity and dimension $3s+a$.
\end{proof}

\paragraph{\textit{Explicit map spaces and permutations.}}
Let $\ell:A\to K$ be any binary linear injection. The space
\begin{equation}\label{eq:explicitmap}
 \mathcal T_\ell=\{z\mapsto c\ell(z)+d\ell(z)^2:c,d\in K\}
\end{equation}
has dimension $2s$ and minimum rank at least $a-1$: a nonzero polynomial $cZ+dZ^2$ has at most one nonzero root, and cannot vanish on the $2^a\ge4$ points of $\ell(A)$. This is the standard linearized-polynomial rank construction \cite{delsarte,gabidulin}. Its role here is to supply the required map space. The rank-metric Singleton argument controls the dimension of that space. The Hamming distance in Theorem~\ref{thm:coupled} also depends on the joint distribution of its block coefficients relative to $H_v$.

An explicit inverse pair for every odd $s\ge3$ is
\begin{equation}\label{eq:inversepair}
 G(z)=z^{3\cdot2^{s-3}},\qquad \pi(y)=y^{(q+7)/3}.
\end{equation}
Their exponents multiply to one modulo $q-1$. The Gold component $\Tr_s(vz^3)$ has one-dimensional polar radical: the nonzero radical equation reduces to $r^3=v^{-1}$. An invertible Frobenius substitution proves the same for $\Tr_s(vG(z))$. Thus $G$ satisfies the hypotheses. In particular, for $a=3$ the theorem yields $[7q,3s+4,3q]$ and $[7(q-1),3s+3,3q-4]$ for every odd $s\ge5$, including multiples of three in the evaluation formulation.

\subsection{Relationship to Generalized Concatenation}\label{sec:concat}
The coordinate permutation $y=G(z)$ rewrites \eqref{eq:mapcode} as
\[
 \Tr_a(ux)+\Tr_s\bigl(vG(z)+T(\psi(x))z\bigr)+\varepsilon.
\]
This is a generalized-concatenation construction \cite{blokh}. To see its component structure, put $L=2^{(s+1)/2}$ and consider the nested binary codes of length $q$ consisting, respectively, of the constant functions, the affine functions $\Tr_s(bz)+\varepsilon$, and the functions $\Tr_s(vG(z)+bz)+\varepsilon$. Their dimensions are $1$, $s+1$, and $2s+1$, and their distances are $q$, $q/2$, and $(q-L)/2$. These assertions follow from \eqref{eq:walsh} and the almost-bent property.

Across the $P-1$ blocks, the $v$-coefficients form a repetition code. The tuples $(T(\psi(x)))_{x\in A^*}$ form a binary-additive code over $K$ with $q^2$ words and symbol distance $P-2$, by Lemma~\ref{lem:mapcounts}. The constant block labels form the punctured first-order Reed--Muller code of length $P-1$ and distance $P/2-1$. For the explicit space \eqref{eq:explicitmap}, the middle outer code is a generalized Reed--Solomon code: its coordinates are $ca_x+da_x^2$, with the distinct nonzero values $a_x=\ell(\psi(x))$. A general admissible map space need not give a $K$-linear outer code.

Distinguishing the first nonzero level gives the ordinary component-distance estimate
\begin{align}\label{eq:concatbound}
 d(C^+)&\ge\min\left\{\frac{(P-1)(q-L)}2,\frac{(P-2)q}2,
                         (P/2-1)q\right\}\notag\\
 &=\min\left\{\frac{(P-1)(q-L)}2,(P/2-1)q\right\}.
\end{align}
For odd $s\ge2a+1$, this already proves the exact extended distance in Theorem~\ref{thm:coupled}, since a word with $T=v=0$, $u\ne0$, and $\varepsilon=1$ attains it. At the boundary $s=2a-1$, the common-support argument improves this estimate. In particular, at $a=3$, $s=5$, \eqref{eq:concatbound} gives 84, whereas Theorem~\ref{thm:coupled} proves 96. The improvement at the boundary follows from the common support of the component Walsh transforms.

More generally, at $s=2a-1$ we have $q=PL/2$. The difference between the exact distance and the right side of \eqref{eq:concatbound} is
\[
 (P/2-1)q-\frac{(P-1)(q-L)}2
   =\frac{(P-1)L-q}{2}=\frac{(P-2)L}{4}.
\]
The rank constraint limits the number of zero mixed coefficients. The affine support of a single quadratic component is classical~\cite{carlet,bapic}. The step in Theorem~\ref{thm:coupled} that connects them is to pull the \emph{same} hyperplane $H_v$ back through $T$ for all blocks. This replaces $P-1$ separately bounded contributions by at most $P/2$. The argument uses only binary linearity of $T$ and applies to every admissible map space, including those without a $K$-linear outer code. For $C^-$, equality after deletion also requires a suitable nonzero label character, supplied by the kernel construction in the proof.

On the boundary $s=2a-1$, the extended parameters are
\[
 [(2^a-1)2^{2a-1},\,7a-2,\,(2^{a-1}-1)2^{2a-1}].
\]
For $a=2,3,4,5$, these are, respectively,
\[
\begin{gathered}
[24,12,8],\quad [224,19,96],\\
[1920,26,896],\quad [15872,33,7680].
\end{gathered}
\] The length-24 example has the classical Golay parameters. The exact finite verification gives its self-duality and enumerator
\[
1+759z^8+2576z^{12}+759z^{16}+z^{24}.
\]

\section{Weight Distributions}\label{sec:enumerator}
We now specialize to seven blocks. The constant generator pairs each extended word with its complement. This makes absolute character sums sufficient for the extended distribution. Removing that generator and the seven zero arguments requires the signs of the sums as well.

\subsection{APN Labelling and Character Sums}\label{sec:apn}
For the character sums below and Theorem~\ref{thm:enumerator}, take $a=3$ in \eqref{eq:mapcode}. Let $\psi$ be APN. For $v\ne0$ put
\[
 F_{v,T}=\{x\in A^*:h_v(T(\psi(x)))=1\}.
\]
Call $(v,T)$ active when $F_{v,T}$ is nonempty. A line will mean an unordered triple of distinct nonzero binary vectors with sum zero.

The relation between weights and Walsh sums is classical~\cite{ding,tang}. Tang, Carlet and Zhou~\cite[Secs.~3--4]{tang} give explicit support-code distributions when the defining vectorial function is perfect nonlinear or almost bent, and for specified hyperplane subcodes. The selector component of $\Phi$ has distinct nonzero Walsh magnitudes $6q$ and $2q$, so $\Phi$ does not satisfy their perfect-nonlinear or almost-bent hypotheses. Their generic support construction contains $C^+$ as described above, but those specialized distribution formulas do not directly give its enumerator. Further punctured-code distributions appear in~\cite{wang}. Here the maximal minimum-rank-two map space and APN labelling supply an additional four-label character calculation, which determines the distribution independently of the individual Walsh signs.

\paragraph{\textit{Comparison with the general nonlinearity bound.}}
For the specific representation $\Phi$ in Section~\ref{sec:coupled}, the general support-code estimate of \cite[Sec.~3]{tang} gives a useful quantitative comparison. Write $\operatorname{nl}(\Phi)$ for the minimum Hamming distance of a nonzero component of $\Phi$ from the affine functions on the $8q$ inputs. For any component with $T\ne0$, the contribution from $x\ne0$ to each Walsh coefficient has magnitude at most $q$ by Theorem~\ref{thm:coupled} and its proof. Adding the selector changes only the sign on these blocks. The slice $x=0$ contributes at most $q$. The selector alone attains magnitude $6q$, so $\operatorname{nl}(\Phi)=(8q-6q)/2=q$. Since $8q-2q<7q$, the general lower bound is $\operatorname{nl}(\Phi)-(8q-7q)/2=q/2$. For $q=32$ this gives 16 for this representation, whereas the block calculation gives 96. This comparison concerns the stated bound for $\Phi$.

The enumerator requires a further step. For each active pair the APN condition forces the four labels to contain exactly one line. Lemma~\ref{lem:sign} then gives the same absolute character sums for every assignment of signs. This is why Theorem~\ref{thm:enumerator} is uniform over $\mathcal T,\psi,G$ under its hypotheses. For $C^-$ the signs survive, and Theorem~\ref{thm:three} identifies the three dual coefficients needed for the calculation.

\begin{lemma}[Contributing blocks]\label{lem:active}
For each $v\ne0$, precisely $7q^2/8$ maps give four contributing blocks. All other maps give none.
\end{lemma}
\begin{proof}
By Lemma~\ref{lem:mapcounts}, $h_v\circ T$ takes each of the eight values in the binary dual of $A$ exactly $q^2/8$ times. Each nonzero functional takes the value one four times, and $\psi$ permutes the labels.
\end{proof}
\begin{lemma}[Geometry of the active labels]\label{lem:activegeometry}
Each nonempty $F_{v,T}$ is affinely independent and contains exactly one line.
\end{lemma}
\begin{proof}
For an active pair, the active labels form $F=\psi^{-1}(T^{-1}(H_v))$, a four-element subset of $A^*$. It cannot be an affine plane. Otherwise its four distinct points would have sum zero, as would their four images; grouping them into pairs with the same nonzero difference would give four solutions of a derivative equation for $\psi$, contradicting APN.
The four-set $F$ spans dimension three: a two-dimensional binary space has only three nonzero points. Its unique linear dependence uses three points, since a dependence on four points would make $F$ an affine plane, and one or two distinct nonzero points cannot be dependent.
\end{proof}
\begin{lemma}[Signed character sums]\label{lem:sign}
For an active set $F$ and arbitrary signs $\sigma_x$ on $F$, the absolute values of $\sum_{x\in F}\sigma_x(-1)^{\Tr_3(ux)}$ as $u$ varies are $4,2,0$ with multiplicities $1,4,3$, respectively.
\end{lemma}
\begin{proof}
Order $F$ so that $x_1+x_2+x_3=0$ by Lemma~\ref{lem:activegeometry}. For $u\in A$, put $\chi_u(x)=(-1)^{\Tr_3(ux)}$. The restriction vectors $(\chi_u(x_i))_{i=1}^4$ are eight distinct sign patterns, each satisfying $\chi_u(x_1)\chi_u(x_2)\chi_u(x_3)=1$. They are exactly the eight patterns with this property. Changing all four signs reverses the product of the first three signs, so exactly one of the patterns $\sigma$ and $-\sigma$ is a character restriction. It follows that exactly one of the eight sums
\[
 S_u'=\sum_{x\in F}\sigma_x\chi_u(x)
\]
has absolute value four. The other absolute values are zero or two, since these sums contain four signs. Character orthogonality gives
\[
 \sum_{u\in A}(S_u')^2
 =\sum_{x,x'\in F}\sigma_x\sigma_{x'}
       \sum_{u\in A}\chi_u(x+x')=8|F|=32.
\]
The magnitude-four sum contributes 16, leaving four magnitude-two sums and three zero sums. This gives the required distribution for every possible choice of the Walsh signs.
\end{proof}
\begin{corollary}\label{cor:sign}
If $\tau$ is the product of the three signs on the line in $F$, the unique character sum of absolute value four equals $4\tau$. The sums $2$ and $-2$ occur $2-\tau$ and $2+\tau$ times.
\end{corollary}
\begin{proof}
In the sum of absolute value four, all summands have the same sign. The product of the three characters on a line equals one. Summing the eight sums over $u$ gives zero by orthogonality, fixing the remaining two counts.
\end{proof}

\subsection{Weight Distribution of the Extended Family}\label{sec:extended}
\begin{theorem}[Weight distribution under APN labelling]\label{thm:enumerator}
Let $s\ge5$ be odd, $q=2^s$, $K=\F_q$, and $A=\F_8$. Suppose $\mathcal T$ is a binary linear space of linear maps $A\to K$ with $\dim\mathcal T=2s$, every nonzero $T\in\mathcal T$ has rank at least two, $G$ is a quadratic almost-bent permutation of $K$ fixing zero, and $\psi:A\to A$ is an APN permutation fixing zero. Put
\[
 L=2^{(s+1)/2},\quad M=\frac78(q-1)q^2,\quad C_{\mathrm{out}}=56q-49,
\]
\[
 C_{\mathrm{mid}}=16q^2-112q+96+\frac{29}{4}(q-1)q^2.
\]
Let $A_w$ denote the number of codewords of Hamming weight $w$. Then the ordinary Hamming-weight enumerator $W(z)=\sum_w A_wz^w$ of $C^+(\mathcal T,\psi,G)$ is
\begin{align}\label{eq:universal}
 W(z)={}&1+z^{7q}+C_{\mathrm{out}}(z^{3q}+z^{4q})\notag\\
 &+M(z^{7q/2-2L}+z^{7q/2+2L})\notag\\
 &+4M(z^{7q/2-L}+z^{7q/2+L})+C_{\mathrm{mid}}z^{7q/2}.
\end{align}
Coincident exponents are merged. The enumerator is independent of the particular $\mathcal T$, $\psi$, and $G$ under these hypotheses.
\end{theorem}
\begin{proof}
Normalize the four nonzero Walsh values of each active pair by dividing by $L$. By Lemma~\ref{lem:active} there are $M$ active pairs. Lemma~\ref{lem:sign} gives their character magnitudes independently of the signs.
Adjoining $\varepsilon$ pairs every weight with its complement. Each active pair $(v,T)$ therefore contributes one word at each weight $7q/2\pm2L$, four at each weight $7q/2\pm L$, and six at $7q/2$. The inactive pairs contribute $2(q-1)q^2$ central words in total.

When $v=0$, the $7(q-1)$ rank-two maps each have one nonzero kernel label. Their eight $u$ values and the complementary bit give eight words at each of $3q$ and $4q$. The zero map with $u\ne0$ contributes seven at each, giving $C_{\mathrm{out}}$. Each of the $(q-1)(q-6)$ rank-three maps contributes sixteen central words. Together with the $v\ne0$ contribution this gives
\[
 16(q-1)(q-6)+6M+2(q-1)q^2=C_{\mathrm{mid}}.
\]
The zero map with $u=v=0$ gives the zero and all-one words. This proves \eqref{eq:universal}. The coefficient sum is $16q^3=2^{3s+4}$.
\end{proof}

\paragraph{Degrees five and seven.}
At $s=5$, \eqref{eq:universal} becomes
\begin{equation}\label{eq:spec224}
1+29519(z^{96}+z^{128})+111104(z^{104}+z^{120})+243040z^{112}+z^{224}.
\end{equation}
At $s=7$ it becomes
\begin{align}
1&+7119(z^{384}+z^{512})+1820672(z^{416}+z^{480})\notag\\
 &+7282688(z^{432}+z^{464})+15333472z^{448}+z^{896}.\label{eq:spec896}
\end{align}
Complete enumerations at lengths 224 and 896, over $2^{19}$ and $2^{25}$ codewords respectively, agree with these formulas. For $s\ge7$ the expression has nine distinct weights including zero, hence eight nonzero weights. Equal extended spectra do not imply equivalent codes, nor do they determine the spectrum after deleting the $y=0$ coordinates and removing the constant generator.

\paragraph{\textit{Minimum-weight multiplicities under a Walsh bound.}}
\begin{proposition}\label{prop:minlayer}
Use the domains of \eqref{eq:mapcode} with $a=3$, a dimension-$2s$ minimum-rank-two map space and any permutations $\psi,\pi$ fixing zero. Here $\pi$ need only satisfy $7L_\pi<q$. Then
\[
 A_{3q}(C^+)=56q-49,\qquad A_{3q-4}(C^-)=21(q-1).
\]
\end{proposition}
\begin{proof}
For $v\ne0$, $|S|\le7L_\pi<q$, so such words cannot attain either minimum even after removal of at most four ones. For $v=0$, rank-three maps give $S=0$, and rank-two maps give $S=q(-1)^{\Tr_3(ux_0)}$ at the unique nonzero label $x_0$ satisfying $T(\psi(x_0))=0$. Each of the $7(q-1)$ rank-two maps supplies eight extended minimum words and three unextended minimum words. The choices $T=v=0$, $u\ne0$, and $\varepsilon=1$ add seven extended minimum words. This gives the formulas.
\end{proof}
This proposition allows more general Walsh spectra than Theorem~\ref{thm:enumerator} and determines only the minimum-weight multiplicities. For examples illustrating the decoding-performance implications of low-weight spectral optimization, see our conference paper~\cite{intervalpaper}.

\subsection{Classification of Extended Weight Distributions}\label{sec:labels}
Fix $K=\F_2[X]/(X^5+X^2+1)$, $\ell$ mapping the three polynomial coordinates of $\F_8$ to the first three of $K$, $\mathcal T=\mathcal T_\ell$, and $G(z)=z^{12}$. Let $\psi$ vary over all permutations of $A^*$, extended by $\psi(0)=0$.
Here polynomial bits are ordered from the constant term, with modulus $X^3+X+1$ for $\F_8$. Changing the binary coordinates merely reindexes the permutations and linear characters when the embedding is transported accordingly.

\begin{lemma}[Cubic count and trace criterion]\label{lem:cubic}
Let $K$ have order $q=2^s$ with $s$ odd. Let $D=\{a_0,a_1,a_2,a_3\}$ consist of four distinct nonzero points in a binary three-space of $K$. Write $N(D)$ for the number of tuples in $K^4$ satisfying
\[
 \sum_i a_i z_i=\sum_i a_i^2z_i=\sum_i z_i^3=0.
\]
If $D$ is affinely independent then $N(D)=q$. Otherwise set
\[
 r_i=a_j a_k(a_j+a_k)\quad(\{i,j,k\}=\{0,1,2\}),\qquad
 \Delta=r_0+r_1+r_2,\quad
 \gamma_D=\frac{r_0^3+r_1^3+r_2^3}{\Delta^3}.
\]
Then $N(D)=3q-2$ if $\Tr_s(\gamma_D)=0$ and $N(D)=q$ otherwise.
\end{lemma}
\begin{proof}
Any two columns of the linear checks have nonzero determinant. Their common kernel therefore has dimension two over $K$. If $D$ is affinely independent it contains a line, say the first three points. The vector $(1,1,1,0)$ and any independent kernel vector $b$ span the kernel. In the combination $t(1,1,1,0)+u b$ the cubic equation becomes
\[
 (t+u B)^3=u^3(B^3+\textstyle\sum_{i=0}^3 b_i^3),\qquad B=b_0+b_1+b_2 .
\]
The cube permutes $K$, giving one $t$ for each $u$.

For a plane, a kernel basis consists of the all-one vector and $(r_0,r_1,r_2,0)$ by the minor formula. Here $\Delta=(a_0+a_1)(a_1+a_2)(a_2+a_0)\ne0$. In the corresponding coordinates $t,u$ the cubic becomes
\[
 u\left(\Delta t^2+u\Delta^2 t+u^2\textstyle\sum_{i=0}^2 r_i^3\right)=0.
\]
There are $q$ solutions for $u=0$. For each $u\ne0$ the equation for $w=t/(u\Delta)$ is $w^2+w=\gamma_D$. The map $w\mapsto w^2+w$ has kernel of size two and image equal to the trace-zero space, proving the count.
\end{proof}
\begin{proposition}[Classification of the block labellings]\label{prop:classify}
For the fixed embedding, map space and permutation $G$ specified above, the $5040$ choices of $\psi$ give exactly five spectra, namely
\begin{align}
W_b(z)={}&1+(29519+496b)(z^{96}+z^{128})\notag\\
 &+(111104-1984b)(z^{104}+z^{120})\notag\\
 &+(243040+2976b)z^{112}+z^{224},\quad 0\le b\le4.\label{eq:classes}
\end{align}
The numbers of permutations for $b=0,1,2,3,4$ are $2352,1848,504,168,168$. The APN choice $\psi(x)=x^3$ attains $b=0$, and therefore minimizes $A_{96}$ in this specified class. APN is sufficient but not necessary.
\end{proposition}
\begin{proof}
For any four active labels, their character sums are even and bounded by four; the distance theorem and complement symmetry imply that the weight support is contained in $\{0,96,104,112,120,128,224\}$. The code has dual distance at least four: its columns are nonzero and distinct, and the constant row excludes odd dual weights. The coefficient equations distinguish distinct columns even within a fiber.

A dual word of weight four cannot have just one repeated label pair: the $u$ checks would force the other two labels equal. For two pairs, the two coefficient equations have nonsingular determinant for distinct nonzero labels and force equal $\pi(y)$ values within each pair, impossible for distinct coordinates. If all four labels coincide, the $v$ and mixed checks contradict the APN property of $\pi$. Indeed, $G(z)=z^{12}=(z^3)^4$ is the composition of the Gold permutation with an invertible Frobenius map, and the APN property is preserved by this composition and by taking the inverse of a permutation. Thus the four labels are distinct and form one of seven affine planes of $A^*$.

For each image four-set $\{a_0,a_1,a_2,a_3\}\subset\{1,\ldots,7\}\subset K$, put $z_i=\pi(y_i)$. The checks reduce to
\[
 \sum_i a_i z_i=\sum_i a_i^2z_i=\sum_i z_i^3=0.
\]
Lemma~\ref{lem:cubic} gives 32 solutions for each of the 28 nonplanes. For the seven planes, with the elements listed in increasing polynomial-bit order, the trace calculation is
\begin{center}\small
\begin{tabular}{lrrrrrrr}\toprule
$D$ (digits)&1247&1256&1346&1357&2345&2367&4567\\
$\gamma_D$&28&3&15&15&21&22&25\\
$\Tr_5(\gamma_D)$&1&1&0&0&1&0&0\\
$N(D)$&32&32&94&94&32&94&94\\\bottomrule
\end{tabular}
\end{center}
Thus the exceptional images are
\[
 \{1,3,4,6\},\ \{1,3,5,7\},\ \{2,3,6,7\},\ \{4,5,6,7\}.
\]
If $b$ plane images are exceptional, the dual multiplicity is $A_4^\perp=224+62b$. The zeroth and second moments and the fourth MacWilliams relation on the stated seven-weight support give
\[
 A_{96}=27727+8A_4^\perp,\quad A_{104}=118272-32A_4^\perp,
\]
\[
 A_{112}=232288+48A_4^\perp.
\]
The complements of the exceptional images are four lines in the standard Fano system. There are $7!/168=30$ labelled systems since the automorphisms are exactly the invertible binary linear maps. A line lies in six systems by symmetry, and a pair intersecting in one point lies in two (there are $7\cdot15\cdot3$ such pairs). Among the four triples of exceptional lines one is concurrent and admits two completions, the others form triangles and determine their system uniquely. Indeed for a pencil the remaining four points must supply one point from each of three pairs on every further line, with either parity choice. For a triangle the three intersections are a basis and the remaining labels are forced by their sums. All four lines occur together only in the standard system. Thus the sums of $\binom bj$ over systems for $j=0,\ldots,4$ are $30,24,12,5,1$. Inversion gives $14,11,3,1,1$, each multiplied by 168 for permutations. The supplied script independently checks all four-sets and permutations. An independent implementation constructs and enumerates a representative of each spectrum, and checks $A_4^\perp$ by collisions of binary sums of generator-column pairs. The classification concerns only this fixed embedding.

For $b=0,1,2,3,4$, respectively, witness permutations in the order $\psi(1),\ldots,\psi(7)$ are
\[
 1243576,\qquad 1234657,\qquad 1234576,\qquad 1234765,\qquad 1234567.
\]
Digits denote polynomial-bit labels. The five class counts sum to $5040$. Section~\ref{supp:perm} specifies two ways of checking the spectra.
\end{proof}
The linear labelling has $A_{96}=31503$, whereas the APN labelling has $29519$: a reduction of 1984, or approximately $6.30\%$, at unchanged $(n,k,d)$. The different weight distributions prove that these two codes are inequivalent under coordinate permutations.

\subsection{Weight Distribution of the Unextended Family}\label{sec:unextended}
Return to the hypotheses of Theorem~\ref{thm:enumerator}. From here on, $D$ denotes the code on all seven complete blocks with $\varepsilon=0$, and $B$ denotes the subcode of $C^-$ with $u=0$. Equivalently, restrict $D$ to $u=0$ and delete its seven zero arguments to obtain $B$. Put
\[
 \nu=A_3((C^-)^\perp),\quad \eta=A_3(B^\perp),\quad \xi=A_4(B^\perp).
\]
Here $\eta$ denotes a dual coefficient within this calculation. The constants $M,L$ retain their values from Theorem~\ref{thm:enumerator}. Put $h=7q/2$, $R=7(q-1)$, $J=(q-1)(q-6)$ and $I=M/7$.
\begin{lemma}[Deletion of the zero arguments]\label{lem:delete}
\[
 W_{C^-}(Z)=W_B(Z)+Z^{-4}(W_D(Z)-W_B(Z)).
\]
\end{lemma}
\begin{proof}
The messages with $u=0$ have zero entries at all deleted positions. Every other message loses four ones by \eqref{eq:w0}. Both parameterizations are injective by Theorem~\ref{thm:coupled}.
\end{proof}
In binary label coordinates identify a map with its three basis values in $K^3$ and put $P_0=\mathcal T^\perp$ for the trace dot product. Each nonzero $p\in P_0$ has three independent entries. Otherwise a binary basis change would reduce its check to two evaluations, contradicting Lemma~\ref{lem:mapcounts}. Thus a column relation of $B$, with $z_i=\pi(y_i)$, requires
\[
 \sum_i\psi(x_i)\otimes z_i\in P_0,\qquad \sum_iG(z_i)=0,
\]
where $a\otimes z=(a_1z,a_2z,a_3z)$ for $a=(a_1,a_2,a_3)$ in binary coordinates. In particular columns are distinct and nonzero. For $C^-$ one also needs $\sum x_i=0$.
\begin{lemma}[Signed imbalance]\label{lem:imb}
The sum of the line products in Corollary~\ref{cor:sign} over active pairs is $E_3=q^3\nu/L^3$. The enumerator $W_D$ starts with
\[
 1+4R Z^{3q}+(4R+7)Z^{4q}+8(I+J)Z^h .
\]
At the five weights $h+iL$, $i=-2,-1,0,1,2$, add respectively
\[
 ((M+E_3)/2,\,2M-E_3,\,3M,\,2M+E_3,\,(M-E_3)/2).
\]
\end{lemma}
\begin{proof}
For each active pair the sign of the unique sum of magnitude four in Corollary~\ref{cor:sign} is the product of the signs on its unique line (a zero-sum triple). Summing the eight signed sums gives zero, fixing the imbalance at magnitude two. Fix an unordered line $\ell=\{x_1,x_2,x_3\}$ in $A^*$ and write $a_i=\psi(x_i)$. Let $N_\ell$ count triples $(z_1,z_2,z_3)\in K^3$ satisfying
\[
 \sum_i G(z_i)=0,\qquad \sum_i a_i\otimes z_i\in P_0 .
\]
Put $W_i=W_\pi(v,T(a_i))$. On expanding the three factors and substituting $y_i=G(z_i)$, the sum over $v$ gives $q$ precisely when the first check holds. The sum over $T\in\mathcal T$ gives $|\mathcal T|=q^2$ precisely when the second holds. Both sums vanish otherwise. Hence
\[
 \sum_{v\in K}\sum_{T\in\mathcal T}W_1W_2W_3=q^3N_\ell .
\]
The $a_i$ form a binary basis by the APN property of $\psi$. At $v=0$ all three transforms can be nonzero only for $T=0$, which contributes $q^3$. In the tensor check the zero tensor corresponds only to the all-zero tuple. A nonzero tensor in $P_0$ has rank three, so all three $z_i$ are nonzero. The surviving $N_\ell-1$ tuples correspond bijectively to weight-three dual supports on the three specified labels. Every weight-three dual support uses distinct labels forming a line, since their sum is zero. Fixing the order within each line counts every support once.

For $v\ne0$ the product vanishes unless the line is contained in the active set. Each active set has exactly one such line. Dividing by $L^3$ and summing over the seven lines gives
\[
 E_3=L^{-3}\sum_\ell q^3(N_\ell-1)=q^3\nu/L^3 .
\]
Corollary~\ref{cor:sign} gives the five active counts. Each inactive pair contributes eight central words. At $v=0$ the rank-two maps contribute $4R$ words at each of $3q,4q$, and the rank-three maps give $8J$ central words. The zero map adds the zero word and seven words of weight $4q$.
\end{proof}
\begin{lemma}[Closed forms for the subcode]\label{lem:bclosed}
The enumerator $W_B$ starts with $1+RZ^{3q}$. At $h\mp jL$ add $(P_j\pm Q_j)/2$ for $j=1,2$, and at $h$ add $q^3-1-R-P_1-P_2$, where
\begin{align*}
 P_2&=q[7(q-1)(q-10)+14\eta+2\xi]/64,\\
 Q_2&=qL[14(q-1)+\eta]/32,\\
 P_1&=q[7(q-1)(q+22)-14\eta-2\xi]/16,\\
 Q_1&=qL[14(q-1)-\eta]/16 .
\end{align*}
Contributions at equal weights are added.
\end{lemma}
\begin{proof}
For $v=0$ the zero map and the rank-two maps contribute $1+RZ^{3q}$. Rank-three maps give weight $h$. For $v\ne0$ each signed sum is zero or a sum of four signs times $L$. Thus the residual weights are $h+iL$ with $-2\le i\le2$.
For $n=7(q-1)$ let $K_j(w)$ be the coefficient of $t^j$ in $(1+t)^{n-w}(1-t)^w$. By MacWilliams duality \cite{ms}, the five equations for the remaining coefficients $b_i$ are
\[
 \sum_{i=-2}^2 b_i K_j(h+iL)
 =q^3 c_j-K_j(0)-R K_j(3q),
 \quad (c_0,\ldots,c_4)=(1,0,0,\eta,\xi).
\]
The polynomial degrees $0,\ldots,4$ give an invertible evaluation matrix. Substitution using $L^2=2q$ gives the displayed solution.
\end{proof}
\begin{theorem}[Weight-distribution characterization]\label{thm:three}
Under the hypotheses of Theorem~\ref{thm:enumerator}, the three dual coefficients $\nu,\eta,\xi$ determine the complete weight distribution of $C^-$.
\end{theorem}
\begin{proof}
Substitute the enumerators of Lemmas~\ref{lem:imb} and \ref{lem:bclosed} in Lemma~\ref{lem:delete}. Only $\nu$ enters $W_D$, and only $\eta,\xi$ enter $W_B$.
\end{proof}
\begin{proposition}[Irredundancy]\label{prop:irred}
No proper subset of these three coefficients suffices in every degree.
\end{proposition}
\begin{proof}
The following four degree-seven examples differ from the first in one dual coefficient at a time. Use polynomial bits in $A$ and $K$ with moduli $X^3+X+1$ and $X^7+X+1$, respectively, and put $\alpha=X\bmod (X^7+X+1)$. Take $G(z)=z^3$. Write $a=(a_0,a_1,a_2)$ for the bits of $x^3$ in $A$, interchanging the first two bits only in the second example. For the binary automorphism $F$ of $K$ given by the ordered basis images below, put $t=F^{-1}(z)$. Use the columns
\[
 \bigl(x,z^3,(a_1+\alpha a_0)t,(a_2+\alpha^2a_0)t\bigr),
 \qquad (x,z)\in A^*\times K^*.
\]
The two mixed coefficients define a projection of $K^3$ with kernel $K(1,\alpha,\alpha^2)$. Two independent binary labels span a $K$-plane with a nonzero binary normal, so that plane misses the kernel away from zero. Thus evaluation at the two labels is bijective. Applying the trace adjoint of $F^{-1}$ to the mixed map outputs preserves this property. Both labellings are APN since $x^3$ is APN and the bit interchange is invertible and linear.

\begin{center}\small
\begin{tabular}{lcr}\toprule
Basis images of $F$ & $(\nu,\eta,\xi)$ & $A_{412}(C^-)$\\\midrule
$(1,2,38,8,16,34,64)$ & $(4,23,10546)$ &727412\\
$(1,2,38,8,16,34,64)$ & $(6,23,10546)$ &727924\\
$(1,2,4,8,18,32,68)$ & $(4,25,10546)$ &727320\\
$(1,66,4,8,16,48,64)$ & $(4,23,10556)$ &727392\\\bottomrule
\end{tabular}
\end{center}
To compute $\nu$, count unordered pairs of columns whose sum is a column and divide by three. Delete the $x$ components and repeat for $\eta$. If $m_r$ counts pairs of the latter columns with sum $r$, then $\xi=\sum_r\binom{m_r}{2}/3$ since every zero-sum four-set has three pairings. The columns in either calculation are distinct and nonzero. The program \path{evidence/Unextended_Closed_Forms/check.py} at the package root performs these counts and enumerates the spectra independently. The four distinct values at weight 412 show that none of the three inputs can be discarded.
\end{proof}

\subsection{Degree-Five Weight-Distribution Classification}\label{sec:degreefive}
Retain the assumptions of Theorem~\ref{thm:enumerator} and set $s=5$. We first determine $W_B$ for all the permitted quadratic almost-bent permutations $G$. The subsequent classification of attainable values of $\nu$ fixes $G(z)=z^{12}$.
\begin{proposition}\label{prop:bdual}
For $s=5$ the spectrum of $B$ is independent of the admissible space and labelling. In increasing weight order it is
\[
\begin{array}{c|rrrrrr}
w&0&96&104&112&120&128\\ \hline
A_w&1&4588&9672&14632&3224&651 .
\end{array}
\]
The dual coefficients are $A_3(B^\perp)=31$ and $A_4(B^\perp)=2418$.
\end{proposition}
\begin{proof}
For a binary three-space $U\le K$ the seven images $G(U^*)$, where $U^*=U\setminus\{0\}$, span $K$. Indeed a nonzero component vanishing on $U$ would have $U$ totally isotropic for its rank-four polar form. Passing to the symplectic quotient shows that $U$ contains the radical, on whose nonzero vector the component is one by balance. This is impossible. The two-dimensional relation space contains the all-one relation by quadraticity. The other two nonzero relations are complementary of sizes three and four since images are distinct and nonzero. The unique triple is independent before applying $G$, by APN. Thus for each $p\ne0$ in $P_0$, the space $U$ spanned by its entries has a unique unordered basis with image sum zero. Expanding $p$ in that basis gives a unique unordered triple $\ell_p$ of independent image labels. It contributes one to $\nu$ exactly when it is the image of a line.

For completeness we compute $B$ by sign moments. Let $K'_j$ sum the elementary symmetric function of degree $j$ of the four active signs over all active pairs. For $j>0$, summing over all $j$-subsets of image labels of binary rank $r'$ gives, per subset,
\[
 (q^3N-q^2q^{j-r'})/L^j,
\]
by the same orthogonality calculation, where $N$ counts the tensor and $G$-sum checks for $B$ preceding Lemma~\ref{lem:imb} with zeros allowed. For one or two labels only zero contributes. For three dependent labels the three arguments must coincide and hence vanish, giving zero net contribution. For independent labels the zero solution cancels and the preceding basis count applies once per nonzero tensor.

Among four-sets, those containing a line have arguments $(a+t,b+t,t,c)$ for each fixed tensor in suitable coordinates. Their image sum is $G(t+a+b)$ plus a constant by quadraticity. One solution per tensor cancels the subtraction. On an affine plane the arguments are $(a+t,b+t,c+t,t)$. The zero tensor cancels the subtraction. For a nonzero tensor set $S=a+b+c$. With $B_G(x,y)=G(x+y)+G(x)+G(y)$ the polar form the equation becomes
\[
 G(t+S)+G(t)=B_G(a+S,b+S).
\]
As the plane varies, $S$ runs over $U^*$ by contraction with the seven nonzero label functionals. The derivative has an affine hyperplane image missing zero and has two preimages there. Its linear part has a unique nonzero annihilating component, whose radical is spanned by $S$. Thus the test for two solutions is that this component's polar form be nonzero on $U$, since $S,a+S,b+S$ form a basis. Exactly three nonzero components vanish on the polar image of $U$. Indeed the induced map on $\bigwedge^2 U$ is injective since every nonzero bivector in dimension three is decomposable and APN excludes zero on independent pairs. Each of the three radicals lies in $U$ by isotropy and they are distinct by derivative uniqueness. Hence four planes contribute twice per nonzero tensor.

There are seven singleton sets and $21$ pairs. For either size each subset contributes $(q^3-q^2)/L^j$. At size three the independent subsets together contribute once for each of the $31$ nonzero tensors. At size four only the affine planes remain, with four successful directions and two solutions per direction for each nonzero tensor. Substitution of $q=32$ and $L=8$ gives
\begin{align*}
 K'_0&=M=27776, & K'_1&=7(q^3-q^2)/L=27776,\\
 K'_2&=21(q^3-q^2)/L^2=10416, & K'_3&=31q^3/L^3=1984,\\
 K'_4&=31\cdot4\cdot2q^3/L^4=1984.
\end{align*}
Thus $(K'_0,\ldots,K'_4)=(27776,27776,10416,1984,1984)$. The polynomial counting pairs by number of positive signs is
\[
 2^{-4}\sum_{j=0}^4 K'_j(X-1)^j(X+1)^{4-j},
\]
by multiplying the four sign indicators. Its coefficients are $651,3224,9858,9672,4371$ in ascending degree. A term of degree $i$ gives weight $h-(i-2)L$. Adding the inactive and $v=0$ contributions proves the result.
Applying the length-217 MacWilliams identity to these six coefficients gives the order-three and order-four sums $31\cdot 2^{15}$ and $2418\cdot 2^{15}$, respectively. Division by $|B|=2^{15}$ proves the two dual counts.
\end{proof}
\begin{theorem}[Degree-five enumerator]\label{thm:inc}
For $s=5$ we have $0\le\nu\le31$. At weights $92,96,\ldots,128$ in steps of four, the multiplicities of $C^-$ are
\[
\begin{gathered}
10168+32\nu,\quad4588,\quad45880-64\nu,\quad9672,\quad106888,\\
14632,\quad52328+64\nu,\quad3224,\quad14112-32\nu,\quad651.
\end{gathered}
\]
The only other word is zero.
\end{theorem}
\begin{proof}
Each nonzero tensor contributes at most one triple by the basis argument in Proposition~\ref{prop:bdual}. The formula follows from Theorem~\ref{thm:three} with $(\eta,\xi)=(31,2418)$.
\end{proof}

\paragraph{\textit{Attainable incidence counts.}}
\begin{theorem}[Rigidity of the weight-three dual coefficient]\label{thm:gap}
For $s=5$ and $G(z)=z^{12}$, over the admissible map spaces and APN labellings of Theorem~\ref{thm:enumerator}, the possible values of $\nu$ are $0,\ldots,23$ and $31$. Equality at 31 forces $P_0$ to be a $K$-line.
\end{theorem}
\begin{proof}
The finite checks in this proof use \path{Incidence_Gap_947/short.py}. Paths to these certificates are relative to \path{evidence/} in the accompanying supplement (Appendix~\ref{app:checks}). The images under $\psi$ of the seven lines form one of eight Fano systems disjoint from the standard system. Indeed a shared line or its complementary plane violates APN, and these exhaust the zero-sum four-sets including those through zero. Enumeration of the permutations gives all eight systems.

Fix an image system $\mathcal F$. A nonzero tensor $p\in P_0$ is \emph{nonincident} if $\ell_p\notin\mathcal F$. The \emph{defect} of a subspace is the number of its nonincident tensors. Write $m=31-\nu$ for the defect of $P_0$.

Suppose $m\le7$. The mean defect of a hyperplane in the binary five-space $P_0$ is $15m/31$, so some hyperplane has defect at most three. If every hyperplane has defect at least three, then $m=7$. For each binary functional on $P_0$, let $w$ count the nonincident tensors on which it takes the value one. Summing over all 32 functionals gives $\sum w=112$ and $\sum w^2=448$ by pairwise independence. Since $w\le4$, equality in $\sum w^2\le4\sum w$ forces every $w$ to be zero or four. Exactly four functionals annihilate all seven nonincident tensors. The span of the seven tensors therefore has dimension three, and the seven tensors exhaust its nonzero elements. Thus we may choose a hyperplane $W$ with either at most two nonincident tensors or exactly three collinear nonincident tensors.

Let $K=\F_2[\alpha]$ with $\alpha^5+\alpha^2+1=0$, as in Section~\ref{sec:labels}, and let $e=(1,\alpha,\alpha^2)^{\mathsf T}$. Write tensors as columns. The normalizing transformations are
\[
 g(p)=wA_0 p^{2^j},\qquad
 w\in K^*,\quad A_0\in\mathrm{GL}(3,2),\quad 0\le j<5 ,
\]
with componentwise powers. On a marked image system $\mathcal F$ apply $A_0$ to each label. Indeed a summand $a\otimes z$ becomes $(A_0a)\otimes(wz^{2^j})$, preserving the cubic zero-sum test since $G(z)=z^{12}=(z^3)^4$. Incidence and rank are therefore preserved. Listing the $31\cdot168\cdot5=26040$ images of $e$ gives distinct triples, exhausting the $(32-1)(32-2)(32-4)$ independent triples. Store the inverse at each image $p$ as $g_p$, so that $g_p(p)=e$.

Normalize an incident point of $W$ to $e$. Of the eight systems, two contain $\ell_e$. To remove dependence on the point chosen, use the lexicographically least pair
\[
 \min_{\substack{p\in W\setminus\{0\}\\\ell_p\in\mathcal F}}
 \bigl(\operatorname{index}(g_p\mathcal F),\
          \operatorname{sort}(g_p W)\bigr).
\]
Here the index orders the two systems by their sorted triple masks. Encode $(a,b,c)$ by $a+32b+1024c$ in polynomial bits, and a label triple $D'$ by $\sum_{i\in D'}2^i$. Regularity implies that this key is constant on an orbit. Equal keys also exhibit an explicit transformation between the marked spaces.

The seven nonzero classes of $W/\langle e\rangle$ are pairs $\{x,x+e\}$. At least four are entirely incident and hence span the quotient, since a binary plane has only three nonzero vectors. Choose three as a basis. Their pairwise sums are distinct classes, so at least one sum class contains at most one nonincident tensor. Order the basis to make this the first sum. This proves the completeness of the filter in Algorithm~\ref{alg:gap}. Addition of class representatives below is binary addition followed by selection of the smaller representative. Reject a class if either tensor has dependent entries. For every other class define its cost as the number of nonincident tensors it contains.

\begin{algorithm}[htbp]
\caption{Normalized four-spaces and admissible extensions}\label{alg:gap}
\algsetup
\algdata{Input}{The eight image systems and the inverse table $p\mapsto g_p$.}
\algdata{Output}{Canonical marked four-spaces and extension defects.}
\algline{1}{0pt}{Initialize an empty set of keys.}
\algline{2}{0pt}{\textbf{for} each system $\mathcal F$ containing $\ell_e$ \textbf{do}}
\algline{3}{1em}{List all valid nonzero classes of $K^3/\langle e\rangle$ of cost zero.}
\algline{4}{1em}{\textbf{for} independent ordered triples $x,y,z$ from this list \textbf{do}}
\algline{5}{2em}{Form $x+y,x+z,y+z,x+y+z$. Reject any invalid class.}
\algline{6}{2em}{Skip if the first cost exceeds one or the sum exceeds three.}
\algline{7}{2em}{Lift the seven classes and adjoin $0,e$ to form $W$.}
\algline{8}{2em}{If $W$ has defect three, require its nonincident tensors to sum to zero.}
\algline{9}{2em}{Insert the least key of $(W,\mathcal F)$ into the set.}
\algline{10}{1em}{\textbf{end for}}
\algline{11}{0pt}{\textbf{end for}}
\algline{12}{0pt}{\textbf{for} each distinct key, recover $(W,\mathcal F)$ and its defect $r$.}
\algline{13}{1em}{Choose the least $a\in K$ absent from the first projection of $W$.}
\algline{14}{1em}{\textbf{for} $(b,c)\in K^2$ form $V=(a,b,c)+W$.}
\algline{15}{2em}{Skip if any tensor of $V$ has dependent entries.}
\algline{16}{2em}{Record $r$ and the number of nonincident tensors in $V$.}
\algline{17}{2em}{For zero total defect test whether $W\cup V=Ke$.}
\algline{18}{1em}{\textbf{end for}}
\algline{19}{0pt}{\textbf{end for}}
\end{algorithm}

Projection onto the first coordinate is injective on every admissible space, since a nonzero tensor with a zero entry cannot have rank three. On a five-dimensional admissible extension the projection is bijective onto $K$. Thus the chosen first entry uniquely specifies one vector of each extension. Testing $32^2$ vectors and their 16 translates by $W$ covers every extension exactly once for that marked $W$.

Of the 947 configurations, 2 have initial defect zero, 25 have defect one, 490 have defect two and 430 have defect three. For each initial defect $r=0,1,2,3$, consider only extensions $W\cup V$ of positive total defect. The minimum numbers of nonincident tensors in $V$ are $9,7,6,5$, respectively. Adding $r$ gives minimum positive total defects of $9,8,8,8$. This excludes $24\le\nu\le30$. The only zero-defect extensions are $Ke$. Finally the 25 rows of \path{Incidence_Gap_947/witnesses.txt} supply all asserted values by direct checking. Taking the annihilator recovers an admissible space since every nonzero binary combination of coordinates projects $P_0$ bijectively onto $K$.
\end{proof}
Since the trace annihilator of a $K$-line is a $K$-linear plane, $\nu=31$ forces $\mathcal T$ to be $K$-linear. The 25 values yield distinct distributions already at weight 92. The independent defect-$8$ calculation gives two orbits of marked pairs under these normalizations, as recorded in \path{Incidence_Gap_947/orbits.log}. This distinction concerns the construction data and does not imply inequivalence under arbitrary coordinate permutations.

\subsection{Further Weight and Distance Properties}\label{sec:further}
We continue with $A=\F_8$. For the averaging identity and the monomial classification we allow any zero-fixing label permutation. We restore the APN hypothesis for the final coset calculation. In each case \eqref{eq:mapcode} defines the two domains, with $\pi$ as specified in the result.

\paragraph{\textit{Averaging over field-linear hyperplanes.}}
\begin{proposition}\label{prop:average}
For a monomial permutation $\pi(y)=y^\mu$ and any zero-fixing permutation $\psi$, let $\mathcal T$ have dimension $2s$ and minimum rank two. Use $P_0=\mathcal T^\perp$ for the trace dot product, with $p\cdot t$ denoting the ordinary $K$-valued dot product. In either domain of \eqref{eq:mapcode}, with $H_p=\{t\in K^3:p\cdot t=0\}$, the enumerator satisfies
\[
 W_{\mathcal T}=(q-1)^{-1}\sum_{0\ne p\in P_0}W_{H_p}.
\]
In particular the distance is the least of the distances on the right.
\end{proposition}
\begin{proof}
Each plane is admissible since the entries of $p$ are independent. The evaluation is injective even without the quadratic hypothesis. On the punctured domain summing a block modulo two recovers the label term since both field permutations sum to zero. On the extended domain use the zero arguments to recover the label and constant. A vanishing residual would make every mixed component equal to the same linear function of $y$. Additivity in the image label forces this common function to vanish, and the trace pairing gives zero coefficients.

For a fixed nonzero tuple $t$ the contribution summed over the other parameters is constant on $K^*t$ by scaling $y$ and adjusting $v$. Put $V=\{p\cdot t:p\in P_0\}$. Then $\gamma t\in\mathcal T$ exactly when $\gamma\in V^\perp$ under the field trace. Thus the number of nonzero multiples in $\mathcal T$ equals $2^{s-\dim V}-1$, also the number of nonzero $p$ with $t\in H_p$. Each such plane contributes all $q-1$ multiples. The zero tuple is common to every space. This proves the identity, and nonnegativity gives the distance claim.
\end{proof}

\paragraph{\textit{Minimum distances for monomial permutations.}}
\begin{theorem}\label{thm:mono}
For $s=5$ the distances and sharp ranges of minimum multiplicities over the spaces and labellings of Proposition~\ref{prop:average} are as follows. Exponents are taken up to multiplication by powers of two modulo 31. Ranges specify extrema only. The classes of $13$ and $25$ are $\{11,13,21,22,26\}$ and $\{7,14,19,25,28\}$, respectively. They have identical entries in the table.
\begin{center}
\begin{tabular}{rrrrr}\toprule
$\mu$&$d^-$&$A_{d^-}$&$d^+$&$A_{d^+}$\\\midrule
1&76&651&80&2604\\
3&84&93--341&88&682--1147\\
5&84&62--372&88&620--1116\\
15&84&93--341&88&496--930\\
13&92&10168--11656&96&29519--31503\\
25&92&10168--11656&96&29519--31503\\\bottomrule
\end{tabular}
\end{center}
\end{theorem}
\begin{proof}
Replacing $\mu$ by $2^j\mu$ corresponds, by trace invariance, to applying the inverse Frobenius automorphism to every output of $T$. This permutes the admissible spaces and preserves ranks. The normalization in Theorem~\ref{thm:gap} reduces the normal vector to $(1,\alpha,\alpha^2)$. Frobenius commutes with the power map, and a binary basis change merely permutes the labellings. Thus the tuples are $(\alpha b+\alpha^2 c,b,c)$ for $b,c\in K$. Only the 30 image Fano systems matter because a nonzero label character is positive on one line. For each system evaluate the seven block sums for every $b,c$ and $v$, using each line as the positive set and also using all positive signs. Subtract four from the unextended weight for each line and include complementary weights in the extension. This finite enumeration in \path{Monomial_Distance_Classification/verify.py} gives the same two distances for all 30 systems at each exponent, and the extrema in the table. Every extremum is attained by a plane. For a fixed exponent, all planes have the same distance in each domain. At that weight Proposition~\ref{prop:average} expresses the multiplicity of any admissible space as an average of the plane multiplicities. Thus the finite calculation gives sharp endpoints for the entire class. Section~\ref{supp:perm} describes the witnesses and the independent enumeration of all $6\cdot30=180$ cases.

The distance calculation can also be seen from the signed sums. Scaling $y$ reduces a nonzero $v$ to 1 within a field-linear plane. Set $w(d)=W_\pi(1,d)$. A rank-two tuple contributes the three nonzero points of a binary plane twice, and a rank-three tuple contributes the seven points of a three-space once. We have $w(0)=0$. For $\mu=1$ only $w(1)=32$ is nonzero. For $\mu=13,25$ the inverse exponents are 12 and 5, both quadratic Gold powers up to Frobenius, so at most four labels contribute with magnitude eight. For $\mu=3,5$ the magnitudes are $8\Tr_5(d^{10})$ and $8\Tr_5(d^6)$ respectively. A quadratic function vanishing at zero has even weight on a three-space, giving at most six contributions. For $\mu=15$ the trace-one points have magnitude four except at 1 where it is twelve. At trace-zero points the magnitude is $8\Tr_5(d^3+d^5)$. These identities follow by evaluation on the seven Frobenius representatives $1,2,3,6,7,8,9$ in polynomial-bit notation, as checked by the verifier. A three-space contained in the trace kernel has at most six contributions. Otherwise the bound is $4\cdot4+8+3\cdot8=48$. A two-space contributes at most 24 before doubling, since if it contains 1 one further point has trace one.

At $v=0$ a nonzero tuple contributes at most 32 in magnitude. The pure label terms obey the bounds directly. To attain 64 for $\mu=1$, prescribe value 1 at two labels of a positive line. For $\mu=13,25$ a rank-two map at $v=0$ suffices. To attain 48 in the remaining cases use the following plane coefficients. For each fixed pair the unique line of the image system through it has a third label $k$. Entries $(b,c)$ are in increasing order of the five possible values of $k$ outside that pair.
\begin{center}\small
\begin{tabular}{rcl}\toprule
$\mu$&Pair&$(b,c)$\\\midrule
3&$1,6$&$(13,9),(15,31),(9,4),(9,11),(18,9)$\\
5&$3,6$&$(2,4),(25,31),(11,29),(13,16),(4,16)$\\
15&$3,5$&$(20,22),(11,22),(25,9),(6,6),(20,25)$\\\bottomrule
\end{tabular}
\end{center}
In each case a nonzero $u$ gives the desired signs and deletion reduces the weight by four.

\end{proof}
\begin{corollary}\label{cor:mono}
Among all monomial permutations of $\F_{32}$, the largest attainable minimum distances of the unextended and extended families are 92 and 96, respectively. Both maxima are attained precisely by the binary cyclotomic cosets represented by 13 and 25.
\end{corollary}
\begin{proof}
The six cyclotomic classes in Theorem~\ref{thm:mono} exhaust the nonzero exponents modulo $31$. Comparing the two distance columns gives both assertions.
\end{proof}

\paragraph{\textit{Rank-dependent coset distances.}}
\begin{theorem}\label{thm:cosets}
Take $s,\psi,G$ as in Theorem~\ref{thm:enumerator} and suppose also that $G$ is monomial. In \eqref{eq:mapcode} we now allow any one binary linear map, independently of membership in $\mathcal T$. For a fixed binary linear $T$ of rank $0,1,2,3$, respectively, the least nonzero weights as the other parameters vary are
\[
\begin{array}{c|rrrr}
\rk T&0&1&2&3\\\hline
 C^-&h-4&2q&3q-4&h-2L-4\\
 C^+&3q&2q&3q&h-2L
\end{array}
\]
where $h=7q/2$. For rank three the extended minimum occurs $7q/8$ times within the coset.
\end{theorem}
\begin{proof}
Write $\chi_u(x)=(-1)^{\Tr_3(ux)}$, $b_x=T(\psi(x))$ and
\[
 W_x(v)=W_\pi(v,b_x),\qquad S(u,v)=\sum_{x\in A^*}\chi_u(x)W_x(v).
\]
As in \eqref{eq:wt}--\eqref{eq:w0}, the two weights are
\[
 w^+=h-\tfrac12(-1)^\varepsilon S(u,v),\qquad
 w^-=h-\tfrac12 S(u,v)-4\one\{u\ne0\}.
\]
At rank three the two bounds $S\le4L$ and $4\one\{u\ne0\}\le4$ must be attained simultaneously to give $w^-=h-2L-4$.

\smallskip\noindent\emph{Ranks zero, one and two.}
For $v\ne0$, Lemma~\ref{lem:affinewalsh} gives $|S|\le4L\le q$. At $v=0$ each nonzero kernel label contributes $q\chi_u(x)$ and all other contributions vanish. For $T=0$, the sum at $v=0$ is $7q$ for $u=0$ and $-q$ otherwise, and at $v\ne0$ it is zero. Excluding the zero word gives the first column. For rank one the three preimages of the nonzero kernel elements are independent by APN. Thus $u=0$ gives $S=3q$ and any nonzero $u$ gives $S\le q$. For rank two one may choose a nonzero $u$ with $\chi_u(x)=1$ on the single kernel label, giving $S=q$. Substitution proves the next two columns.

\smallskip\noindent\emph{Rank three and active frequencies.}
Now $T$ is injective, so the seven $b_x$ are distinct and nonzero. Consequently $W_x(0)=0$ and character orthogonality gives
\[
 \sum_{v\in K}W_x(v)W_{x'}(v)
 =q\sum_{y\in K}(-1)^{\Tr_s((b_x+b_{x'})\pi(y))}
 =q^2\one\{x=x'\}.
\]
The last equality uses that $\pi$ permutes $K$. Each active frequency has exactly four nonzero transforms, all of magnitude $L$. Counting the total squared magnitude in the two orders gives
\[
 4L^2 N_{\rm act}=\sum_{v,x}W_x(v)^2=7q^2,
 \qquad N_{\rm act}=7q/8.
\]
By Lemma~\ref{lem:sign} exactly one $u$ at each active $v$ yields $|S|=4L$. Exactly one choice of $\varepsilon$ then gives $w^+=h-2L$. This proves both the extended minimum and its multiplicity.

\smallskip\noindent\emph{The sign of the extremal character sum.}
Let $N_+$ count the active frequencies $v$ for which the unique extremal character sum is positive, that is, $S(u,v)=4L$ for some $u$. By Lemma~\ref{lem:activegeometry} each active set contains exactly one line. Corollary~\ref{cor:sign} identifies the sign of this sum with the product of the three normalized Walsh signs on that line. Every other line contains an inactive label. Thus, summing over the seven unordered lines,
\[
 2N_+-7q/8=L^{-3}\sum_{\{a,b,c\}\ {\rm line}}\sum_v W_a(v)W_b(v)W_c(v).
\]
For a fixed line put $(b_1,b_2,b_3)=(b_a,b_b,b_c)$. Expand the three transforms and substitute $y_i=G(z_i)$. Summation over $v$ gives
\[
 \sum_v W_a(v)W_b(v)W_c(v)
 =q\!\!\!\sum_{G(z_1)+G(z_2)+G(z_3)=0}
       (-1)^{\Tr_s(b_1z_1+b_2z_2+b_3z_3)}.
\]
There are $q^2$ solutions since $G$ is bijective. Here we use the monomial hypothesis. Scaling the three coordinates by any common nonzero field element preserves the equation. The nonzero solutions therefore split into $(q^2-1)/(q-1)=q+1$ punctured $K$-lines. For a generator $(z_1,z_2,z_3)$ of a solution line put $c=\sum_i b_i z_i$. The sum on its nonzero points is
\[
 \sum_{\lambda\in K^*}(-1)^{\Tr_s(\lambda c)}
 =\sum_{\lambda\in K}(-1)^{\Tr_s(\lambda c)}-1
 =q\one\{c=0\}-1\ge-1.
\]
Thus for each fixed label line the origin and the $q+1$ punctured solution lines contribute at least $1-(q+1)=-q$ before the factor $q$. Summing over the seven label lines gives
$2N_+-7q/8\ge-7q^2/L^3=-7L/4$, since $L^2=2q$. Rearranging yields
\[
 N_+\ge 7q/16-7L/8.
\]

\smallskip\noindent\emph{Deletion of the zero arguments.}
Let $N_0$ count the frequencies with $S(0,v)=4L$. The orthogonality identity gives $\sum_v S(0,v)^2=7q^2$, whence
\[
 N_0\le \frac{7q^2}{16L^2}=\frac{7q}{32},
 \qquad N_+-N_0\ge\frac{7(q-4L)}{32}.
\]
For $s\ge7$ this is positive. At $s=5$ we need a sharper count because $q=4L$. Put $U=\operatorname{im}T$ and take the orthogonal complement in the field trace pairing. For $v\ne0$, adding the missing coefficient $b=0$ contributes zero. Hence
\[
 S(0,v)=\sum_{b\in U}\sum_{z\in K}(-1)^{\Tr_s(vG(z)+bz)}
       =8\sum_{z\in U^\perp}(-1)^{\Tr_s(vG(z))}.
\]
The space $U^\perp$ has binary dimension two. Write its nonzero elements as $r,t,r+t$. Their three distinct nonzero images are independent. Indeed, if their sum were zero, the derivative in direction $r$ would take the value $G(r)$ at $0,r,t,r+t$, contradicting APN. Thus $S(0,v)=32=4L$ precisely when $v$ annihilates their three-dimensional span. This gives $N_0=2^{5-3}-1=3$, whereas $N_+\ge7$.

In both cases $N_+>N_0$, so there exist $u\ne0$ and $v$ for which $S(u,v)=4L$. With $\varepsilon=0$, the corresponding word has weight $h-2L$ before deletion. Exactly four of the seven deleted positions have $\Tr_3(ux)=1$. The resulting weight $h-2L-4$ attains the lower bound.
\end{proof}
Under the same assumptions on $\psi,G$, for a coefficient space of positive binary dimension $r$ the best possible minimum nonzero rank is three for $r\le s$, two for $s<r\le2s$ and one thereafter up to $3s$. To see this, evaluation on one or two independent arguments gives the upper bounds, as in Lemma~\ref{lem:singleton}. For attainment use nested subspaces of the injective maps $z\mapsto c\ell(z)$ together with zero, of $\mathcal T_\ell$ in \eqref{eq:explicitmap}, and of the full map space, respectively. These are the relevant cases of the linearized construction in \eqref{eq:linpol}. These ranks give respectively $h-2L-4$, $3q-4$ and $2q$ as the optimal unextended distances. The extended distance is at most $3q$ because of the zero map, with exactly seven words at that weight when $s\ge7$ and all nonzero maps are injective.

\section{Block-Restricted and Augmented Code Families}\label{sec:fibers}
We first restrict the evaluation domain while retaining the linear block labels. We then allow a separate binary constant on each block and use the augmented code as a parity-check space.

\subsection{Restrictions to Complete Evaluation Blocks}\label{sec:complete}
For $a=3$, let $\mathcal X\subseteq\F_8^*$ contain $b$ distinct elements. Define
\begin{equation}\label{eq:fiber}
 \D_{\mathcal X}=\{(f_{u,v,\theta}(x,y))_{x\in \mathcal X,\,y\in K}\},
\end{equation}
with no independent constant bit. Thus we evaluate on $b$ complete fibers without adding a constant generator.
\begin{theorem}[Complete-fiber families]\label{thm:fiber}
Let the hypotheses of Corollary~\ref{cor:main} hold, and let $5\leq b\leq7$. For every such $\mathcal X$, the code \eqref{eq:fiber} has parameters
\begin{equation}\label{eq:fiberNKD}
 \boxed{[bq,s+r+3,(b-1)q/2].}
\end{equation}
\end{theorem}
\begin{proof}
For a nonzero mixed coefficient and $v=0$, at most one fiber has $T_\theta(x^\lambda)=0$, so the restricted character sum is at most $q$. For $v\ne0$, it is at most $bL_\pi\leq7\sqrt{2q}\leq q$; this also covers $\theta=0$. For a pure nonzero $x$-linear term, exactly three elements of $\F_8^*$ have trace value zero and four have trace value one. Thus at least $b-3$ of the selected fibers are all-one, of total weight at least $(b-3)q\geq(b-1)q/2$ for $b\geq5$. This proves positive weight for every nonzero coefficient vector and the claimed dimension and distance lower bound.

Fix $x_0\in \mathcal X$. The linear map $\Theta\to K$, $\theta\mapsto T_\theta(x_0^\lambda)$, has a nonzero kernel because $r>s$. Choose a nonzero element of that kernel. It has rank exactly two, so $x_0$ is the unique zero fiber in $\F_8^*$. Set $u=v=0$. That fiber is all-zero; all other fibers are balanced because $\pi$ is a permutation. The word has weight $(b-1)q/2$, establishing equality.
\end{proof}
For full mixed dimension $r=2s$, the cases $b=5,6,7$ give $[5q,3s+3,2q]$, $[6q,3s+3,5q/2]$, and $[7q,3s+3,3q]$. The independent constant bit is deliberately excluded for $b=5,6$: it may introduce low-weight complements of pure fiber-label words.

\subsection{Four-Block Constructions}\label{sec:four}
\begin{proposition}\label{prop:four}
In Theorem~\ref{thm:enumerator} take four labels forming an affine plane avoiding zero, with no independent constant. The restricted code has parameters $[4q,3s+3,3q/2]$. For $q=32$ the enumerator is
\begin{align*}
 W(Z)={}&1+496(Z^{48}+Z^{80})+11904(Z^{52}+Z^{76})\\
 &+23808(Z^{56}+Z^{72})+51584(Z^{60}+Z^{68})\\
 &+86558Z^{64}+Z^{128}.
\end{align*}
In particular $A_{48}=496$ and $A_4^\perp=32$.
\end{proposition}
\begin{proof}
The four labels span the binary three-space and each triple is independent. Their images are a nonplane by APN, with a unique dependence on a triple. The eight functionals on the images have weights $0,1,2,3$ with frequencies $1,1,3,3$. For $v\ne0$ each occurs $q^2/8$ times. With $t$ active labels and $j$ negative signs the weight is $2q-(t-2j)L/2$, occurring $2^{3-t}\binom tj$ times over $u$. This is strictly above $3q/2$. For $v=0$ there are $4(q-1)$ nonzero maps with a kernel label in the plane, giving four words at each of $3q/2,5q/2$ per map. Other nonzero maps give central weight. The zero map gives one zero, one all-one and six central words. Summing these contributions gives the polynomial. The fourth MacWilliams identity gives $2^{-18}\sum_w A_w K_4(w)=32$ at length 128.
\end{proof}

\paragraph{\textit{Coordinate convention for the finite examples.}}
For the examples here and in Section~\ref{sec:partial}, let $G_1$ denote the length-224 matrix obtained from \eqref{eq:f} with $a=3$, $s=5$ and $(\lambda,\mu)=(3,13)$. In the field defined by the polynomial with hexadecimal mask $\mathtt{8437}$, let $\alpha$ be the residue of $X$ and set $\omega=\alpha^{151}$. Use $x=\omega^{31t}$, $y=\omega^{77t}$ for $0\le t<217$ and the mixed powers of $\alpha$ with indices $[2:5]\cup[7:10]\cup[12:13]$. Append the seven positions with $y=0$ in residue order $0,\ldots,6$ and place the constant row last. Thus each residue modulo seven indexes a complete block. Section~\ref{sec:seed} gives the full row order.
For this matrix $G_1$, omit the constant row and retain the four residues $\{0,3,5,6\}$ modulo seven, including the corresponding $y=0$ positions. This gives a concrete generator of the $[128,18,48]$ code. The verifier checks all seven affine-plane choices.
For comparison the extended primitive narrow-sense BCH code obtained from zeros $1,\ldots,46$ modulo 127 has parameters $[128,22,48]$ and weights $0,48,56,64,72,80,128$ by the enumeration in \path{Trace_128_18_48}. For any dimension-18 subcode let $t=128-2w$. Expanding $(t+32)t(t^2-256)$ in the length-128 Krawtchouk basis gives coefficients $(16128,4032,1008,192,24)$. Summing over the code gives
\[
 A_{48}=2478-126A_{128}+672A_1^\perp+168A_2^\perp+32A_3^\perp+4A_4^\perp
 \ge2352 .
\]
The four-block code therefore has fewer minimum words than every such subcode. This comparison is confined to the specified BCH parent.

\subsection{Partial Evaluation Blocks}\label{sec:partial}
\begin{proposition}[Partial seventh fiber]\label{prop:partial}
Under the coefficient and permutation hypotheses of Corollary~\ref{cor:main}, take six complete fibers and $p$ arbitrary points of the remaining fiber, with $0\leq p\leq q$. The resulting code, with no constant generator, satisfies
\begin{equation}\label{eq:partial}
 [6q+p,s+r+3,\geq\max\{5q/2,2q+p\}].
\end{equation}
\end{proposition}
\begin{proof}
By Theorem~\ref{thm:fiber}, restriction to the six complete fibers is injective and has distance $5q/2$. Adding coordinates cannot decrease distance. Alternatively, view the code as puncturing $q-p$ coordinates from the seven-fiber code of distance $3q$; this yields $d\geq3q-(q-p)=2q+p$. Taking the larger bound proves the assertion.
\end{proof}
The bound describes the distance guarantee for any choice of the partial fiber; selection based on the low-weight spectrum may give a larger distance. A nested example follows below.

\begin{theorem}\label{thm:partialexact}
Under the hypotheses of Theorem~\ref{thm:coupled} with $a=3$, $s\ge7$, write $L=2^{(s+1)/2}$. Retain $b=5$ or 6 complete blocks and $p$ points $Y$ of one further block, without a constant generator. Then
\[
 d=(b-1)q/2+(p-D_Y)/2,\qquad
 D_Y=\max_{c\ne0}\left|\sum_{y\in Y}(-1)^{\Tr_s(c\pi(y))}\right|.
\]
\end{theorem}
\begin{proof}
Write $d_*=(b-1)q/2+(p-D_Y)/2$. Pair evaluation permits prescribing zero at one complete image label and a nonzero $c$ attaining $D_Y$ at the partial image label. The map has at most one nonzero kernel element. Take $v=0$ and choose the two label bits so that the kernel block vanishes and the partial weight is $(p-D_Y)/2$. This is possible because the two original labels are distinct and independent. The other $b-1$ complete blocks are balanced, giving equality.

For the converse, first take $v=0$. If a nonzero map has a complete kernel block, the partial coefficient is nonzero and the preceding two contributions are lower bounds. Otherwise the complete blocks of a nonzero map give $bq/2\ge d_*$. For a pure nonzero label word, four of the seven labels give ones. If $b=6$ at least three complete blocks are ones, giving $3q\ge d_*$. If $b=5$, three such blocks suffice. When only two are ones, both remaining labels outside the complete blocks are ones, giving $2q+p\ge d_*$.

Now let $v\ne0$. An inactive complete block has weight $q/2$ and an active one has weight at least $(q-L)/2$. At most four labels are active.
\begin{itemize}
\item If the partial label is inactive, its completed block has weight $q/2$. At least $\max(0,p-q/2)$ ones remain on $Y$, and the complete blocks give at least $bq/2-2L$.
\item If the partial label is active, at most three complete labels are active. The weight is at least
\[
 bq/2-3L/2+\max(0,p-q/2-L/2).
\]
For $p\le q/2$ the first term alone suffices for the common bound below. For $p>q/2$ use $\max(0,x)\ge x$.
\end{itemize}
In both cases the weight is at least
\[
 bq/2-2L+\max(0,p-q/2).
\]
The excess over $d_*$ is $(\max(p,q-p)+D_Y-4L)/2\ge0$ since $4L\le q/2$.
\end{proof}
The two endpoint bounds are $(b-1)q/2$ from the complete blocks and $bq/2-(q-p)$ from puncturing the completed code. The gain over their maximum is $(\min(p,q-p)-D_Y)/2$. It is positive precisely when the smaller of $\pi(Y)$ and its complement spans $K$ affinely, using either at a tie. For the fixed size $p=s+1$, the maximum gain is one. Indeed, any $s$ points of $\pi(Y)$ lie in an affine hyperplane. A nontrivial character constant on that hyperplane gives $D_Y\ge p-2$. If $\pi(Y)$ is an affine basis, no nontrivial character is constant on all $p$ points, so $D_Y\le p-2$ and equality follows. At $p=q/2$ the support of $\Tr_s(az^3)$, $a\ne0$, as $\pi(Y)$ gives $D_Y=L/2$ by the Gold spectrum.

The latter choice gives a gain of $(q-L)/4$, which can exceed one. For instance $s=7$ gives a gain of $28$ at $p=64$.

At $s=5$ the inequality $4L\le q/2$ fails. For the first 18 rows of $G_1$ defined in Section~\ref{sec:four}, we maximize the minimum distance separately for each pair $(b,p)$. The optimization ranges over the $b$ complete blocks, the additional block and the $p$ positions retained in that block. The table gives the resulting maxima.
\begin{center}\small
\begin{tabular}{rll}\toprule
$p$ & $b=5$ & $b=6$\\\midrule
0--7&64, 64, 64, 64, 64, 64, 65, 65&80, 80, 80, 80, 80, 80, 80, 81\\
8--15&66, 66, 66, 67, 68, 68, 68, 68&81, 82, 82, 83, 84, 84, 84, 85\\
16--23&69, 69, 70, 71, 72, 72, 72, 73&86, 86, 86, 86, 87, 87, 88, 89\\
24--31&74, 74, 74, 75, 76, 77, 78, 79&89, 90, 90, 91, 92, 93, 94, 95\\ 32&80&96\\
\bottomrule\end{tabular}
\end{center}
For each of the 42 ordered partial and omitted residues at $b=5$ and seven partial residues at $b=6$, record the least complete-block weight $h(w)$ among nonzero messages giving local pattern $w$. For a subset $S$ minimize $h(w)+|S\cap\operatorname{supp}w|$ over the 2048 patterns. The program \path{Partial_Block_Investigation/upper.cpp} enumerates subsets up to $z\mapsto az^{2^j}+c$, $a\ne0$, $0\le j<5$, in the coordinate $z=y^{13}$. It checks orbit totals against binomial coefficients and uses complements beyond size 16. Since complete-block costs can vary under the group, it tests all images that survive the overlap bounds. The 66 attaining selections are in \path{Partial_Block_Investigation/selections.csv}. For instance retaining all residues except 3 and adding positions $73,94,101,122,157,192,220$ gives $[199,18,81]$ with $A_{81}=324$. Parity extension gives $[200,18,82]$ with $A_{82}=1376$. These examples are outside the 37-entry registry.

\paragraph{Linear coordinates on the omitted block.}
Across the 342 admissible choices of a degree-15 primitive polynomial and ten mixed powers at frequency 9 (classified in Section~\ref{sec:polydep}) and seven omitted blocks each, the best distances after adding $p=0,\ldots,8$ arbitrary linear functionals of that block to six complete blocks are $80,80,80,80,80,80,80,81,82$. Seven literal points attain 81 in 979 of the 2394 presentations. The following argument explains the lower limit of seven.

The local space of patterns on the omitted block has dimension 11 and weights $0,12,16,20,32$ with multiplicities $1,496,1054,496,1$. The patterns paired with six-block weight 80 are balanced. Call a balanced pattern missing if it never occurs with six-block weight 80. The missing set has at most four members, no complementary pair and no three distinct elements summing to zero. These properties and the attaining masks are checked in \path{Six_Block_Linear_Evaluations/certify.cpp}. On this doubly even space $F(w)=\wt(w)/4\bmod2$ has degree at most three. Indeed the weight expansion of a binary sum has intersection coefficients $(-2)^{j-1}$ at order $j$, and pair intersections are even. Six successful functionals would have a common kernel containing a five-space. On it the zeros of $F$ have even cardinality and vector sum zero, by summing $1+F$ and each coordinate times $1+F$ modulo two. There are at least four zeros including zero. If the all-one vector belongs to the space, a balanced zero forces its complement. Otherwise exactly three nonzero zeros must lie in the missing set and sum to zero. Both alternatives contradict the checks. Puncturing bounds the next two distances by 81 and 82. The seven supplied masks meet every balanced pattern, and their sum supplies parity since the six-block weights are even. For literal points the same parity argument on a four-space excludes seven points if no balanced pattern is missing, since the all-one vector is excluded. The other cases have explicit witnesses.

\paragraph{A nested choice.} Using the first 18 rows of $G_1$, without its all-one row, choose the fibers indexed by $t\bmod7=0,\ldots,b-1$, including their $y=0$ coordinates. Exact enumeration gives $[160,18,64]$, $[192,18,80]$, and $[224,18,96]$ for $b=5,6,7$. These agree with \eqref{eq:fiberNKD} although $s=5$ is outside its general sufficient hypothesis. Starting from the first six complete fibers, append coordinates from the seventh fiber in the following order (parent indices are zero based):
\begin{multline*}
132,174,34,167,139,216,111,202,223,6,160,181,\\
13,118,188,83,195,90,104,55,97,41,27,146,\\
153,20,69,48,125,209,76,62.
\end{multline*}
The exact distances, for $p=0,\ldots,32$ appended coordinates, are
\begin{multline*}
80,80,80,80,80,80,80,80,81,81,82,83,84,84,84,84,\\
85,85,86,86,87,87,88,88,89,89,90,91,92,93,\\
94,95,96.
\end{multline*}
This sequence was obtained by favoring the coordinate that adds a one to the largest number of current minimum-weight words, then to the next weight layer, with a fixed index tie rule. All the listed distances are evaluated exactly. The profile is a nested family of achievable parameters, not an optimality claim over arbitrary subsets.

\subsection{High-Rate Dual Code Families}\label{sec:highrate}
A second use of the trace construction is to form a parity-check space for a high-rate code. Return to the composite-field setting of Section~\ref{sec:composite} with $a=3$, $3\nmid s$, $\gcd(\lambda,7)=1$ and $\dim\Theta=2s$ with minimum rank two. Allow any APN permutation $\pi$ fixing zero with $L_\pi<q$. The latter condition excludes nonzero linear components of $\pi$. Let $\mathcal X\subseteq\F_8^*$ have cardinality $b\geq2$. Replace the $x$-linear term of \eqref{eq:fiber} by arbitrary binary labels $\ell_x$ on the fibers:
\begin{equation}\label{eq:check}
 \mathcal H_{\mathcal X}=\left\{\left(\ell_x+\Tr_s(vy)+\Tr_{3s}(\theta x^\lambda\pi(y))\right)_{\mathcal X\times K}\right\},
\end{equation}
where $(\ell_x)_{x\in \mathcal X}\in\F_2^b$. For full $\mathcal X$, arbitrary labels are trace functions on $\F_8^*$ by Lemma~\ref{lem:basis}. For restricted $\mathcal X$, any such labels extend to functions on $\F_8^*$. The added labels therefore have trace representations on the small-field coordinate.
\begin{lemma}\label{lem:projection}
For any two distinct $x_1,x_2\in\F_8^*$, the map
\[
 \Theta\longrightarrow K^2,\quad\theta\longmapsto(T_\theta(x_1^\lambda),T_\theta(x_2^\lambda))
\]
is bijective.
\end{lemma}
\begin{proof}
The two distinct nonzero elements $x_1^\lambda,x_2^\lambda$ are binary independent. A nonzero coefficient in the kernel would have a kernel in $A$ of dimension at least two, hence rank at most one. Injectivity follows, and both spaces have dimension $2s$.
\end{proof}
\begin{theorem}[High-rate dual family]\label{thm:dual}
For $q\geq16$ and the preceding assumptions, the dual of \eqref{eq:check} has exact parameters
\begin{equation}\label{eq:dualNKD}
 \boxed{\mathcal H_{\mathcal X}^\perp=[bq,bq-3s-b,6].}
\end{equation}
\end{theorem}
\begin{proof}
Suppose the word in \eqref{eq:check} is zero. At $y=0$ all labels vanish. If $v\ne0$, a fiber with mixed coefficient $c=0$ cannot vanish identically, and one with $c\ne0$ cannot vanish identically because $|W_\pi(v,c)|<q$. Thus $v=0$. Since $\pi$ is a permutation, all mixed fiber coefficients must be zero. Two fibers suffice by Lemma~\ref{lem:projection} to give $\theta=0$. Therefore $\dim\mathcal H_{\mathcal X}=b+s+2s$.

A word in the dual must have even parity in each fiber because all fiber labels are included in the check space. There are no weight-two dual words: two distinct positions in the same fiber have different $y$ coordinates, so the full $y$-linear checks distinguish them. A possible weight-four word either has four distinct coordinates in one fiber or two coordinates in each of two fibers. In the first case the checks imply $\sum_{i=1}^4 y_i=0$ and $\sum_{i=1}^4\pi(y_i)=0$ because $\theta\mapsto T_\theta(x^\lambda)$ is onto $K$ by Lemma~\ref{lem:projection}. Set $h=y_1+y_2=y_3+y_4\ne0$; the equal derivative values at four distinct inputs contradict APN. In the second case, bijectivity in Lemma~\ref{lem:projection} implies that the sum of the two $\pi(y)$ values in each fiber is zero separately. This contradicts permutation injectivity. Hence the minimum distance is at least six.

To attain six, take one fixed fiber and consider its unordered triples of distinct $y$ values. Map each triple to $(\sum y,\sum\pi(y))\in K^2$. Since $\binom q3>q^2$ for $q\geq16$, two different triples have equal images. The symmetric difference is a dual word: it has even fiber parity and both field sums zero. It cannot have weight two or four by the previous argument, so the triples are disjoint and the resulting word has weight six.
\end{proof}
At $s=5$ the mixed selection of Section~\ref{sec:four}, also listed in Table~\ref{tab:masks}, and the permutation $y^{13}$ satisfy the hypotheses, as checked by the companion program. Taking $b=5,6,7$ yields $[160,140,6]$, $[192,171,6]$, and $[224,202,6]$. These examples are not included in the table-improvement count. The use of APN functions in distance-six dual codes is classical; the result here identifies how the block augmentation and rank-constrained mixed constituent yield that property in this trace construction.
The degree-five high-rate examples of Theorem~\ref{thm:dual} are also checked by direct tests of all column-pair syndromes, with a weight-six witness given in Supplementary Material, Section~\ref{supp:checks}.

\subsection{Weight Distributions of Augmented Codes}\label{sec:aug}
Assume $a=3$ and the hypotheses of Theorem~\ref{thm:coupled}, with $2\le b\le7$ and $L=2^{(s+1)/2}$. Use the mixed term $\Tr_s(T(\psi(x))\pi(y))$ in \eqref{eq:check}, with independent block bits. Write $t_{\mathcal X}$ for the number of triples in $\mathcal X$ whose image labels sum to zero. Set
\[
 U=1+Z^q,\quad V=2Z^{q/2},\quad W=Z^{(q-L)/2}+Z^{(q+L)/2}.
\]
\begin{theorem}\label{thm:six}
Writing $m_f=|\{x\in \mathcal X:f(\psi(x))=1\}|$ for binary linear functionals $f$ on $A$, we have
\begin{align*}
 W_{\mathcal H_{\mathcal X}}(Z)={}&U^b+b(q-1)UV^{b-1}+(q^2-1-b(q-1))V^b\\
 &+\frac{(q-1)q^2}{8}\sum_f W^{m_f}V^{b-m_f},\\
 A_6(\mathcal H_{\mathcal X}^\perp)={}&\frac{bq(q-1)(q-2)(q-8)}{720}
 +\left(\binom b3-t_{\mathcal X}\right)\frac{q^2(q-1)}8 .
\end{align*}
\end{theorem}
\begin{proof}
For $v=0$ the zero map, the maps with a selected kernel label and the remaining maps give the first three terms. For $v\ne0$ apply Lemmas~\ref{lem:mapcounts} and \ref{lem:affinewalsh}. Each independent label bit supplies the complementary choice.

Block parity permits the partitions $6$, $4+2$ and $2+2+2$. Pair evaluation excludes $4+2$ since the pair would repeat a point. For one block the projected check has enumerator $U+(q-1)V+(q-1)q(V+W)/2$ by the same argument. Its size is $2q^2$. Applying the length-$q$ MacWilliams transform, the coefficient of weight six is
\[
 \frac{2\binom q6+(2q-2+q(q-1))K_6(q/2)
 +q(q-1)K_6((q-L)/2)}{2q^2}.
\]
Using $(j+1)K_{j+1}=(q-2w)K_j-(q-j+1)K_{j-1}$ and $L^2=2q$ gives the first term per block.

For three fixed blocks let $W_i$ be their signed sums before adding block bits. The signed sum over pairs in block $i$ is $(W_i^2-q)/2$. By orthogonality the desired count is the average product of these three factors over $v,T$. Divide each by $q/2$. At $v=0$ the factors become $q\one\{T(\psi(x_i))=0\}-1$. Their product has mean $q-1$ by pair evaluation since two zeros force $T=0$. At $v\ne0$ they are $-(-1)^{f(\psi(x_i))}$ with uniform $f$. The mean product is $-1$ for a dependent image triple and zero otherwise. Averaging over $v$ and restoring the scale proves the second term.
\end{proof}
The triple counts can change if only almost bentness is assumed. For the explicit plane maps of \eqref{eq:explicitmap} with the polynomial embedding of Section~\ref{sec:labels} and identity labelling, changing $\pi(y)$ from $y^{13}$ to $y^3$ preserves almost bentness. Yet the contributions of the 35 triples in the latter case are 3720, 3844, 3968 and 4092 with frequencies 11, 1, 12 and 11 by pair-sum enumeration in \path{Dual_Weight_Six/alternate.py}. Thus the two-valued triple count does not follow from almost bentness alone.

For $q=32$ the seven nonzero functionals vanish on the seven lines. Counting their intersections with $\psi(\mathcal X)$ gives the eight cases of Table~\ref{tab:duals}. The last column follows from the same enumerator by the order-eight MacWilliams identity.
\begin{table}[htbp]\centering\small
\caption{Dual codes at $q=32$. The two contributions to $A_6$ count supports in one and three blocks, respectively.}\label{tab:duals}
\begin{tabular}{rrrrrrrr}\toprule
$b$&$t_{\mathcal X}$&$n$&$k$&$6$&$2+2+2$&$A_6$&$A_8$\\\midrule
2&0&64&47&1984&0&1984&70680\\
3&1&96&78&2976&0&2976&1132740\\
3&0&96&78&2976&3968&6944&1013700\\
4&1&128&109&3968&11904&15872&5633072\\
4&0&128&109&3968&15872&19840&5577520\\
5&2&160&140&4960&31744&36704&18388828\\
6&4&192&171&5952&63488&69440&45756744\\
7&7&224&202&6944&111104&118048&95998196\\
\bottomrule\end{tabular}\end{table}

\section{Subinterval Selection and Existence}\label{sec:interval}
We now implement the coefficient restrictions in the ordered trace basis. Throughout this section, $a$ and $s$ are coprime, $a\leq s$, and $E=\F_{2^{as}}$ contains $A=\F_{2^a}$ and $K=\F_{2^s}$ as in Section~\ref{sec:trace}. Except in the general linearized-polynomial construction and the explicitly stated small-degree cases, we set $a=3$, so $3\nmid s$. The subgroup and shift arguments also apply to $s=2$ without the assumption $a\le s$. We consider arbitrary coefficient subspaces first, followed by selections in the prescribed primitive-power basis and in a scaled basis.

\paragraph{\textit{Which basis is fixed?}}
A rank-admissible space of dimension $2s$ need not be spanned by a subset of a given power basis. The order of the choices matters throughout this section.
\begin{itemize}
\item Section~\ref{sec:rankspaces} constructs abstract coefficient spaces. Section~\ref{sec:admissible} fixes $\beta$ and tests a proposed subset of $1,\beta,\ldots,\beta^{3s-1}$. Failure of all $s+1$ length-$2s$ intervals rules out only that length in that basis.
\item Theorem~\ref{thm:strict} fixes $j,r$ subject to its inequality and proves the existence of a suitable primitive $\beta$. It gives a strict interval in the resulting basis. The primitive element may depend on $s,j,r$.
\item Theorem~\ref{thm:scaled} starts with any primitive $\beta$ and then chooses a shift $\ell$. Its interval is strict in the original order when it fits inside $[0:3s-1]$. The theorem makes no such guarantee on $\ell$.
\item Section~\ref{sec:realize} gives finite witnesses. For each listed degree the two rank targets may use different primitive polynomials. Each certificate refers to the unshifted basis specified in its own row.
\end{itemize}
All interval statements here concern the mixed constituent. The two complete linear constituents have their own runs.

\subsection{Rank-Constrained Coefficient Spaces}\label{sec:rankspaces}
For $a=3$, consider
\begin{equation}\label{eq:kernel}
 \Theta_\gamma=\{\theta\in E:\Tr_{E/K}(\gamma\theta)=0\},\quad \gamma\in E^*.
\end{equation}
\begin{proposition}\label{prop:kernel}
For $s\geq3$ coprime to three, $\gamma$ can be chosen so that $\Theta_\gamma$ has binary dimension $2s$ and excludes every rank-one coefficient.
\end{proposition}
\begin{proof}
Choose a binary basis $a_1,a_2,a_3$ of $\F_8$. It is also a $K$-basis of $E$. Let $a_1^*,a_2^*,a_3^*$ be its relative-trace dual basis. Choose binary independent $b_1,b_2,b_3\in K$ and set $\gamma=\sum_i b_i a_i^*$. Then $a\mapsto\Tr_{E/K}(\gamma a)$ is injective on $\F_8$, by construction. The relative trace functional in \eqref{eq:kernel} is a nonzero $K$-linear map to $K$; its kernel has $K$-dimension two. If $\theta=ac$ with $a\in\F_8^*$ and $c\in K^*$, then $\Tr_{E/K}(\gamma\theta)=c\Tr_{E/K}(\gamma a)\ne0$. Lemma~\ref{lem:iso} excludes rank one.
\end{proof}
This construction attains the rank-metric dimension bound and is related to classical maximum rank-distance (MRD) codes \cite{delsarte,gabidulin}. It supplies coefficient spaces for the Hamming-distance theorem. The number of primitive-power intervals depends on their representation in the chosen basis.

More generally, let $a\leq s$, $\gcd(a,s)=1$, and $1\leq\rho\leq a$, and choose binary independent $b_1,\ldots,b_a\in K$. On the space they span, the linearized maps
\begin{equation}\label{eq:linpol}
 L(z)=\sum_{i=0}^{a-\rho}c_i z^{2^i},\quad c_i\in K,
\end{equation}
form a matrix space of dimension $s(a-\rho+1)$ and minimum rank $\rho$. Indeed, a nonzero polynomial in \eqref{eq:linpol} has at most $2^{a-\rho}$ roots. Its evaluation on the $a$-dimensional space therefore has rank at least $\rho$, and evaluation is injective in the coefficients. Use Lemma~\ref{lem:iso} to transfer this space to $E$. This gives rank-optimal trace coefficient spaces through the classical MRD construction.

Fix a primitive element $\beta$ of $E$ and use the ordered powers $1,\beta,\ldots,\beta^{as-1}$.
\begin{proposition}\label{prop:runs}
A nonzero proper $K$-linear subspace $U$ of $E$ spanned by a subset of the prescribed powers requires at least $s$ runs.
\end{proposition}
\begin{proof}
The sum $U+\beta U$ is $K$-linear and strictly contains $U$, since invariance under the primitive element would imply invariance under $E$. Its binary dimension increases by at least $s$. Each run contributes at most one new endpoint under multiplication by $\beta$, even if the last power requires reduction.
\end{proof}

\subsection{Subinterval Admissibility in a Prescribed Trace Basis}\label{sec:admissible}
Fix a primitive element $\beta$ of $E=\F_{2^{3s}}$. Expand each element $z\in E$ uniquely as $z=\sum_{i=0}^{3s-1}z_i\beta^i$, $z_i\in\F_2$. Its support is $\operatorname{supp}_\beta(z)=\{i:z_i\ne0\}$. For a selected set $I\subseteq[0:3s-1]$, put $\Theta_I=\Span\{\beta^i:i\in I\}$.
\begin{theorem}[Support-based criterion for excluding rank-one coefficients]\label{thm:hitting}
Let $J=[0:3s-1]\setminus I$. Then $\Theta_I$ excludes rank one if and only if
\begin{equation}\label{eq:hitting}
 J\cap\operatorname{supp}_\beta(h)\ne\varnothing,\qquad h\in H=\F_8^*K^*.
\end{equation}
Consequently, finding a strict interval coefficient space of dimension $2s$ is equivalent to finding a size-$s$ hitting set for these $7(q-1)$ binary supports, with the desired number of complementary runs.
\end{theorem}
\begin{proof}
An element belongs to $\Theta_I$ exactly when its basis support is contained in $I$. By Lemma~\ref{lem:iso}, the forbidden nonzero elements are exactly $H$. Negating containment gives \eqref{eq:hitting}.
\end{proof}

\begin{proposition}[Matrix-rank criterion]\label{prop:sevenmat}
Fix a binary basis of $K$. For $x\in\F_8^*$ let $M_x(J)$ have as columns the coordinates of the products of $x$ with the basis elements of $K$, restricted to the omitted rows $J$. Then
\[
 |\Theta_I\cap H|=\sum_{x\in\F_8^*}(2^{s-\rk M_x(J)}-1).
\]
In particular, at dimension $2s$ admissibility is equivalent to nonsingularity of seven $s\times s$ matrices.
\end{proposition}
\begin{proof}
The kernel of $M_x(J)$ parametrizes the elements of $xK$ supported on $I$. The seven spaces $xK$ intersect pairwise only at zero because $K^*\cap\F_8^*=\{1\}$. Summing the nonzero kernel sizes gives the formula.
\end{proof}
After forming the seven coordinate arrays once, each length-$2s$ interval requires seven eliminations at a cost of $O(s^3)$ binary operations. There are $s+1$ starts in the fixed basis. Thus $O(s^4)$ binary operations suffice to decide whether any one of these intervals is admissible. This test concerns consecutive selections. The following algorithm minimizes the number of runs among admissible selections of fixed size.
Algorithm~\ref{alg:rank} tests the rank condition without enumerating codewords. Let $Q=2^{3s}-1$ and $g=\beta^{Q/N}$, $N=7(q-1)$. Generate $H$ by successively multiplying by $g$, and encode the supports as bit masks in the fixed polynomial basis. For a prescribed $r$, one may enumerate the $\binom{3s}{3s-r}$ omitted sets, discard those missing a support, and select a feasible set whose complement has the fewest runs (with a fixed integer-mask tie rule). This procedure is exact for a fixed primitive polynomial. It can also be implemented by branching on an uncovered support and terminating branches exceeding the omission budget; feasibility can be tested without enumerating codewords. If no hitting set exists, the algorithm reports infeasibility for that fixed basis and dimension, not for all choices of primitive element.

\begin{algorithm}[htbp]
\caption{Fixed-basis rank-constrained interval selection}\label{alg:rank}
\algsetup
\algdata{Input}{$s$, primitive polynomial of degree $3s$, dimension $r$}
\algdata{Output}{Feasible $I$ with minimum number of runs, or failure}
\algline{1}{0pt}{$N\gets 7(2^s-1)$; $g\gets\beta^{(2^{3s}-1)/N}$}
\algline{2}{0pt}{$\mathcal H\gets\varnothing$; $h\gets1$; $I^\star\gets\varnothing$}
\algline{3}{0pt}{\textbf{for} $i=0,\ldots,N-1$ \textbf{do}}
\algline{4}{1.4em}{insert $\operatorname{supp}_\beta(h)$ into $\mathcal H$; $h\gets hg$}
\algline{5}{0pt}{\textbf{end for}}
\algline{6}{0pt}{\textbf{for} each $J\subseteq[0:3s-1]$ of size $3s-r$ \textbf{do}}
\algline{7}{1.4em}{\textbf{if} $J$ intersects every member of $\mathcal H$ \textbf{then}}
\algline{8}{2.8em}{$I\gets[0:3s-1]\setminus J$}
\algline{9}{2.8em}{update $I^\star$ by run count, breaking ties by mask value}
\algline{10}{1.4em}{\textbf{end if}}
\algline{11}{0pt}{\textbf{end for}}
\algline{12}{0pt}{\textbf{return} $I^\star$ or failure if no candidate was retained}
\end{algorithm}
A direct implementation performs at most $N\binom{3s}{3s-r}$ bit-mask intersection tests and stores $N$ field elements. In contrast, a complete Hamming-distance search over all those coefficient spaces would also require enumeration of their $2^{s+r+3}$ codewords (or a separate distance algorithm). The rank test establishes the coefficient hypothesis of the distance theorems. For $s=5$, the common-support theorem replaces the independent-fiber Walsh estimate; it applies when the inverse permutation is quadratic almost bent.

\subsection{Existence of Strict Single-Interval Selections}\label{sec:exists}
The previous test fixes the primitive element and varies the selected rows. We now fix the interval and ask whether some primitive element works. Write $\varphi$ for Euler's totient function.
\begin{theorem}[Existence of a strict interval for a prescribed start and length]\label{thm:strict}
Let $3\nmid s$, $s\ge5$, $Q=2^{3s}-1$, $j,r\ge1$ and $j+r\le3s$. A primitive element $\beta$ exists for which
\begin{equation}\label{eq:strictspace}
 \Theta=\Span\{\beta^j,\ldots,\beta^{j+r-1}\}
\end{equation}
excludes rank one provided
\begin{equation}\label{eq:strictcondition}
 7(q-1)((j+r-2)2^r+2-j)<\varphi(Q).
\end{equation}
\end{theorem}
\begin{proof}
For each $x\in\F_8^*$ form the binary matrix $M_x$ of projection of $xK$ onto the omitted basis positions, using any basis of $K$. The number of forbidden nonzero elements selected is $\sum_x(2^{s-\rk M_x}-1)$ since the seven lines intersect pairwise only at zero. Thus seven full-column-rank tests suffice. For each $h\in H$ and each nonzero binary polynomial $f$ supported on the interval, $f(\beta)=h$ has at most $\deg f$ roots. Summing degrees gives $\sum_{i=0}^{r-1}(j+i)2^i=(j+r-2)2^r+2-j$. Dividing the total bound by $\varphi(Q)$ bounds the mean number of forbidden elements over primitive choices. A mean below one guarantees a zero count. The powers are independent by the degree of $\beta$. The root count also holds for $s\ge2$ with $3\nmid s$, and at $j=1$ implies existence under the simpler condition $7(q-1)r(2^r-1)<\varphi(Q)$.
\end{proof}
\begin{corollary}\label{cor:log}
For $s\ge5$ coprime to three we may take $j=1$ and
\begin{equation}\label{eq:rlog}
 r=2s-\lceil\log_2(14s(\ln(3s)+3))\rceil .
\end{equation}
For $s\ge11$ this gives $r>s$, so \eqref{eq:main} applies for odd $s$ with the stated permutation.
\end{corollary}
\begin{proof}
Write $m=3s$. Let $\mathcal S$ consist of the positive integers supported on the primes dividing $Q$, including 1. Geometric series give
\[
 W=\sum_{d\in\mathcal S}d^{-1}=Q/\varphi(Q),\qquad
 \mu_0=W^{-1}\sum_{d\in\mathcal S}d^{-1}\ln d=\sum_{p\mid Q}\frac{\ln p}{p-1},
\]
where $p$ runs over primes. Multiplying $m/p\le\lfloor m/p\rfloor+1$ by $\ln p$ and summing over $p\mid Q$ gives
\[
 \sum_{p\mid Q}\frac{\ln p}{p}
 \le\frac{\ln(m!)+\ln Q}{m}\le\ln(m+1).
\]
Indeed $p^{\lfloor m/p\rfloor}$ divides $m!$, the product of the distinct primes divides $Q$, and $m!\le((m+1)/2)^m$ by the arithmetic--geometric mean inequality, while $Q<2^m$. For the difference use the decreasing function $g(t)=\ln t/(t(t-1))$. All prime divisors are odd. For $t\ge3$ we have $t/(t-1)\le3/2$, so
\[
 \begin{aligned}
 \sum_{p\mid Q}g(p)&\le g(3)+\tfrac12\int_3^\infty g(t)\,dt\\
 &\le\frac{\ln3}{6}+\frac34\int_3^\infty\frac{\ln t}{t^2}\,dt
 =\frac{\ln3}{6}+\frac{1+\ln3}{4}<\frac34 .
 \end{aligned}
\]
Since $m\ge15$, $\ln(m+1)-\ln m\le1/m<1/4$. Adding the bounds gives $\mu_0\le\ln m+1$. The odd harmonic sum up to $X\ge1$ is at most $1+\frac12\ln X$ by integral comparison. Integrating at $X=e^t$ over $0\le t\le Y$ gives
\[
 W(Y-\mu_0)\le\sum_{d\in\mathcal S}\frac{\max(0,Y-\ln d)}{d}\le Y+Y^2/4.
\]
Taking $Y=2\mu_0$ gives $W\mu_0\le2\mu_0+\mu_0^2$. Since $\mu_0>0$, division gives $W\le2+\mu_0\le\ln m+3$. The left side of \eqref{eq:strictcondition} is below $14s(q-1)2^r\le(q-1)q^2/(\ln m+3)<\varphi(Q)$. The logarithm argument in \eqref{eq:rlog} is below $2^{2s-1}$ at $s=5$ and $2^{s-1}$ at $s=11$, and grows by a factor less than $(1+1/s)^2<2$ per step. This proves both thresholds.
\end{proof}

\subsection{Single Intervals in a Shifted Basis}\label{sec:shift}
The rank-one set is a multiplicative subgroup. Write $\iota_H$ for its index in $E^*$. Then
\begin{equation}\label{eq:L}
 \iota_H=\frac{q^3-1}{7(q-1)}=\frac{q^2+q+1}{7}.
\end{equation}
This yields a stronger existence result when a common constituent scaling is permitted.
\begin{theorem}[Scaled one-interval existence]\label{thm:scaled}
Let $s\geq2$ with $3\nmid s$, and fix any primitive element $\beta$ of $E=\F_{2^{3s}}$. If $1\leq r\leq3s$ and $2^r-1<\iota_H$, there exists $\ell\in[0:\iota_H-1]$ such that the coefficient space
\begin{equation}\label{eq:scaled}
 \Theta_{\ell,r}=\beta^\ell\Span\{1,\beta,\ldots,\beta^{r-1}\}
\end{equation}
has dimension $r$ and excludes rank one. In particular $r=2s-3$ is feasible for $s\geq2$.
\end{theorem}
\begin{proof}
Let $U_r=\Span\{1,\ldots,\beta^{r-1}\}$. For each $u\in U_r\setminus\{0\}$, the scalars $c$ for which $cu\in H$ form exactly the coset $u^{-1}H$. There are $\iota_H$ cosets, and at most $2^r-1$ are forbidden. Choose an allowed coset, represented by $\beta^\ell$ for $0\leq\ell<\iota_H$. Multiplication by $\beta^\ell$ preserves binary dimension. For $r=2s-3$, $2^r-1=q^2/8-1<(q^2+q+1)/7=\iota_H$.
\end{proof}
\begin{corollary}[Constant-loss parameter formulas]\label{cor:constant}
Let $s\ge7$ be odd and coprime to three. Take $\pi$ to be an almost-bent power permutation of $K$ and let $\lambda$ be coprime to 7. With $r=2s-3$ the shifted-basis construction gives
\begin{equation}\label{eq:constantNKD}
 [7(q-1+\eta),3s+\eta,3q-4(1-\eta)],\quad \eta=0,1.
\end{equation}
\end{corollary}
\begin{proof}
Theorem~\ref{thm:scaled} excludes rank one and $2s-3>s$. Corollary~\ref{cor:main} now applies because $L_\pi=\sqrt{2q}$. Substitution gives \eqref{eq:constantNKD}.
\end{proof}
The shift $\ell$ can exceed $3s-r$, so \eqref{eq:scaled} does not necessarily select a consecutive subset of the original $3s$ rows. It is a one-interval selection in the ordered basis $\beta^\ell,\ldots,\beta^{\ell+3s-1}$. The constant-loss result therefore applies to the shifted basis; it does not establish a selection of mixed coefficient dimension $2s$ in the prescribed basis.

\begin{algorithm}[htbp]
\caption{Deterministic scaled-interval construction}\label{alg:scaled}
\algsetup
\algdata{Input}{$\beta$, $s$, $r$ with $2^r-1<\iota_H$}
\algdata{Output}{An admissible shift $\ell$}
\algline{1}{0pt}{$N\gets 7(q-1)$; $\iota_H\gets(q^3-1)/N$; $T\gets\varnothing$}
\algline{2}{0pt}{\textbf{for} each nonzero $u\in\Span\{1,\ldots,\beta^{r-1}\}$ \textbf{do}}
\algline{3}{1.4em}{insert $u^{-N}$ into $T$}
\algline{4}{0pt}{\textbf{end for}}
\algline{5}{0pt}{$v\gets1$; $b\gets\beta^N$}
\algline{6}{0pt}{\textbf{for} $\ell=0,\ldots,\iota_H-1$ \textbf{do}}
\algline{7}{1.4em}{\textbf{if} $v\notin T$ \textbf{then}}
\algline{8}{2.8em}{\textbf{return} $\ell$}
\algline{9}{1.4em}{\textbf{end if}}
\algline{10}{1.4em}{$v\gets vb$}
\algline{11}{0pt}{\textbf{end for}}
\end{algorithm}
The map $z\mapsto z^N$ has kernel $H$, so Algorithm~\ref{alg:scaled} tests cosets without discrete logarithms. It examines $2^r-1$ nonzero coefficients and at most $2^r$ coset representatives. Binary exponentiation uses $O(s)$ field multiplications per coefficient, including inversion by a field exponent. With a hash set, the expected cost is $O(s2^r)$ field operations and $O(2^r)$ stored field elements; a deterministic ordered set gives an additional logarithmic factor for lookup. The selection order and output do not depend on randomized choices. The cost is still exponential in $s$, but success is guaranteed.

\begin{proposition}[Randomized construction in the shifted basis]\label{prop:randomshift}
At $r=2s-3$ an admissible shift can be found in fewer than eight trials on average.
\end{proposition}
\begin{proof}
Draw $\ell$ uniformly from $[0:\iota_H-1]$, independently at each trial. The forbidden cosets in the proof of Theorem~\ref{thm:scaled} have proportion at most
\[
 \frac{2^{2s-3}-1}{\iota_H}=\frac{7(q^2-8)}{8(q^2+q+1)}<\frac78 .
\]
To check a draw, express $\beta^{-\ell}xK$ in the original basis and take the first $r$ powers as the selected rows. Apply the rank test of Proposition~\ref{prop:sevenmat} to the \emph{omitted} rows $J=[r:3s-1]$ of each scaled coordinate array. Return $\ell$ only if all seven matrices have full column rank. Multiplying by $\beta^\ell$ shows that this is equivalent to $\Theta_{\ell,r}\cap H=\varnothing$. The probability of needing more than $t$ trials is at most $(7/8)^t$, and the expected number of trials is strictly below eight.
\end{proof}

\subsection{Explicit Strict Subinterval Realizations}\label{sec:realize}
We distinguish a single run from a selection with several runs. The latter is useful when the primitive polynomial is prescribed in advance.
Although the one-interval existence theorems do not attain $r=2s$ in every degree, Theorem~\ref{thm:hitting} supplies direct certificates for particular selections of mixed coefficient dimension $2s$. Table~\ref{tab:masks} lists three such examples. All polynomials are primitive, and every element of the rank-one subgroup has at least one nonzero coefficient outside the selected mask. The companion verifier checks these conditions by generating the subgroup and testing its supports. For $s=7,11$, take $\lambda=1$ and $\mu=3$ so Corollary~\ref{cor:main} applies; for $s=5$ use $(\lambda,\mu)=(3,13)$ as in Section~\ref{sec:seed}.
\begin{table}[htbp]
\centering
\caption{Strict subinterval selections attaining mixed coefficient dimension $2s$. Hexadecimal encodings include the leading polynomial coefficient. The degree-five distances also follow from Theorem~\ref{thm:coupled}; the other rows use Corollary~\ref{cor:main}.}\label{tab:masks}
\begin{tabular}{rlp{6.8cm}r}
\toprule $s$ & Primitive polynomial & Mixed intervals & $r$\\\midrule
5 & \texttt{0x8437} & $[2:5], [7:10], [12:13]$ &10\\
7 & \texttt{0x200005} & $[1:7], [9:10], [13:13], [17:20]$ &14\\
11 & \texttt{0x200000053} & $[4:4], [7:9], [12:16], [18:23], [25:27], [29:32]$ &22\\\bottomrule
\end{tabular}
\end{table}
The three selections have three, four, and six mixed intervals, respectively. They establish strict subinterval realizations with $r=2s$ at the listed degrees. Existence of a \emph{single} strict mixed interval with $r=2s$ in infinitely many eligible degrees remains open.

For every odd $s$ from 5 to 61 with $3\nmid s$, Table~\ref{tab:cert} gives a single interval attaining $2s$. A second interval of length $s$ in a separately chosen basis gives only injective nonzero maps. For the latter, test the rank of $\theta\mapsto\Tr_{E/K}(\theta x)$ on the interval for each $x\in\F_8^*$, requiring seven ranks equal to $s$. For dimension $2s$ use the seven omitted-coordinate matrices of Proposition~\ref{prop:sevenmat}. These checks require no enumeration of $K^*$. With $\psi(x)=x^3$ and $\pi(y)=y^{(q+7)/3}$, the inverse is $G(z)=z^{3q/8}$ since $(q+7)q/8\equiv1\bmod(q-1)$. This is the pair in \eqref{eq:inversepair}, so Theorem~\ref{thm:cosets} applies. These finite certificates do not establish existence in every degree.

\section{Explicit Constructions and Finite-Length Improvements}\label{sec:finite}
We specify the two parent matrices, determine their spectra and optimize the mixed rows in a fixed basis. We then vary the defining polynomial. The descendants used in the comparison all refer to the original length-224 matrix, so their coordinate indices are independent of this last search.

\subsection{Explicit Degree-Five Construction}\label{sec:seed}
We now specialize to $a=3$, $s=5$, $N=217$, $q=32$. Let $\alpha$ be the residue of $X$ modulo
\begin{equation}\label{eq:poly}
 p(X)=X^{15}+X^{10}+X^5+X^4+X^2+X+1.
\end{equation}
This polynomial is primitive: successive multiplication by $\alpha$ enumerates $32767$ distinct nonzero elements and returns to 1. Put $\omega=\alpha^{151}$, and, for each degree $e$, set $\beta_e=\alpha^{32767/(2^e-1)}$. Use $(\lambda,\mu)=(3,13)$. The exponents in \eqref{eq:j} satisfy $31\cdot3+7\cdot13\equiv184\pmod{217}$ if $j_y=7$ is used directly. For the seed we choose the equivalent generator of the $K^*$ coordinate $y=\omega^{77t}$ instead, which is a bijective reparametrization of the second factor (since $77=7\cdot11$ and $11$ is coprime to 31). With $x=\omega^{31t}$ this gives
\begin{equation}\label{eq:seedcrt}
 31\cdot3+77\cdot13\equiv9\pmod{217}.
\end{equation}
Thus the precise representatives and row selections are
\begin{align}\label{eq:seedrows}
 (j,e,I)={}&(9,15,[2:5]\cup[7:10]\cup[12:13]),\notag\\
 &(31,3,[0:2]),\quad (77,5,[0:4]).
\end{align}
Here $\beta_e$ is indexed by the degree $e$ and denotes the primitive element called $\beta_j$ in \eqref{eq:basis} for these representatives. Rows are ordered first by the displayed constituent order and then by increasing $i$. Let $G_0$ denote the resulting $18\times217$ matrix. The code is a strict subinterval trace code with five total runs (three in the mixed constituent). For the extended matrix $G_1$, append seven coordinates to each row, indexed by $t=217,\ldots,223$. For the $j=31$ rows use the first seven entries of the original row in their original order; for the other rows append zeros. Finally append a row of 224 ones. This gives the exact construction of \eqref{eq:c1} in a fixed coordinate order.

\subsection{Exact Parameters and Weight Distributions}\label{sec:parameters}
The support test in Theorem~\ref{thm:hitting} and the dimension bound in Lemma~\ref{lem:singleton} show that the ten selected mixed rows define a dimension-ten minimum-rank-two map space. The large-field permutation is $y^{13}$, whose inverse on $\mathbb F_{32}$ is $z^{12}$, and the small-field labelling is $x^3$, an APN permutation of $\mathbb F_8$. Theorems~\ref{thm:coupled} and \ref{thm:enumerator} therefore apply directly to the selected coefficient space. They prove distances 92 and 96 and the extended enumerator \eqref{eq:spec224}, without assuming equivalence to the explicit linearized-polynomial representative. Counting seven dual triples by the checks of Theorem~\ref{thm:inc} gives $A_{92}=10392$, whereas the explicit evaluation representative of Section~\ref{sec:labels} with $\psi(x)=x^3$ has $A_{92}=10168$. The two extended enumerators coincide.
Thus the parent parameters are
\begin{equation}\label{eq:parents}
 \C_0=[217,18,92],\qquad \C_1=[224,19,96].
\end{equation}
Table~\ref{tab:spectra} gives the complete distributions for \eqref{eq:parents}, obtained by enumerating $2^{18}$ and $2^{19}$ codewords, respectively. In particular, the first code has 10,392 minimum-weight words and the second has 29,519. The complement symmetry of the extended code follows from the all-one row. The enumeration verifies the degree-five distances directly.
\begin{table}[htbp]
\centering\caption{Full parent-code weight spectra. Unlisted weights have zero multiplicity.}\label{tab:spectra}
\begin{tabular}{rrr}
\toprule
Weight $w$ & $A_w(\C_0)$ & $A_w(\C_1)$\\
\midrule
0&1&1\\
92&10392&0\\
96&4588&29519\\
100&45432&0\\
104&9672&111104\\
108&106888&0\\
112&14632&243040\\
116&52776&0\\
120&3224&111104\\
124&13888&0\\
128&651&29519\\
224&0&1\\
\midrule
Total&262144&524288\\
\bottomrule
\end{tabular}
\end{table}

\subsection{Optimization in the Prescribed Trace Basis}\label{sec:opt}
The independent-fiber bound in Theorem~\ref{thm:rankwalsh} does not cover $s=5$. To choose the mixed subintervals, we compute the exact minimum distance for every possible selection of mixed basis rows, with the two linear constituents fixed. Let $G_m$ contain all 15 mixed rows and let $G_L$ contain the eight linear rows. For a mixed information mask $z\in\F_2^{15}$ define
\begin{align}
 D_0(z)&=\min_{u\in\F_2^8}\wt(zG_m+uG_L),\label{eq:profile0}\\
 D_1(z)&=\min_{u\in\F_2^8}\min\{w(z,u),224-w(z,u)\},\label{eq:profile1}
\end{align}
where $w(z,u)$ is the weight on the extended domain before adding the constant row. For $z=0$, exclude $u=0$ when computing these minima (the all-one word is not a minimum-distance candidate). Given a subset $I$ of mixed rows, the distance equals the minimum of $D_\eta(z)$ over masks supported in $I$, with the $z=0$ convention. The subset minimum transform in Algorithm~\ref{alg:subset} evaluates this minimum for all $2^{15}$ subsets from the two arrays without repeating the codeword enumeration.

\begin{algorithm}[htbp]
\caption{Optimization over mixed row subsets}\label{alg:subset}
\algsetup
\algdata{Input}{$G_m,G_L$, extended versions; $m=15$}
\algdata{Output}{Maximum distances and attaining masks for each $r$}
\algline{1}{0pt}{\textbf{for} $z=0,\ldots,2^m-1$ \textbf{do}}
\algline{2}{1.4em}{compute $D_0(z),D_1(z)$ by \eqref{eq:profile0}--\eqref{eq:profile1}}
\algline{3}{0pt}{\textbf{end for}}
\algline{4}{0pt}{$V_\eta\gets D_\eta$ for $\eta=0,1$}
\algline{5}{0pt}{\textbf{for} $i=0,\ldots,m-1$ \textbf{do}}
\algline{6}{1.4em}{\textbf{for} each mask $z$ with bit $i$ set \textbf{do}}
\algline{7}{2.8em}{$V_\eta(z)\gets\min(V_\eta(z),V_\eta(z\setminus\{i\}))$ for both $\eta$}
\algline{8}{1.4em}{\textbf{end for}}
\algline{9}{0pt}{\textbf{end for}}
\algline{10}{0pt}{\textbf{for} $r=0,\ldots,m$ \textbf{do}}
\algline{11}{1.4em}{maximize $V_\eta(z)$ over masks of weight $r$}
\algline{12}{1.4em}{break ties by interval count, then by mask value}
\algline{13}{0pt}{\textbf{end for}}
\end{algorithm}
The transform is correct by induction: after the first $i$ coordinates have been processed, $V_\eta(z)$ is the minimum over masks obtained by clearing any subset of those $i$ bits in $z$. At completion it is the minimum over all submasks. Computing the initial profiles takes $O(2^{m+8})$ binary word-weight evaluations per domain; the transform costs $O(m2^m)$ scalar comparisons. A direct bit-array representation of words gives $O(\lceil n/w\rceil)$ machine-word operations per binary addition or weight evaluation with word size $w$. The algorithm has no random parameters and examines every mixed mask. Its optimality is restricted to the fixed exponents, primitive elements and full linear constituents, not to all $[n,k]$ codes.

\begin{table}[htbp]
\centering\caption{Exact degree-five mixed-subset optimization. Counts give maximizing masks in each domain; the two counts coincide.}\label{tab:profile}
\begin{tabular}{rrrrl}
\toprule
$r$ & $d_0^\star$ & $d_1^\star$ & Count & Selected mask\\
\midrule
1&92&96&14&$[1:1]$\\
2&92&96&91&$[1:2]$\\
3&92&96&363&$[1:3]$\\
4&92&96&986&$[1:4]$\\
5&92&96&1896&$[1:5]$\\
6&92&96&2556&$[1:6]$\\
7&92&96&2242&$[1:7]$\\
8&92&96&1050&$[1:8]$\\
9&92&96&171&$[1:9]$\\
10&92&96&1&$[2:5]\cup[7:10]\cup[12:13]$\\
11&64&64&1365&$[0:10]$\\
12&64&64&455&$[0:11]$\\
13&64&64&105&$[0:12]$\\
14&64&64&15&$[0:13]$\\
15&64&64&1&$[0:14]$\\
\bottomrule
\end{tabular}
\end{table}
Table~\ref{tab:profile} gives the verified distance profile for $1\leq r\leq15$. The $r=10$ mask in \eqref{eq:seedrows} is the unique maximizing mask in both domains. In addition, it excludes all rank-one coefficients by Theorem~\ref{thm:hitting}. Selecting more than ten mixed rows reduces the best distance to 64 in this fixed search space.
For $1\leq r\leq9$, the one-run mixed mask $[1:r]$ gives $[217,8+r,92]$ and $[224,9+r,96]$. These realizations give a range of dimensions with the same minimum distance. Only the improvements listed in Table~\ref{tab:records} are counted as reference-table improvements.

\subsection{Dependence on the Primitive Polynomial}\label{sec:polydep}
For the mixed frequency 9 retain the two complete linear constituents and vary the primitive polynomial of degree 15 and the ten selected mixed powers. There are $\varphi(32767)/15=1800$ polynomials and $\binom{15}{10}=3003$ masks. Conjugation preserves traces. The seven rank tests accept 342 of the 5,405,400 pairs, distributed over 253 polynomials. A rejected mask contains a rank-one coefficient and hence a word of weight 64. Table~\ref{tab:poly} gives all attainable spectra in the accepted class through their incidence counts. In particular, only 15 of the 25 distributions in Theorem~\ref{thm:gap} occur here. The two minimizers of $A_{92}$ have polynomial and mask pairs $(\mathtt{b2f7},\mathtt{73ce})$ and $(\mathtt{b61b},\mathtt{1d7e})$.

\begin{table}[htbp]\centering\small
\caption{Strict degree-five realizations at frequency 9. Runs count only the mixed constituent. Bit $i$ selects power $i$.}\label{tab:poly}
\begin{tabular}{rrrrll}\toprule
$\nu$&Pairs&Min. runs&$A_{92}$&Polynomial&Mask\\\midrule
1&2&3&10200&\texttt{b2f7}&\texttt{73ce}\\
2&4&3&10232&\texttt{b8a1}&\texttt{7e72}\\
3&11&2&10264&\texttt{a0b5}&\texttt{3e3e}\\
4&15&2&10296&\texttt{a5f1}&\texttt{787e}\\
5&32&2&10328&\texttt{8c63}&\texttt{63fc}\\
6&49&2&10360&\texttt{81a1}&\texttt{3fe2}\\
7&51&2&10392&\texttt{8ed3}&\texttt{3fe2}\\
8&52&2&10424&\texttt{9545}&\texttt{39fc}\\
9&40&2&10456&\texttt{88b5}&\texttt{3fb8}\\
10&32&1&10488&\texttt{d19b}&\texttt{1ff8}\\
11&30&2&10520&\texttt{9c67}&\texttt{27fc}\\
12&13&2&10552&\texttt{fd2d}&\texttt{7ef0}\\
13&5&3&10584&\texttt{95e9}&\texttt{37bc}\\
14&2&3&10616&\texttt{c39b}&\texttt{51fe}\\
15&4&3&10648&\texttt{c3ad}&\texttt{7d9c}\\
\bottomrule\end{tabular}\end{table}
The file \path{Strict_217_Spectra/full.csv} also covers both small-field exponent classes and all six large-field classes for each accepted selection. These 4104 presentations count neither equivalence classes nor arbitrary changes of basis.
The matrix $G_0$ above uses three mixed intervals. Choosing the primitive polynomial separately at each degree gives the following five certified single mixed intervals. The endpoints are inclusive and zero based.
\begin{center}
\begin{tabular}{rlll}
\toprule $s$ & Primitive polynomial (hexadecimal) & Mixed interval & $r$\\\midrule
5 & \texttt{0xd19b} & $[3:12]$ &10\\
7 & \texttt{0x21f1b7} & $[4:17]$ &14\\
11 & \texttt{0x20b0b71cf} & $[9:30]$ &22\\
13 & \texttt{0xc0c4ad9ac1} & $[6:31]$ &26\\
17 & \texttt{0xccb30e3f4ee03} & $[6:39]$ &34\\\bottomrule
\end{tabular}
\end{center}
Every polynomial is checked for irreducibility and primitivity, and every element of the forbidden subgroup is tested. These checks establish the five listed cases. Existence with $r=2s$ at every eligible degree remains open. With two full linear constituents each of these single-interval constructions uses three constituent runs. At degree five choose $(\lambda,\mu)=(1,13)$ and constituents $(j,e,I)=(122,15,[3:12]),(31,3,[0:2]),(7,5,[0:4])$. Its extension has $A_{96}=31503$, so the reduced run count does not improve the spectrum of $G_1$. At $s=7,11,13,17$, use $(\lambda,\mu)=(1,3)$ and obtain the exact parameters from Corollary~\ref{cor:main}. A change of primitive polynomial changes the prescribed basis; these results are not optima within the original degree-five basis. The descendant recipes below continue to use the original $G_1$ exclusively.

\subsection{Shortening, Puncturing, and Coordinate Extension}\label{sec:desc}
Let $G$ be a full-rank $k\times n$ generator of minimum distance $d$. Denote its columns by $g_i$. For disjoint index sets $S$ and $P$, first impose $ug_i=0$ for $i\in S$, then delete $S\cup P$. If the columns indexed by $S$ are independent and $|P|<d$, the resulting code has length $n-|S|-|P|$, dimension $k-|S|$, and distance at least $d-|P|$. The following refinement exploits linear dependencies of the parent columns.
\begin{proposition}[Puncturing under column dependencies]\label{prop:dep}
Suppose $g_j+g_{p_1}+g_{p_2}+g_{p_3}=0$, where $j\in S$ and $p_i\notin S$ are distinct. If all three $p_i$ are punctured after shortening on $S$, their combined distance loss is at most two. If the punctured coordinates contain $t$ disjoint such triples, the distance satisfies
\begin{equation}\label{eq:dep}
 d'\geq d-|P|+t.
\end{equation}
\end{proposition}
\begin{proof}
The shortened words satisfy $c_j=0$, hence $c_{p_1}+c_{p_2}+c_{p_3}=0$. An even-weight binary triple contains at most two ones. Count the contributions of the disjoint triples and bound the loss in every other punctured position by one.
\end{proof}
In particular, shortening on one column and puncturing $t$ disjoint dependent triples gives $[n-1-3t,k-1,\geq d-2t]$, whenever the stated rank and dimension conditions hold. More generally, for arbitrary $S,P$, the best bound obtainable from the deleted-coordinate projection is $d-M_{S,P}$, where
\[
 M_{S,P}=\max\{\wt((ug_i)_{i\in P}):ug_j=0,\ j\in S\}.
\]
This quantity can be calculated on the small punctured-coordinate projection, independently of the other coordinates. The parity constraints in Proposition~\ref{prop:dep} give an explicit bound on $M_{S,P}$.

For $G_1$, all 224 columns are distinct and nonzero. We number them from zero, as in Section~\ref{sec:seed}. The identifiers T01--T37 refer to the representatives in Table~\ref{tab:records}. Grouping unordered pairs by their binary sum gives 224 unordered four-column zero-sum sets (each such set contributes three equal-sum pairings). In particular,
\begin{equation}\label{eq:exampledep}
 g_{170}=g_{137}+g_{131}+g_{20}.
\end{equation}
Shorten on coordinates 170 and 208 and puncture 137, 131, 20 and 24. The shortening constraints are independent. The bound in \eqref{eq:dep} gives $[218,17,\geq93]$ rather than the ordinary guarantee $d\geq92$. Exact enumeration yields distance 93 (entry T03 below). Shortening on the same two coordinates and puncturing only the dependent triple gives $[219,17,\geq94]$, with equality verified for entry T04.

\paragraph{\textit{Coordinate extension and minimum-weight supports.}}
Append $e$ columns $A\in\F_2^{k\times e}$ to a generator $G$. The new weight of message $u$ is $\wt(uG)+\wt(uA)$. In particular, distance never decreases, and an increase of at least one holds if and only if $uA\ne0$ for all nonzero $u$ with $\wt(uG)=d$. Let $\mathcal B_d$ be this set of minimum-weight messages. The smallest number of freely chosen extension coordinates that raises distance by at least one is
\begin{equation}\label{eq:extension}
 e^\star=\min_{H}\{\rk H: Hu^{\mathsf T}\ne0\ \forall u\in\mathcal B_d\},
\end{equation}
where $H$ has $k$ columns. The same invariant is the smallest codimension of a linear message subspace disjoint from $\mathcal B_d$. Indeed, the kernel of a feasible $H$ is precisely such a subspace; conversely a subspace is the kernel of a full-row-rank parity-check matrix. This is the elementary duality between linear expurgation and free coordinate extension. The added columns are unrestricted binary columns and need not be trace-evaluation columns.

Equivalently $e^\star=k-\max_{U\cap\mathcal B_d=\varnothing}\dim U$ over linear subspaces. If $m(g)$ counts generator columns equal to $g$, their Walsh transform satisfies $\widehat m(u)=n-2\wt(uG)$. Thus $A_w$ is the number of messages with transform value $n-2w$. For an extension preserving $d$, the new multiplicity is $|\mathcal B_d\cap\ker A^{\mathsf T}|$, identifying messages with their transposes.
For T20, puncturing 14 coordinates of $G_1$ gives a $[210,19,85]$ code. Its parity extension has distance 86. For T37, shortening $G_1$ at coordinates 2 and 185 and appending the column specified in Table~\ref{tab:recipes} gives a $[223,17,96]$ code.

For T34--T36, extension by one, two, or three copies of column 0 of $G_1$ suffices to preserve distance 96 and improves the documented bounds at lengths 225--227. Exact distances remain 96 in each case, with minimum-weight multiplicity 16,804. These operations are classical, and the resulting codes are counted as distinct parameter pairs, not independent algebraic families.

\subsection{Improved Finite-Length Codes}\label{sec:registry}
Table~\ref{tab:records} lists the 37 distinct $(n,k)$ pairs obtained from the parent constructions. A parameter pair is counted once, even if several generator matrices have the same parameters. The table includes $G_1$ itself (T33) and 36 descendants, one obtained by omitting the constant row. The strict parent $G_0$ provides another realization of the parameters of T12. In particular, T12 has lower minimum-weight multiplicity than $G_0$ (6,778 versus 10,392). 

For each code we start with the extension of \eqref{eq:seedrows} and apply the indicated row omission, shortening constraints, punctures and column extensions. We verify its binary rank, enumerate all codewords, count all weight multiplicities, and compare the resulting spectrum with the archived distribution. Writing $g_i$ for row $i$ in this recurrence only, we enumerate the words by $\mathcal L_0=\{0\}$ and $\mathcal L_{i+1}=\mathcal L_i\cup(g_i+\mathcal L_i)$. Full rank implies the union is disjoint. The minimum positive weight gives the exact distance. In total, we enumerate 13,107,200 codewords. The archive includes Python and Magma implementations. Full construction recipes appear in Supplementary Material, Section~\ref{supp:recipes}, and complete spectra and matrices are included in the accompanying archive.

\paragraph{\textit{Definition of the comparison bound.}}
To specify the last column of Table~\ref{tab:records}, consider the elementary descendant bounds from a reported code $[m,t,d_c]$. For a target $(n,k)$ with $k\leq t$, shorten on $h$ independent coordinates ($0\leq h\leq t-k$), then take a dimension-$k$ subcode if necessary. For $n<m-h$, puncturing gives the elementary bound $d_c-(m-h-n)$ if positive. For $n\geq m-h$, zero padding preserves $d_c$; if $d_c$ is odd and at least one extra coordinate is available, appending the parity bit yields $d_c+1$. Define
\begin{equation}\label{eq:deriv}
\begin{aligned}
 b(n,k;m,t,d_c)&=\max_{0\leq h\leq t-k} b_h,\\
 b_h&=\begin{cases}
 d_c-m+h+n,& n<m-h,\\
 d_c+\delta_h,& n\geq m-h,
 \end{cases}
\end{aligned}
\end{equation}
where $\delta_h=\one\{d_c\text{ odd and }n>m-h\}$. We set the bound to zero when $k>t$ or the expression is negative. The column $b_D$ is the maximum of this bound over the 39,010 cyclic database entries of \cite{duplichan,dupdataset}.

\paragraph{\textit{Propagation from the trace parents.}}
For a target with $k\le t$ and even parent distance the best bound in \eqref{eq:deriv} is obtained by taking $h=t-k$. Accordingly write
\[
 \begin{aligned}
 b_1&=b(n,k;224,19,96)=96-\max(0,224-(19-k)-n),\\
 b_0&=b(n,k;217,18,92).
 \end{aligned}
\]
The displayed formula for $b_1$ applies to the targets of Table~\ref{tab:records}, and $b_0=0$ when $k=19$. These bounds compare parameters. Different codes may attain the same bound with different spectra.

The 20 rows T05--T07, T16--T19 and T25--T37 satisfy $d=b_1$. This count includes T33. For T19 a subcode suffices, and for T34--T37 elementary padding gives the guarantee even though the actual recipes use nonzero columns. The other 17 rows exceed $b_1$ for two distinct reasons.
\begin{enumerate}
\item For T01--T04 and T08--T15, Proposition~\ref{prop:dep} certifies the full gain. The three relevant column identities are
\[
 \begin{aligned}
 g_{170}&=g_{14}+g_{29}+g_{208}\\
        &=g_{20}+g_{131}+g_{137}\\
        &=g_{24}+g_{140}+g_{200}.
 \end{aligned}
\]
For T01--T04 the numbers of disjoint punctured triples are $2,1,1,1$ and for T08--T15 they are $3,3,2,2,2,1,1,1$, in order. These equal $d-b_1$ in each case. In particular, shorten at 170 and puncture all three triples for T09, or just the first for T15. The respective bounds $96-9+3=90$ and $96-3+1=94$ are attained by enumeration.
\item For T20--T24 there is no shortening. The parent contains the all-one word, so the deleted-coordinate projection permits the full puncturing loss. The exact distances follow from the spectra of the specified constructions, including the parity extension for T20.
\end{enumerate}
Allowing both parents accounts for six more rows. From $G_0$, shortening once gives the distance guarantee for T01 and taking a subcode gives that for T02. Puncturing two, one or zero positions gives the guarantees for T10, T11 and T12, respectively. Padding gives the guarantee for T13. Thus 11 rows exceed $\max(b_0,b_1)$, namely T03, T04, T08, T09, T14, T15 and T20--T24.

\begin{table}[p]
\centering
\caption{The 37 representatives. Grassl pages were checked on 11--12 December 2026 for 36 rows. For T21 the source is the 4 December 2026 reference snapshot in \cite[Table 4]{kloo}. $d_G$ is the documented Grassl lower bound, $\Delta=d-d_G$, $A_d$ is the exact minimum-weight multiplicity, and $d_K$ is the distance at an overlapping entry of \cite{kloo}. $b_D$ is the maximum of \eqref{eq:deriv} over the 39,010 cyclic codes of \cite{duplichan}. A dash in $d_K$ indicates that the pair $(n,k)$ is absent from \cite{kloo}. Stars mark five values first taken from \cite[Table 4]{kloo}. Rows T20--T25 do not improve the distance reported in \cite{kloo}.}\label{tab:records}
\small\setlength{\tabcolsep}{8.4pt}
\begin{tabular}{rrrrrrrrr}
\toprule
ID&$n$&$k$&$d$&$d_G$&$\Delta$&$A_d$&$d_K$&$b_D$\\
\midrule
T01&216&17&92&$90$&+2&4025&--&84\\
T02&217&17&92&$91$&+1&2298&--&85\\
T03&218&17&93&$92$&+1&2680&--&86\\
T04&219&17&94&$92$&+2&6358&--&87\\
T05&220&17&94&$93$&+1&3644&--&88\\
T06&221&17&95&$94$&+1&3644&--&88\\
T07&222&17&96&$94$&+2&9916&--&88\\
T08&213&18&89&$88$&+1&1746&--&80\\
T09&214&18&90&$88$&+2&4265&--&81\\
T10&215&18&90&$88$&+2&1437&--&82\\
T11&216&18&91&$89$&+2&2817&--&83\\
T12&217&18&92&$90$&+2&6778&--&84\\
T13&218&18&92&$91$&+1&2264&--&85\\
T14&219&18&93&$92$&+1&4536&--&86\\
T15&220&18&94&$92$&+2&10820&--&87\\
T16&221&18&94&$92$&+2&3580&--&88\\
T17&222&18&95&$93$&+2&7176&--&88\\
T18&223&18&96&$94$&+2&17092&--&88\\
T19&224&18&96&$95$&+1&14980&--&88\\
T20&211&19&86&$84^{*}$&+2&651&88&78\\
T21&212&19&86&$84^{*}$&+2&63&88&78\\
T22&213&19&86&$85^{*}$&+1&3&88&79\\
T23&214&19&87&$86^{*}$&+1&22&88&80\\
T24&215&19&88&$86^{*}$&+2&100&88&81\\
T25&216&19&88&$87$&+1&4&88&82\\
T26&217&19&89&$88$&+1&28&--&83\\
T27&218&19&90&$88$&+2&92&--&84\\
T28&219&19&91&$89$&+2&331&--&85\\
T29&220&19&92&$90$&+2&851&--&86\\
T30&221&19&93&$90$&+3&2123&--&87\\
T31&222&19&94&$91$&+3&5183&--&88\\
T32&223&19&95&$92$&+3&12427&--&88\\
T33&224&19&96&$92$&+4&29519&--&88\\
T34&225&19&96&$93$&+3&16804&--&88\\
T35&226&19&96&$94$&+2&16804&--&88\\
T36&227&19&96&$94$&+2&16804&--&88\\
T37&223&17&96&$95$&+1&4702&--&88\\
\bottomrule
\end{tabular}
\end{table}
\clearpage

\subsection{Comparison with Existing Constructions}\label{sec:records}
For 36 entries in Table~\ref{tab:records} the comparison uses the individual Grassl pages checked on 11--12 December 2026. For $(212,19)$, row 34 of \cite[Table 4]{kloo} records 84 as the previous bound and 88 as the achieved distance. T21 has distance 86. Stars identify the five values initially obtained from that publication. Each code exceeds its documented reference lower bound, with the distribution shown below. The two parent length--dimension pairs, $(217,18)$ and $(224,19)$, have reference lower bounds 90 and 92 and upper bounds 98 and 100, respectively \cite{grassl}. Thus the improvement is not a proof of global optimality.
\begin{center}\small
\begin{tabular}{lrrrrr}\toprule
Gain over the dated bound & $+1$ & $+2$ & $+3$ & $+4$ & Total\\\midrule
Number of pairs &13&19&4&1&37\\\bottomrule
\end{tabular}\end{center}

Table~\ref{tab:summary} summarizes the comparison. We use the 38 reported pairs from \cite{kloo} and the 666 distinct improved pairs extracted from the construction log of \cite{duplichan}. The latter log is part of that study's supplementary material \cite{dupdataset}. None of the 37 length--dimension pairs in Table~\ref{tab:records} occurs in the list of 666 pairs. We also inspect all 39,010 entries of the underlying cyclic-code database. It contains 18, 28, and 15 stored codes of dimensions 17, 18, and 19, respectively, although none has one of our 37 length--dimension pairs. The generator-polynomial degree and divisibility by $X^n-1$ are checked for every record; minimum distances of these source codes are taken from the published database. The six overlaps with \cite{kloo} occur at $(n,19)$ for $211\leq n\leq216$. The reported distance in each case is 88. T20--T23 have smaller distances $(86,86,86,87)$ and T24--T25 have equal distance. We retain these six in Table~\ref{tab:records} as reproducible constructions beating the documented Grassl reference, but do not count them as distance improvements relative to that publication.
Maximizing \eqref{eq:deriv} over each reported list shows that 31 codes exceed both bounds. The complete parameter lists and calculations are included in the supplement. Applying the same bound to all 39,010 cyclic entries gives the column $b_D$ in Table~\ref{tab:records}. The differences $d-b_D$ range from 6 to 9. For each row we also construct and enumerate one fixed descendant of a maximizing database entry; these explicit comparison matrices and their complete spectra are supplied in the supplement. These comparisons concern the elementary guarantees and the specified matrices; they do not optimize distances over all shortening or puncturing sets or establish priority over every other construction.

\paragraph{\textit{The six pairs above all four guarantees.}}
Intersecting the 31 pairs above both external list bounds with the 11 above both parent bounds leaves T03, T04, T08, T09, T14 and T15. Two refined constructions suffice to attain all six parameter triples. In the original numbering of $G_1$, puncturing T09 at 161 gives T08, and puncturing T15 at 137 gives T14. Shortening T15 at 0 gives $[219,17,94]$ and subsequently puncturing at 24 gives $[218,17,93]$. The last two codes have the parameters of T04 and T03 but minimum-weight multiplicities $6192$ and $2598$, respectively. The representatives in Table~\ref{tab:records} retain their own recipes and multiplicities. The archive program \path{verify_propagation.py} at the package root checks these additional realizations and the comparisons in \path{Propagation.csv}.

\begin{table}[htbp]
\centering
\caption{Comparison of the 37 parameter pairs. The last row is the intersection of the two preceding tests.}\label{tab:summary}
\begin{tabular}{lr}
\toprule
Criterion & Count\\
\midrule
Above dated references (36 direct, one secondary) &37\\
Equal to the guarantee from $G_1$ &20\\
Above the guarantee from $G_1$ &17\\
\quad Certified by disjoint triples &12\\
\quad Established by enumeration &5\\
Overlaps with 666 reported cyclic-derived pairs &0\\
Overlaps with 38 Kloosterman pairs &6\\
Inferior / equal at overlapping Kloosterman pairs &4 / 2\\
Above both external list guarantees &31\\
Above both trace-parent guarantees &11\\
Above all four guarantees &6\\
\bottomrule
\end{tabular}
\end{table}
Appendix~\ref{sec:kloo} gives a quotient trace representation of the two Kloosterman families. That representation explains how their label constraints fit the general model of Section~\ref{sec:general}. The following comparison instead concerns deletions from one fixed cyclic parent.

\paragraph{\textit{Comparison with punctured cyclic codes.}}\label{sec:amcexample}
Zhang and Zhu \cite[Example~6]{zhangzhu} give a binary $[255,17,112]$ cyclic dual. Number its coordinates modulo 255 in the supplied generator order. Let $d(P)$ be its distance after deleting a set $P$ of 33 coordinates. All such deletions preserve dimension since $33<112$.

\begin{proposition}\label{prop:puncture}
We have $93\le\max_P d(P)\le96$. In the group $\Gamma$ of transformations $i\mapsto ui+t$ with $u=\pm2^j$, $0\le j<8$, the maximum for sets with stabilizer of order at least three is 93. For sets invariant under any nonzero translation it is 92.
\end{proposition}
\begin{proof}
The 1275 minimum supports form two $\Gamma$-orbits. Suppose each meets $P$ in at most 15 points. Let $X$ be the incidence vector of a uniformly randomized image of $P$ under $\Gamma$. For each support representative $S$ use the integer matrix $Q_S$ supplied in \path{Cyclic_Puncturing_Audit/certificate.json}. Then
\[
 F=\E\sum_S\left(\sum_{i\in S}X_i-15\right)\|Q_S X\|^2\le0 .
\]
Put $y_J=\E\prod_{j\in J}X_j$. Expanding with $X_i^2=X_i$ gives one singleton, 19 pair and 699 triple orbits. Subtract the supplied integer multiples of the identities $y_{\{0\}}=33/255$ and $\sum_i y_{J\cup\{i\}}=33y_J$ for singleton and pair representatives. The integer calculation in \path{Cyclic_Puncturing_Audit/verify.py} gives
\[
 F=51913730006688/85+\sum_r c_r y_r,\qquad
 \sum_{c_r<0} c_r=-4737345732 .
\]
As $0\le y_r\le1$, the right side is at least $51913730006688/85-4737345732>0$, a contradiction. Thus one support loses at least 16 points. Conversely, for $H=15\mathbb Z/255\mathbb Z$ the set $(H\cup(5+H))\setminus\{170\}$ is invariant under multiplication by $-2$ and gives $d=93$, $A_{93}=112$.

The translation stabilizer has order dividing both 33 and 255. If nontrivial it has order three, leaving eleven triples to select among 85. Within each triple the parity equals that of the entire word, checked on the generator rows. The retained words are even. Exhaustion of the triple selections with rejection as soon as a support violates the target excludes 94. Taking residues $2,9,10,20,32,50,52,54,56,79,82$ modulo 85 gives 92 with multiplicity 123.

Otherwise the stabilizer embeds in the multiplier group $C_8\times C_2$. Its order is a power of two, so averaging the images of zero modulo 255 gives a common fixed point. Translate this point to zero. A subgroup of order at least four contains $\langle4\rangle$, $\langle-4\rangle$ or $\langle16,-1\rangle$. The orbit-union enumerations in \path{Cyclic_Symmetry_Bounds} exclude distance 94 for all three by testing selections of total size 33. The programs and witness checks are specified in the accompanying README.
\end{proof}
Entry T07 has $[222,17,96]$ and $A_{96}=9916$. It exceeds the dated lower bound 94 and has distance at least that of every such puncturing. Whether a puncturing with distance 96 exists remains unresolved. Deleting the full 34-set $H\cup(5+H)$ and then adjoining parity gives a separate $[222,17,94]$ comparison with $A_{94}=1088$.

\section{Conclusion}\label{sec:conclusion}
The common affine Walsh support limits the number of contributing blocks to $2^{a-1}$ for a fixed nonzero linear coefficient. Together with the rank constraint, this gives exact distances $(2^{a-1}-1)q$ and $(2^{a-1}-1)q-2^{a-1}$ on the extended and unextended domains for odd $s\ge2a-1$. At $(a,s)=(3,5)$ the support calculation raises the extended distance guarantee from 84 to the attained value 96.

With seven blocks and APN labelling, the extended distribution is invariant under the choices in Theorem~\ref{thm:enumerator}. The unextended distribution depends on three dual coefficients. For $s=5$ only one incidence count varies. With $G(z)=z^{12}$ it gives 25 distributions, of which 15 occur in the strict frequency-9 search. The five extended distributions for the 5040 labellings concern a different experiment in which the embedding is fixed and the APN restriction is lifted.

Restricting the blocks gives, in particular, a $[128,18,48]$ code with 496 minimum words. For a partial block the largest nontrivial character sum determines the distance under the hypotheses of Theorem~\ref{thm:partialexact}. Allowing independent block constants gives duals with parameters $[bq,bq-3s-b,6]$ under Theorem~\ref{thm:dual}. Their weight-six counts in Theorem~\ref{thm:six} depend on the triples of image labels.

The seven rank tests separate admissibility in a prescribed basis from existence after a change of basis. A suitable primitive element guarantees a strict interval with logarithmic dimension loss. Allowing a common shift gives loss three, with no guarantee that the interval fits in the prescribed order. The strict certificates at 20 degrees attain mixed dimension $2s$ with separate field choices. Whether a single strict interval attains $2s$ in infinitely many eligible degrees, or in every such degree, remains open.

For fixed block count, the rate of the principal evaluation family tends to zero as $s$ grows. The strict $[217,18,92]$ construction and its $[224,19,96]$ extension give the two parent benchmarks. Among 37 pairs above the dated December 2026 references, 17 exceed the elementary guarantee from the extension and 11 exceed the guarantees from both parents. Six of these 11 also exceed the two external list guarantees. The refined $[214,18,90]$ and $[220,18,94]$ constructions account for all six by propagation. At the six different pairs shared with \cite{kloo}, four distances are smaller and two are equal. In particular, it remains open whether deleting 33 coordinates of the specified cyclic dual can yield distance 96. None of the dated comparisons establishes global optimality.

\section*{Supplementary material and reproducibility}
The appendices and integrated supplement specify the fields, matrix conventions, construction recipes and verification procedures. The Zenodo dataset~\cite{tracecerts} (version 1.0, \href{https://doi.org/10.5281/zenodo.25161436}{doi:10.5281/zenodo.25161436}) contains the generator matrices and complete weight distributions of all 37 codes, dated comparisons, executable programs, a file index and SHA-256 checksums. From the dataset root, run \texttt{bash reproduce.sh} for the Python and C++ checks. The optional Magma implementation is separate. Section~\ref{supp:checks} gives a second puncturing of the cyclic dual with distance 91.

\section*{Use of Generative-AI tools declaration}
The authors used ChatGPT (OpenAI) to assist with deriving and checking character sums and counting arguments, developing and testing enumeration and certificate-verification programs, checking references, and drafting and editing the manuscript.
\clearpage
\appendix

\section{Single-Interval Certificates}\label{app:cert}
Table~\ref{tab:cert} uses separate primitive polynomials for minimum ranks two and three. The leading bit is included and bit $i$ is the coefficient of $X^i$. The root is the residue of $X$. For each prime divisor $p$ of $Q=2^{3s}-1$ the verifier tests $\beta^{Q/p}\ne1$ and verifies the complete factorization using recursive primality witnesses. The full checks also include irreducibility, $\beta^Q=1$ and the seven ranks.
{\small\setlength{\tabcolsep}{3pt}\setlength{\LTpre}{3pt}\setlength{\LTpost}{3pt}
\begin{longtable}{rrl}
\caption{Strict primitive-power intervals, inclusive and zero based.}\label{tab:cert}\\
\toprule $s$&Interval&Primitive polynomial (hexadecimal)\\\midrule\endfirsthead
\toprule $s$&Interval&Primitive polynomial (hexadecimal)\\\midrule\endhead
\multicolumn{3}{l}{Mixed dimension $2s$}\\*
5&$[3:12]$&\texttt{d19b}\\
7&$[4:17]$&\texttt{21f1b7}\\
11&$[9:30]$&\texttt{20b0b71cf}\\
13&$[6:31]$&\texttt{c0c4ad9ac1}\\
17&$[6:39]$&\texttt{ccb30e3f4ee03}\\
19&$[18:55]$&\texttt{373c9f1c269f22f}\\
23&$[8:53]$&\texttt{3a264de53fd5b85fd1}\\
25&$[21:70]$&\texttt{db6118afe0746815833}\\
29&$[27:84]$&\texttt{cc82ea91dfdfa572c25005}\\
31&$[3:64]$&\texttt{335382a807af7abbb6bf31ef}\\
35&$[3:72]$&\texttt{2c9ccbc3ba1fb70825bd0974b95}\\
37&$[7:80]$&\texttt{bef1325fcb582fb7a1bda34741cd}\\
41&$[33:114]$&\texttt{d54e6ed48b81fd196ffc18cd3c9e53b}\\
43&$[3:88]$&\texttt{203a380b15355e8d36863ee14438e62d5}\\
47&$[20:113]$&\texttt{38ade20b6c4b9af6bf18afa405e6eea0fef5}\\
49&$[28:125]$&\texttt{a95b303aedb93ceb3745a69dd9760cdbb536b}\\
53&$[33:138]$&\texttt{cfd7d368b85cfa0c910d99dbcca1ff90bd820bd5}\\
55&$[25:134]$&\texttt{2ba9e6b89a974570009780f10078f96b1abcad3a65}\\
59&$[48:165]$&\texttt{2dd9d3a2e23a314d53a5c5a604c4f6636587187372891}\\
61&$[57:178]$&\texttt{b9612879f32fc64ecfd688cdfc9395ff636012a37d9895}\\
\multicolumn{3}{l}{Mixed dimension $s$}\\*
5&$[3:7]$&\texttt{ee1f}\\
7&$[9:15]$&\texttt{252e7b}\\
11&$[1:11]$&\texttt{28529e2ff}\\
13&$[5:17]$&\texttt{dbca7cf1e5}\\
17&$[32:48]$&\texttt{f7a7b3279bb6f}\\
19&$[11:29]$&\texttt{3f96732083449a3}\\
23&$[1:23]$&\texttt{2f0917d78ccb25f899}\\
25&$[25:49]$&\texttt{a66905c2e74ae04b8e3}\\
29&$[23:51]$&\texttt{84c17a280b5c7abb118fb7}\\
31&$[35:65]$&\texttt{2f848ba024d13cb63ae0eb33}\\
35&$[41:75]$&\texttt{22019daef612c9cef3853542d79}\\
37&$[49:85]$&\texttt{c68566a2f0d4b1a8be0dc8b13c8b}\\
41&$[4:44]$&\texttt{b9677e9176e9ac97f16fbc8a5713843}\\
43&$[62:104]$&\texttt{20a3acee9715cc615ff287e1bdebb06c1}\\
47&$[59:105]$&\texttt{380cf13f0ac0505389f7f8e460d4c689ba33}\\
49&$[47:95]$&\texttt{d13627f2acc3109b7b5ed69ad837c1359ec45}\\
53&$[46:98]$&\texttt{c8522b6186920488c4714c224901a4ec7739e4b3}\\
55&$[30:84]$&\texttt{3d68ad3b1c0ba75704e3c5388cde8a20d1257bcbfd}\\
59&$[73:131]$&\texttt{263f3ed146dbaccfdf71fea17ce0252ae31d9db8578ef}\\
61&$[12:72]$&\texttt{d5a0ec6816dd4a1687ed82b82d4c064ed9e8a37ca27009}\\
\bottomrule
\end{longtable}}

\section{Computational Certificates}\label{app:checks}
The geometric calculation in Proposition~\ref{prop:bdual} also gives an alternative computation of $B$ in larger odd degrees. For $p\in P_0\setminus\{0\}$ let $U_p$ be the span of its entries and let $n(U_p)$ count unordered bases whose $G$-images sum to zero. Let $b(U_p)$ count nonzero directions $S\in U_p$ for which the polar form of the component annihilating the linear part of the derivative in direction $S$ restricts nontrivially to $U_p$. The sign moments of that proof satisfy
\begin{align*}
 K'_0&=M,\quad K'_1=7(q-1)q^2/L,\quad K'_2=21(q-1)q^2/L^2,\\
 K'_3&=q^3 L^{-3}\sum_{p\ne0}n(U_p),\qquad
 K'_4=2q^3 L^{-4}\sum_{p\ne0}b(U_p).
\end{align*}
Indeed the independent image triples correspond to coefficient bases by the inverse transpose change of basis, and the seven image planes give one derivative test per nonzero direction. This uses only the general orthogonality and quadratic identities in that proof. The specialization to dimension five is used to set $n(U_p)=1$ and $b(U_p)=4$. Apply the sign polynomial there, adding $I+J$ central words, $R$ words at $3q$ and the zero word to recover $W_B$.

Within the archive, \path{Unextended_Closed_Forms/} contains the checks for Section~\ref{sec:unextended}. Run \texttt{python check.py} at the package root for the portable supplementary checks. Unless qualified, paths in the main text for additional experiments are relative to \path{evidence/}. The computational parts of Theorems~\ref{thm:gap} and \ref{thm:mono} use the local extension test and normalized planes, respectively. The larger enumeration of 751730688 normalized spaces in \path{Unextended_Spectrum_Audit} is a separate check. It counts marked presentations and uses eight disjoint image systems per space. For the cyclic comparison in Proposition~\ref{prop:puncture} the upper bound uses integer arithmetic. The order-four and translation bounds additionally use exhaustive finite searches. Their source, replay instructions and outputs are in \path{Cyclic_Symmetry_Bounds}. The moment-feasibility test in that directory concerns a relaxation only and does not supply a puncturing attaining 96.

\section{Quotient Trace Representation of Block-Label Codes}\label{sec:kloo}
The construction model \eqref{eq:general} represents coset-constant labels by trace polynomials. 
\begin{lemma}[Quotient trace basis]\label{lem:quotient}
Let $Q_0=2^m-1$, $M\mid Q_0$, $h=Q_0/M$, and $H_0$ the subgroup of order $h$ of $\F_{2^m}^*$. A binary function $f$ on $\F_{2^m}^*$ is constant on cosets of $H_0$ if and only if it has a trace expansion
\begin{equation}\label{eq:quotient}
 f(x)=\sum_{j}\Tr_{e_j}(c_j x^{hj}),
\end{equation}
where $j$ ranges over binary cyclotomic representatives modulo $M$, $e_j$ are their degrees, and $c_j\in\F_{2^{e_j}}$.
\end{lemma}
\begin{proof}
The power map $x\mapsto x^h$ has kernel $H_0$ and image the group of order $M$. For $M=1$ the assertion reduces to constant functions; assume $M>1$ henceforth. A coset-constant function factors through this image. Lemma~\ref{lem:basis}, applied at length $M$, supplies the unique trace expansion of the induced binary function. Conversely $x^{hj}$ is invariant under multiplication by $H_0$, and every such expansion is constant on the cosets.
\end{proof}
The Kloosterman construction of Li, Li and Sun \cite{kloo} evaluates a trace of $ax+b/x$ on a union of triplets within selected multiplicative cosets, adds block labels from a binary linear label code, and appends linear functions of these labels. Let the quotient have size $M$ and let $V$ denote the permitted label subspace (with omitted blocks assigned zero, if necessary). The quotient-trace lemma identifies $V$ with a binary coefficient subspace of the quotient constituents. Add the two Melas-dual constituents of exponents $1$ and $-1$ and restrict the evaluation domain to the prescribed $D$. The auxiliary map evaluates the quotient coefficients to recover the labels and then applies the prescribed linear coordinate map. This realizes the entire construction in \eqref{eq:general}.

\begin{corollary}[Trace representation of the two Kloosterman families]\label{cor:kloo}
For the explicit $m=8$ families in \cite[Sec.~5]{kloo}, put $M=5$, $h=51$, $D\subset\F_{256}^*$. Their parent functions have the form
\begin{equation}\label{eq:kloo}
 \Tr_8(ax+b x^{-1})+\Tr_4(c x^{51})+\epsilon,
\end{equation}
where $a,b\in\F_{256}$, $c\in\F_{16}$, and $\epsilon\in\F_2$. The four full constituents have degrees $8,8,4,1$ (representatives $1,127,51,0$ may be used). The label constraints and auxiliary coordinates of the two families are linear constraints and maps in \eqref{eq:general}.
\end{corollary}
\begin{proof}
The binary cyclotomic cosets modulo 5 are $\{0\}$ and $\{1,2,4,3\}$, hence the quotient expansion consists of a constant and one degree-four term. The quotient map is $x^{51}$, taking values in the order-five subgroup of $\F_{16}^*$. The exponent $127$ belongs to the binary coset of $-1\pmod{255}$, since $2\cdot127\equiv254\pmod{255}$. Trace invariance under squaring permits a coefficient change between these representatives. This establishes \eqref{eq:kloo} and the indicated constituent degrees.

In \cite[Sec.~5.2]{kloo}, four of the five quotient blocks are retained; each has 51 positions. Let the four block labels be $(s_0,s_1,s_2,s_3)$, with the fifth label zero. For dimension 18, the label space consists of even-weight four-bit vectors with $s_3=0$; it has dimension two. For dimension 19, the label space is the full even-weight four-bit code of dimension three. These are linear subspaces of the five-dimensional quotient function space, so their inverse images under Lemma~\ref{lem:quotient} are coefficient subspaces of the degree-four and constant constituents. Delete $t$ selected triplets from the fourth block as in \cite{kloo}, obtaining $|D|=204-3t$. Append either the first $\ell$ terms of the repeated $(s_1,s_2,s_0)$ sequence, or $g$ copies of $s_3$ followed by the first $h'$ terms of repeated $(s_1,s_2,s_3,s_0)$. These maps are linear in the labels and therefore in the quotient coefficients. This reproduces the two families of lengths $204-3t+\ell$ and $204-3t+g+h'$ with dimensions 18 and 19, respectively, under the admissibility hypotheses in that work. The trace representation gives the same codewords in the prescribed coordinate order.
\end{proof}
This corollary establishes containment in the generalized trace-evaluation model. It does not establish containment in our strict subinterval subclass: the quotient label constraints may couple the constant and nonconstant coefficients. The composite-degree rank--Walsh construction uses different constituents and a different distance mechanism. In particular, the parameter pairs with dimension 17 or lengths beyond 216 in Table~\ref{tab:records} are outside the explicitly reported 38 pairs, although this fact does not rule out other choices or extensions of their broader construction.
\clearpage
\setcounter{section}{0}\setcounter{table}{0}\setcounter{equation}{0}
\renewcommand{\thesection}{S\arabic{section}}
\renewcommand{\theHsection}{supp.\arabic{section}}
\renewcommand{\thetable}{S\arabic{table}}
\renewcommand{\theHtable}{supp.\arabic{table}}
\renewcommand{\theequation}{S\arabic{equation}}
\renewcommand{\theHequation}{supp.\arabic{equation}}
\def\sectionname{}

\section*{Supplementary material}
Unless explicitly qualified, paths in Sections~\ref{supp:parent}--\ref{supp:run} are relative to \path{core/}. Run the commands of Section~\ref{supp:run} from that directory. The extended checks of Appendix~\ref{app:checks} are separate. Section~\ref{supp:run} also gives the command for the complete package, to be run at its root.

\section{Conventions and parent construction}\label{supp:parent}
All code dimensions, ranks, and matrix operations are over $\F_2$. A generator file contains one binary row per line, with coordinates written from left to right. Coordinate and row indices start at zero. When a row is stored as an integer, coordinate $j$ is its bit $j$; thus the leftmost matrix entry is the least significant bit. A spectrum file has columns \texttt{weight,multiplicity}, includes the zero word, and omits weights of multiplicity zero.

The field of the parent construction is
\[
 E=\F_2[X]/(X^{15}+X^{10}+X^5+X^4+X^2+X+1).
\]
Let $\alpha$ be the residue of $X$, set $\omega=\alpha^{151}$, and put $\beta_e=\alpha^{32767/(2^e-1)}$. The rows are $\Tr_e(\beta_e^i\omega^{jt})$, $0\leq t<217$, selected in the following displayed order and then in increasing $i$:
\[
 (j,e,I)=(9,15,[2:5]\cup[7:10]\cup[12:13]),\quad
 (31,3,[0:2]),\quad (77,5,[0:4]).
\]
Here $[l:u]$ includes both endpoints. These 18 rows form $G_0$. To form $G_1$, append seven entries to each row: for the $j=31$ rows, copy their first seven entries, for all other rows append zeros. Then append an all-one row of length 224. The archive names these matrices \path{registry/F1_parent.txt} and \path{registry/F2_parent.txt}, respectively.

The verifier reconstructs the field and trace rows independently of the supplied matrix files. It checks that the field generator has order 32767, that the traces are binary, and that the reconstructed matrices agree entry by entry with the files. The two codes have parameters $[217,18,92]$ and $[224,19,96]$. The code generated by $G_0$ is strict in the specified ordered trace basis; $G_1$ is its extension with additional evaluations and a constant row. No strict subinterval property is asserted for $G_1$ itself or for arbitrary descendants in the next section.

\section{Complete descendant recipes}\label{supp:recipes}
This section specifies the operations for all 37 representatives in Table~\ref{tab:records}. Use $G_1$ from Section~\ref{sec:seed}, with columns numbered $0,\ldots,223$ and rows numbered $0,\ldots,18$. In each case the shortening set is applied first, using the stated parent-coordinate indices. To shorten at coordinate $j$, take the first current row with a one at $j$ as a pivot, remove that row and add it modulo two to every other row having a one at $j$. The remaining rows have zero in that coordinate. After imposing all shortening constraints, delete the shortening and puncturing coordinates simultaneously, preserving the original order of the other coordinates. If a row is to be omitted, do so before shortening. For an extension, append the indicated binary column vector. The integer mask $v$ means that row $i$ receives bit $i$ of $v$.

Table~\ref{tab:recipes} gives exact specifications. Denote the ordered list
\begin{multline}\label{eq:longP}
 J_P=(219,20,195,160,104,83,167,\\ 13,207,90,204,26,132)
\end{multline}
and let $J_P[:j]$ denote its first $j$ entries, including the empty set at $j=0$. The appended mask $337544$ is column 0 of $G_1$. For T20 and T37, the last column of Table~\ref{tab:recipes} gives the mask in the surviving row order. For T20 this column is the parity bit. For T34--T36 the entries are repetition counts.
{\small
\footnotesize\setlength{\tabcolsep}{3pt}\begin{longtable}{clp{5.3cm}l}
\caption{Complete descendant recipes. All coordinates refer to the parent $G_1$. A dash denotes no operation. For T34--T36, append the indicated number of copies of parent column 0.}\label{tab:recipes}\\
\toprule ID & Shorten & Puncture / omit & Append\\\midrule
\endfirsthead
\toprule ID & Shorten & Puncture / omit & Append\\\midrule
\endhead
T01&170,208&137,131,20,24,140,200&--\\
T02&170,208&14,20,29,131,137&--\\
T03&170,208&137,131,20,24&--\\
T04&170,208&137,131,20&--\\
T05&170,208&14,29&--\\
T06&170,208&29&--\\
T07&170,208&--&--\\
T08&170&14,20,24,29,131,137,140,161,200,208&--\\
T09&170&14,20,24,29,131,137,140,200,208&--\\
T10&170&14,20,24,29,131,137,140,208&--\\
T11&170&14,20,24,29,131,137,208&--\\
T12&170&14,20,29,131,137,208&--\\
T13&170&14,29,131,137,208&--\\
T14&170&14,29,137,208&--\\
T15&170&14,29,208&--\\
T16&170&29,208&--\\
T17&170&208&--\\
T18&170&--&--\\
T19&--&omit row 18&--\\
T20&--&$J_P[:11]$ and $68,84,126$&261746\\
T21&--&$J_P[:12]$&--\\
T22&--&$J_P[:11]$&--\\
T23&--&$J_P[:10]$&--\\
T24&--&$J_P[:9]$&--\\
T25&--&$J_P[:8]$&--\\
T26&--&$J_P[:7]$&--\\
T27&--&$J_P[:6]$&--\\
T28&--&$J_P[:5]$&--\\
T29&--&89,217,170,68&--\\
T30&--&89,217,170&--\\
T31&--&170,62&--\\
T32&--&170&--\\
T33&--&--&--\\
T34&--&--&1\\
T35&--&--&2\\
T36&--&--&3\\
T37&2,185&--&8756\\
\bottomrule
\end{longtable}
}

\section{Parameters, spectra, and dated comparisons}\label{supp:params}
The following table lists all 37 entries. Their identifiers agree with the main paper and with \path{registry/master_registry.json}. The column LB uses the direct Grassl checks of 11--12 December 2026 except for T21, which uses the 4 December reference value in \cite[Table 4]{kloo}. The gain is $d-\mathrm{LB}$. The coefficient $A_d$ counts minimum-weight words. Complete spectra follow in Section~\ref{sec:allweights}.
\begin{longtable}{lrrrrrr}
\caption{Exact parameters and minimum-weight multiplicities.}\label{tab:params}\\
\toprule ID & $n$ & $k$ & $d$ & LB & Gain & $A_d$\\\midrule
\endfirsthead
\toprule ID & $n$ & $k$ & $d$ & LB & Gain & $A_d$\\\midrule
\endhead
T01 & 216 & 17 & 92 & 90 & 2 & 4025\\
T02 & 217 & 17 & 92 & 91 & 1 & 2298\\
T03 & 218 & 17 & 93 & 92 & 1 & 2680\\
T04 & 219 & 17 & 94 & 92 & 2 & 6358\\
T05 & 220 & 17 & 94 & 93 & 1 & 3644\\
T06 & 221 & 17 & 95 & 94 & 1 & 3644\\
T07 & 222 & 17 & 96 & 94 & 2 & 9916\\
T08 & 213 & 18 & 89 & 88 & 1 & 1746\\
T09 & 214 & 18 & 90 & 88 & 2 & 4265\\
T10 & 215 & 18 & 90 & 88 & 2 & 1437\\
T11 & 216 & 18 & 91 & 89 & 2 & 2817\\
T12 & 217 & 18 & 92 & 90 & 2 & 6778\\
T13 & 218 & 18 & 92 & 91 & 1 & 2264\\
T14 & 219 & 18 & 93 & 92 & 1 & 4536\\
T15 & 220 & 18 & 94 & 92 & 2 & 10820\\
T16 & 221 & 18 & 94 & 92 & 2 & 3580\\
T17 & 222 & 18 & 95 & 93 & 2 & 7176\\
T18 & 223 & 18 & 96 & 94 & 2 & 17092\\
T19 & 224 & 18 & 96 & 95 & 1 & 14980\\
T20 & 211 & 19 & 86 & 84 & 2 & 651\\
T21 & 212 & 19 & 86 & 84 & 2 & 63\\
T22 & 213 & 19 & 86 & 85 & 1 & 3\\
T23 & 214 & 19 & 87 & 86 & 1 & 22\\
T24 & 215 & 19 & 88 & 86 & 2 & 100\\
T25 & 216 & 19 & 88 & 87 & 1 & 4\\
T26 & 217 & 19 & 89 & 88 & 1 & 28\\
T27 & 218 & 19 & 90 & 88 & 2 & 92\\
T28 & 219 & 19 & 91 & 89 & 2 & 331\\
T29 & 220 & 19 & 92 & 90 & 2 & 851\\
T30 & 221 & 19 & 93 & 90 & 3 & 2123\\
T31 & 222 & 19 & 94 & 91 & 3 & 5183\\
T32 & 223 & 19 & 95 & 92 & 3 & 12427\\
T33 & 224 & 19 & 96 & 92 & 4 & 29519\\
T34 & 225 & 19 & 96 & 93 & 3 & 16804\\
T35 & 226 & 19 & 96 & 94 & 2 & 16804\\
T36 & 227 & 19 & 96 & 94 & 2 & 16804\\
T37 & 223 & 17 & 96 & 95 & 1 & 4702\\
\bottomrule
\end{longtable}
For each matrix, \path{registry/verify.py} checks its hash, reconstructs it from the parent and recipe, checks rank, enumerates all codewords, and compares the complete spectrum with the supplied CSV file. The 37 enumerations contain 13,107,200 words in total. Equal parameter triples need not identify equivalent codes: the $[217,18,92]$ parent in Section~\ref{supp:parent} and entry T12 have different minimum-weight multiplicities.

Individual Grassl pages confirmed 36 reference values. For $(212,19)$, the value 84 is taken from Table~4 of Li, Li and Sun, \emph{Record-Breaking Binary Codes From Kloosterman Sums}, arXiv:2612.07669. The five entries initially taken from that table retain that history in the main paper; four were subsequently confirmed directly. The dated values and source URLs appear in \path{reference_data/dated_bounds.csv}. The comparison lists in \path{registry/kloosterman_38.csv} and \path{registry/duplichan_666.csv} are external inputs, not outputs of our verifier. The latter list is from Scott Duplichan, \emph{A Database of Binary Cyclic Codes for Constructions, and 666 Improved Binary Linear Codes}, arXiv:2612.07889; its supplementary dataset is \url{https://zenodo.org/records/24792742}.

We additionally check all 39,010 entries in \texttt{cyclicCodeDatabase.txt} from the same Zenodo release. Its SHA-256 checksum is verified against the published checksum file. Each polynomial has the stated degree $n-k$ and divides $X^n-1$. There are 18 stored codes of dimension 17, 28 of dimension 18, and 15 of dimension 19; none has one of the 37 target length--dimension pairs. Source minimum distances are the exact values reported in that database.

The \texttt{full\_database} task maximizes the elementary descendant guarantee in \eqref{eq:deriv} over every stored entry. The \texttt{fixed\_database\_descendants} task independently checks that maximization over all admissible shortening dimensions, constructs one specified descendant of a maximizing entry for every target, and enumerates all 37 resulting spectra. Their polynomials, source line numbers, recipes, matrices, and spectra are supplied in \path{full_database/}. The main table reports the guaranteed bound $b_D$, not an optimized distance of all possible descendants. For $[217,18,92]$ and $[224,19,96]$, these guarantees are 84 and 88, respectively. All 37 trace-code distances exceed the corresponding guarantees by 6 to 9. The specified descendants also have smaller distance in every row; this finite comparison does not establish superiority over every shortening, puncturing, or combined construction from the database.

There are six direct overlaps with the 38-pair list: four of our distances are smaller and two are equal. Thirty-one entries exceed the elementary descendant guarantees computed from both supplied lists. These comparisons concern the dated tables, reported lists, and specified operations; they do not establish global priority or optimality.

\subsection{Weight multiplicities for the 37 representatives}\label{sec:allweights}
For each identifier the pairs $(w,A_w)$ give the complete positive-weight distribution. In every row $A_0=1$. All unlisted positive weights have multiplicity zero. The same coefficients appear as machine-readable columns in \path{registry/spectra/}.
{\footnotesize
\begin{longtable}{@{}lp{.86\linewidth}@{}}
\toprule Code&Nonzero coefficients $(w,A_w)$\\\midrule\endhead
T01&\raggedright $(92,4025)$, $(94,4636)$, $(96,1255)$, $(100,15488)$, $(102,13256)$, $(104,2616)$, $(108,34538)$, $(110,22400)$, $(112,3382)$, $(116,15816)$, $(118,7480)$, $(120,832)$, $(124,3861)$, $(126,1380)$, $(128,106)$\tabularnewline[4pt]
T02&\raggedright $(92,2298)$, $(94,5406)$, $(96,2212)$, $(100,9544)$, $(102,16720)$, $(104,5096)$, $(108,23052)$, $(110,30300)$, $(112,6968)$, $(116,11304)$, $(118,10976)$, $(120,1848)$, $(124,2954)$, $(126,2134)$, $(128,259)$\tabularnewline[4pt]
T03&\raggedright $(93,2680)$, $(94,3678)$, $(95,1522)$, $(96,2036)$, $(101,10292)$, $(102,11772)$, $(103,4500)$, $(104,4796)$, $(109,23124)$, $(110,22680)$, $(111,7384)$, $(112,7132)$, $(117,10460)$, $(118,9060)$, $(119,2508)$, $(120,2100)$, $(125,2596)$, $(126,1962)$, $(127,470)$, $(128,319)$\tabularnewline[4pt]
T04&\raggedright $(94,6358)$, $(96,3558)$, $(102,22064)$, $(104,9296)$, $(110,45804)$, $(112,14516)$, $(118,19520)$, $(120,4608)$, $(126,4558)$, $(128,789)$\tabularnewline[4pt]
T05&\raggedright $(94,3644)$, $(96,6272)$, $(102,13744)$, $(104,17616)$, $(110,30600)$, $(112,29720)$, $(118,14064)$, $(120,10064)$, $(126,3484)$, $(128,1863)$\tabularnewline[4pt]
T06&\raggedright $(95,3644)$, $(96,6272)$, $(103,13744)$, $(104,17616)$, $(111,30600)$, $(112,29720)$, $(119,14064)$, $(120,10064)$, $(127,3484)$, $(128,1863)$\tabularnewline[4pt]
T07&\raggedright $(96,9916)$, $(104,31360)$, $(112,60320)$, $(120,24128)$, $(128,5347)$\tabularnewline[4pt]
T08&\raggedright $(89,1746)$, $(90,2519)$, $(91,3207)$, $(92,4456)$, $(93,1896)$, $(94,2505)$, $(95,335)$, $(96,428)$, $(97,9113)$, $(98,10717)$, $(99,12619)$, $(100,14259)$, $(101,5247)$, $(102,5707)$, $(103,701)$, $(104,709)$, $(105,25737)$, $(106,26143)$, $(107,26293)$, $(108,25527)$, $(109,8403)$, $(110,7849)$, $(111,815)$, $(112,753)$, $(113,14427)$, $(114,12623)$, $(115,10777)$, $(116,9305)$, $(117,2493)$, $(118,2089)$, $(119,175)$, $(120,143)$, $(121,4273)$, $(122,3294)$, $(123,2400)$, $(124,1749)$, $(125,393)$, $(126,282)$, $(127,22)$, $(128,14)$\tabularnewline[4pt]
T09&\raggedright $(90,4265)$, $(92,7663)$, $(94,4401)$, $(96,763)$, $(98,19830)$, $(100,26878)$, $(102,10954)$, $(104,1410)$, $(106,51880)$, $(108,51820)$, $(110,16252)$, $(112,1568)$, $(114,27050)$, $(116,20082)$, $(118,4582)$, $(120,318)$, $(122,7567)$, $(124,4149)$, $(126,675)$, $(128,36)$\tabularnewline[4pt]
T10&\raggedright $(90,1437)$, $(91,2828)$, $(92,4209)$, $(93,3454)$, $(94,3443)$, $(95,958)$, $(96,763)$, $(98,6596)$, $(99,13234)$, $(100,15010)$, $(101,11868)$, $(102,8472)$, $(103,2482)$, $(104,1410)$, $(106,17286)$, $(107,34594)$, $(108,28788)$, $(109,23032)$, $(110,12678)$, $(111,3574)$, $(112,1568)$, $(114,9012)$, $(115,18038)$, $(116,11118)$, $(117,8964)$, $(118,3552)$, $(119,1030)$, $(120,318)$, $(122,2533)$, $(123,5034)$, $(124,2315)$, $(125,1834)$, $(126,527)$, $(127,148)$, $(128,36)$\tabularnewline[4pt]
T11&\raggedright $(91,2817)$, $(92,3961)$, $(93,3430)$, $(94,4672)$, $(95,953)$, $(96,1259)$, $(99,13240)$, $(100,15640)$, $(101,11920)$, $(102,13176)$, $(103,2488)$, $(104,2608)$, $(107,34642)$, $(108,34466)$, $(109,23020)$, $(110,22424)$, $(111,3586)$, $(112,3382)$, $(115,17968)$, $(116,15760)$, $(117,8928)$, $(118,7528)$, $(119,1008)$, $(120,840)$, $(123,5061)$, $(124,3901)$, $(125,1854)$, $(126,1352)$, $(127,157)$, $(128,102)$\tabularnewline[4pt]
T12&\raggedright $(92,6778)$, $(94,8102)$, $(96,2212)$, $(100,28880)$, $(102,25096)$, $(104,5096)$, $(108,69108)$, $(110,45444)$, $(112,6968)$, $(116,33728)$, $(118,16456)$, $(120,1848)$, $(124,8962)$, $(126,3206)$, $(128,259)$\tabularnewline[4pt]
T13&\raggedright $(92,2264)$, $(93,4514)$, $(94,5396)$, $(95,2706)$, $(96,2212)$, $(100,9616)$, $(101,19264)$, $(102,16760)$, $(103,8336)$, $(104,5096)$, $(108,23040)$, $(109,46068)$, $(110,30240)$, $(111,15204)$, $(112,6968)$, $(116,11248)$, $(117,22480)$, $(118,11016)$, $(119,5440)$, $(120,1848)$, $(124,2984)$, $(125,5978)$, $(126,2124)$, $(127,1082)$, $(128,259)$\tabularnewline[4pt]
T14&\raggedright $(93,4536)$, $(94,6284)$, $(95,2680)$, $(96,3592)$, $(101,19200)$, $(102,22256)$, $(103,8416)$, $(104,9200)$, $(109,46128)$, $(110,45672)$, $(111,15120)$, $(112,14600)$, $(117,22464)$, $(118,19504)$, $(119,5472)$, $(120,4592)$, $(125,5976)$, $(126,4588)$, $(127,1080)$, $(128,783)$\tabularnewline[4pt]
T15&\raggedright $(94,10820)$, $(96,6272)$, $(102,41456)$, $(104,17616)$, $(110,91800)$, $(112,29720)$, $(118,41968)$, $(120,10064)$, $(126,10564)$, $(128,1863)$\tabularnewline[4pt]
T16&\raggedright $(94,3580)$, $(95,7240)$, $(96,6272)$, $(102,13872)$, $(103,27584)$, $(104,17616)$, $(110,30600)$, $(111,61200)$, $(112,29720)$, $(118,13936)$, $(119,28032)$, $(120,10064)$, $(126,3548)$, $(127,7016)$, $(128,1863)$\tabularnewline[4pt]
T17&\raggedright $(95,7176)$, $(96,9916)$, $(103,27712)$, $(104,31360)$, $(111,61200)$, $(112,60320)$, $(119,27904)$, $(120,24128)$, $(127,7080)$, $(128,5347)$\tabularnewline[4pt]
T18&\raggedright $(96,17092)$, $(104,59072)$, $(112,121520)$, $(120,52032)$, $(128,12427)$\tabularnewline[4pt]
T19&\raggedright $(96,14980)$, $(104,55104)$, $(112,121520)$, $(120,56000)$, $(128,14539)$\tabularnewline[4pt]
T20&\raggedright $(86,651)$, $(88,5192)$, $(90,11963)$, $(92,9807)$, $(94,7374)$, $(96,26947)$, $(98,45988)$, $(100,28896)$, $(102,23426)$, $(104,75830)$, $(106,97728)$, $(108,45318)$, $(110,19264)$, $(112,41260)$, $(114,39875)$, $(116,14344)$, $(118,6779)$, $(120,12306)$, $(122,8989)$, $(124,2243)$, $(126,106)$, $(210,1)$\tabularnewline[4pt]
T21&\raggedright $(86,63)$, $(87,511)$, $(88,1716)$, $(89,3765)$, $(90,5941)$, $(91,7001)$, $(92,5919)$, $(93,3357)$, $(94,1929)$, $(95,3890)$, $(96,9946)$, $(97,18076)$, $(98,24096)$, $(99,24596)$, $(100,18001)$, $(101,9142)$, $(102,5688)$, $(103,12796)$, $(104,29953)$, $(105,47938)$, $(106,55638)$, $(107,47938)$, $(108,29953)$, $(109,12796)$, $(110,5688)$, $(111,9142)$, $(112,18001)$, $(113,24596)$, $(114,24096)$, $(115,18076)$, $(116,9946)$, $(117,3890)$, $(118,1929)$, $(119,3357)$, $(120,5919)$, $(121,7001)$, $(122,5941)$, $(123,3765)$, $(124,1716)$, $(125,511)$, $(126,63)$, $(212,1)$\tabularnewline[4pt]
T22&\raggedright $(86,3)$, $(87,172)$, $(88,935)$, $(89,2798)$, $(90,5046)$, $(91,7018)$, $(92,7032)$, $(93,4447)$, $(94,1850)$, $(95,1997)$, $(96,6221)$, $(97,14370)$, $(98,22336)$, $(99,25944)$, $(100,22542)$, $(101,12778)$, $(102,5160)$, $(103,6178)$, $(104,19650)$, $(105,40298)$, $(106,55368)$, $(107,55368)$, $(108,40298)$, $(109,19650)$, $(110,6178)$, $(111,5160)$, $(112,12778)$, $(113,22542)$, $(114,25944)$, $(115,22336)$, $(116,14370)$, $(117,6221)$, $(118,1997)$, $(119,1850)$, $(120,4447)$, $(121,7032)$, $(122,7018)$, $(123,5046)$, $(124,2798)$, $(125,935)$, $(126,172)$, $(127,3)$, $(213,1)$\tabularnewline[4pt]
T23&\raggedright $(87,22)$, $(88,382)$, $(89,1726)$, $(90,4083)$, $(91,6520)$, $(92,7681)$, $(93,5926)$, $(94,2464)$, $(95,1110)$, $(96,3083)$, $(97,10048)$, $(98,19302)$, $(99,25520)$, $(100,26314)$, $(101,18032)$, $(102,6996)$, $(103,2964)$, $(104,9602)$, $(105,29804)$, $(106,51164)$, $(107,58800)$, $(108,51164)$, $(109,29804)$, $(110,9602)$, $(111,2964)$, $(112,6996)$, $(113,18032)$, $(114,26314)$, $(115,25520)$, $(116,19302)$, $(117,10048)$, $(118,3083)$, $(119,1110)$, $(120,2464)$, $(121,5926)$, $(122,7681)$, $(123,6520)$, $(124,4083)$, $(125,1726)$, $(126,382)$, $(127,22)$, $(214,1)$\tabularnewline[4pt]
T24&\raggedright $(88,100)$, $(89,851)$, $(90,2725)$, $(91,5779)$, $(92,8061)$, $(93,6959)$, $(94,3669)$, $(95,1266)$, $(96,1399)$, $(97,5314)$, $(98,14226)$, $(99,24794)$, $(100,29062)$, $(101,22398)$, $(102,10686)$, $(103,3304)$, $(104,4170)$, $(105,16344)$, $(106,39708)$, $(107,61328)$, $(108,61328)$, $(109,39708)$, $(110,16344)$, $(111,4170)$, $(112,3304)$, $(113,10686)$, $(114,22398)$, $(115,29062)$, $(116,24794)$, $(117,14226)$, $(118,5314)$, $(119,1399)$, $(120,1266)$, $(121,3669)$, $(122,6959)$, $(123,8061)$, $(124,5779)$, $(125,2725)$, $(126,851)$, $(127,100)$, $(215,1)$\tabularnewline[4pt]
T25&\raggedright $(88,4)$, $(89,269)$, $(90,1588)$, $(91,4341)$, $(92,7644)$, $(93,8427)$, $(94,5088)$, $(95,1771)$, $(96,609)$, $(97,2318)$, $(98,8996)$, $(99,20246)$, $(100,29888)$, $(101,27946)$, $(102,15820)$, $(103,4946)$, $(104,1434)$, $(105,7080)$, $(106,25852)$, $(107,53728)$, $(108,68296)$, $(109,53728)$, $(110,25852)$, $(111,7080)$, $(112,1434)$, $(113,4946)$, $(114,15820)$, $(115,27946)$, $(116,29888)$, $(117,20246)$, $(118,8996)$, $(119,2318)$, $(120,609)$, $(121,1771)$, $(122,5088)$, $(123,8427)$, $(124,7644)$, $(125,4341)$, $(126,1588)$, $(127,269)$, $(128,4)$, $(216,1)$\tabularnewline[4pt]
T26&\raggedright $(89,28)$, $(90,651)$, $(91,2815)$, $(92,6453)$, $(93,9139)$, $(94,7009)$, $(95,2813)$, $(96,611)$, $(97,510)$, $(98,4306)$, $(99,14322)$, $(100,27614)$, $(101,32482)$, $(102,22318)$, $(103,8174)$, $(104,1378)$, $(105,1568)$, $(106,12728)$, $(107,39552)$, $(108,67672)$, $(109,67672)$, $(110,39552)$, $(111,12728)$, $(112,1568)$, $(113,1378)$, $(114,8174)$, $(115,22318)$, $(116,32482)$, $(117,27614)$, $(118,14322)$, $(119,4306)$, $(120,510)$, $(121,611)$, $(122,2813)$, $(123,7009)$, $(124,9139)$, $(125,6453)$, $(126,2815)$, $(127,651)$, $(128,28)$, $(217,1)$\tabularnewline[4pt]
T27&\raggedright $(90,92)$, $(91,1464)$, $(92,4657)$, $(93,8800)$, $(94,9207)$, $(95,4240)$, $(96,1059)$, $(98,1038)$, $(99,8200)$, $(100,21462)$, $(101,34560)$, $(102,30282)$, $(103,12888)$, $(104,2674)$, $(106,3328)$, $(107,22360)$, $(108,57272)$, $(109,77120)$, $(110,57272)$, $(111,22360)$, $(112,3328)$, $(114,2674)$, $(115,12888)$, $(116,30282)$, $(117,34560)$, $(118,21462)$, $(119,8200)$, $(120,1038)$, $(122,1059)$, $(123,4240)$, $(124,9207)$, $(125,8800)$, $(126,4657)$, $(127,1464)$, $(128,92)$, $(218,1)$\tabularnewline[4pt]
T28&\raggedright $(91,331)$, $(92,2692)$, $(93,7692)$, $(94,10332)$, $(95,6708)$, $(96,1764)$, $(99,2464)$, $(100,13824)$, $(101,32000)$, $(102,36960)$, $(103,21152)$, $(104,4704)$, $(107,7120)$, $(108,37544)$, $(109,76856)$, $(110,76856)$, $(111,37544)$, $(112,7120)$, $(115,4704)$, $(116,21152)$, $(117,36960)$, $(118,32000)$, $(119,13824)$, $(120,2464)$, $(123,1764)$, $(124,6708)$, $(125,10332)$, $(126,7692)$, $(127,2692)$, $(128,331)$, $(219,1)$\tabularnewline[4pt]
T29&\raggedright $(92,851)$, $(93,5184)$, $(94,10752)$, $(95,9600)$, $(96,3132)$, $(100,5232)$, $(101,24000)$, $(102,41472)$, $(103,31552)$, $(104,8848)$, $(108,14704)$, $(109,60736)$, $(110,92160)$, $(111,60736)$, $(112,14704)$, $(116,8848)$, $(117,31552)$, $(118,41472)$, $(119,24000)$, $(120,5232)$, $(124,3132)$, $(125,9600)$, $(126,10752)$, $(127,5184)$, $(128,851)$, $(220,1)$\tabularnewline[4pt]
T30&\raggedright $(93,2123)$, $(94,9248)$, $(95,12576)$, $(96,5572)$, $(101,11264)$, $(102,38784)$, $(103,44416)$, $(104,16640)$, $(109,29936)$, $(110,91584)$, $(111,91584)$, $(112,29936)$, $(117,16640)$, $(118,44416)$, $(119,38784)$, $(120,11264)$, $(125,5572)$, $(126,12576)$, $(127,9248)$, $(128,2123)$, $(221,1)$\tabularnewline[4pt]
T31&\raggedright $(94,5183)$, $(95,14552)$, $(96,9784)$, $(102,24240)$, $(103,55456)$, $(104,31408)$, $(110,60456)$, $(111,122128)$, $(112,60456)$, $(118,31408)$, $(119,55456)$, $(120,24240)$, $(126,9784)$, $(127,14552)$, $(128,5183)$, $(222,1)$\tabularnewline[4pt]
T32&\raggedright $(95,12427)$, $(96,17092)$, $(103,52032)$, $(104,59072)$, $(111,121520)$, $(112,121520)$, $(119,59072)$, $(120,52032)$, $(127,17092)$, $(128,12427)$, $(223,1)$\tabularnewline[4pt]
T33&\raggedright $(96,29519)$, $(104,111104)$, $(112,243040)$, $(120,111104)$, $(128,29519)$, $(224,1)$\tabularnewline[4pt]
T34&\raggedright $(96,16804)$, $(97,12715)$, $(104,59648)$, $(105,51456)$, $(112,121520)$, $(113,121520)$, $(120,51456)$, $(121,59648)$, $(128,12715)$, $(129,16804)$, $(225,1)$\tabularnewline[4pt]
T35&\raggedright $(96,16804)$, $(98,12715)$, $(104,59648)$, $(106,51456)$, $(112,121520)$, $(114,121520)$, $(120,51456)$, $(122,59648)$, $(128,12715)$, $(130,16804)$, $(226,1)$\tabularnewline[4pt]
T36&\raggedright $(96,16804)$, $(99,12715)$, $(104,59648)$, $(107,51456)$, $(112,121520)$, $(115,121520)$, $(120,51456)$, $(123,59648)$, $(128,12715)$, $(131,16804)$, $(227,1)$\tabularnewline[4pt]
T37&\raggedright $(96,4702)$, $(97,4910)$, $(104,16088)$, $(105,15624)$, $(112,30156)$, $(113,30420)$, $(120,11864)$, $(121,11912)$, $(128,2725)$, $(129,2670)$\tabularnewline[4pt]
\bottomrule\end{longtable}}

\section{All 5040 label permutations and degree-five checks}\label{supp:perm}
This computation verifies Proposition~\ref{prop:classify} on the finite relabelling classification. Use $K=\F_2[X]/(X^5+X^2+1)$ and $A=\F_2[X]/(X^3+X+1)$, with their polynomial coordinate bases. The embedding sends the three coordinates of $A$ to the first three coordinates of $K$. The within-fiber permutation is $y^{13}$, with inverse $z^{12}$. Every permutation of the seven nonzero labels is included, while zero is fixed.

The script \path{classification/spectral_relabeling_audit.py} enumerates the 35 four-element subsets, computes their dual weight-four contributions, and then enumerates all $7!$ label permutations. The resulting class sizes are
\[
2352,\quad1848,\quad504,\quad168,\quad168,
\]
corresponding to $A_{96}=29519+496b$, $b=0,1,2,3,4$. The associated dual weight-four counts are $224+62b$. The script asserts the complete class distribution and the total 5040.

For each class, the script \path{classification/verify_spectral_representatives.py} constructs a representative matrix, checks its rank, enumerates its $2^{19}$ words and verifies its complete spectrum. It also independently counts dual words of weight four by collisions of sums of pairs of generator columns. These checks establish the stated classification in the fixed embedding.

The separate \texttt{character\_geometry} task checks the finite geometric step in Theorem~\ref{thm:enumerator}. It enumerates all 35 four-subsets of the seven nonzero binary three-vectors. For each of the 28 nonplane sets and all 16 sign assignments, the eight absolute character sums have multiplicities one at 4, four at 2, and three at 0. It also checks the derivatives of all 5040 zero-fixing permutations, finds 1344 APN permutations, and tests all seven hyperplane preimages of each.

\paragraph{\textit{Degree-five incidence classification.}}
The remaining paths in this section start at the package root. In \path{evidence/Incidence_Gap_947/}, the program \path{short.py} checks all 25 rows of \path{witnesses.txt} and the exclusion argument of Theorem~\ref{thm:gap}. A row gives $\nu$, four further basis vectors of $P_0$ after $e=(1,\alpha,\alpha^2)$, and an image-system index. The tensor $(a,b,c)$ is encoded by $a+32b+1024c$ in polynomial bits. A triple $D$ has mask $\sum_{i\in D}2^i$. The eight systems are ordered lexicographically by their sorted mask lists, starting at zero. The independent program \path{evidence/Unextended_Spectrum_Audit/audit.py} reconstructs the 25 codes and checks their full spectra.

For the exhaustive alternative, normalize any nonzero tensor to $e$ and transport the labelling system as in Theorem~\ref{thm:gap}. Projection onto the first coordinate identifies the five-space with $K$. Thus the vectors above $1,2,4,8,16$ specify it uniquely, and the one above $1$ is fixed. The program \path{classify.cpp} in \path{evidence/Unextended_Spectrum_Audit/} tries all remaining pairs of field coordinates for each new basis vector. A branch is rejected precisely when a nonzero partial sum has dependent entries, a violation that persists under extension. All eight systems are evaluated on each of the $751730688$ surviving spaces. The histogram counts normalized presentations with marked systems. It provides a second verification of the attainable set of $\nu$, independently of the small-defect reduction.

\paragraph{\textit{Monomial and coset checks.}}
For each exponent representative and image system in Theorem~\ref{thm:mono}, the minima and multiplicities are recorded in \path{evidence/Monomial_Distance_Classification/counts.csv}. Here the 30 systems are ordered by sorted lists of sorted triples, starting at zero. The system and the plane normal $(1,\alpha,\alpha^2)$ specify a witness for each endpoint. Any labelling inducing the system suffices. The program \path{evidence/Section4_Replay/replay.py} independently evaluates all $32$ values of $v$ for every map of each representative plane. It also checks the five extended spectra of Proposition~\ref{prop:classify} in their specified embedding and the rank-three argument of Theorem~\ref{thm:cosets} at $s=5$ for $G(z)=z^{12}$. The latter check covers all $31\cdot30\cdot28$ injective maps and eight APN image systems. The proof for arbitrary admissible degrees is analytical.

\section{Strict subinterval certificates}\label{supp:strict}
The script \path{registry/verify_theory_examples.py} verifies the three multi-interval selections in Table~\ref{tab:masks}. It checks the primitive polynomial, the selected dimension, and the support of every element of the forbidden rank-one subgroup.

For the five examples in Section~\ref{sec:polydep} with a single mixed interval of dimension $2s$, \path{intervals/check_one_interval.py} independently tests irreducibility, primitivity, and subgroup avoidance. Its inputs are:
\begin{center}
\begin{tabular}{rll}
\toprule $s$ & Primitive polynomial (hexadecimal) & Mixed interval\\\midrule
5 & \texttt{0xd19b} & $[3:12]$\\
7 & \texttt{0x21f1b7} & $[4:17]$\\
11 & \texttt{0x20b0b71cf} & $[9:30]$\\
13 & \texttt{0xc0c4ad9ac1} & $[6:31]$\\
17 & \texttt{0xccb30e3f4ee03} & $[6:39]$\\\bottomrule
\end{tabular}
\end{center}
A hexadecimal polynomial includes its leading coefficient. The mixed interval has dimension $2s$. For the support test, generate the subgroup of order $7(2^s-1)$ inside $\F_{2^{3s}}^*$ and verify that each of its elements has at least one nonzero polynomial-basis coefficient outside the selected interval. The program also enumerates the degree-five spectra for its listed exponent choices. The length-224 extension of its degree-five single-interval code has $A_{96}=31503$, whereas $G_1$, obtained from three mixed intervals, has $A_{96}=29519$.

\section{Additional finite checks}\label{supp:checks}
The \texttt{support\_representation} task checks the main paper's correspondence with the general support construction. It constructs the selector and mixed component functions on the full 256-point binary domain, restricts to the 224-point selector support, and checks the original $G_1$ entry by entry after an explicit row reordering. It also checks row-space equality for the explicit APN- and linear-labelled representatives and enumerates all $2^{19}$ words in each code. Exhausting all 2047 nonzero components and all 256 Walsh frequencies verifies vectorial nonlinearity 32 in each case. The equal nonlinearity but different spectra illustrate why a generic nonlinearity bound does not determine the enumerator. The unextended strict-basis certificate remains the separate test in Section~\ref{supp:strict}.

The \texttt{theory\_examples} task recomputes the exact mixed-row optimization, all 33 distances of the nested partial-fiber example, and the degree-five dual examples. For the dual codes, it checks the parity-check ranks, even parity in every fiber, distinct nonzero columns, and the absence of collisions between sums of two distinct columns. The parent-coordinate set $\{0,7,14,35,91,133\}$ gives a weight-six dual word for each of the three high-rate examples. These checks establish exact distance six without enumerating a high-dimensional dual code.

The \texttt{uniform\_map\_space} task verifies that the selected strict coefficient space has 217 rank-two maps and 806 rank-three maps, that each pair evaluation is bijective, and that composition with every nonzero binary functional gives the required uniform restriction counts. It also enumerates the parent $G_1$ and compares its spectrum with Theorem~\ref{thm:enumerator}.

The task \texttt{length\_896} constructs the length-896 matrix and enumerates all $2^{25}$ words by compiling and running \path{classification/verify_nine_weight.cpp}. A separate Python formula check compares the resulting spectrum with the enumerator theorem. The \texttt{explicit\_small\_cases} task verifies the length-24 example and its self-duality, and the explicit length-217 and length-224 evaluation examples.

For the fixed comparisons, the \texttt{matched\_comparisons} task reconstructs the cyclic parent $[255,17,112]$ of Zhang and Zhu (doi:10.3934/amc.2025058), applies the supplied 33-coordinate puncturing, and verifies $[222,17,91]$. It compares this with entry T07, $[222,17,96]$. It also verifies the supplied norm-construction example from Xiang and Song (doi:10.3934/amc.2026017): a $[231,10,104]$ parent and its specified $[224,10,99]$ puncturing. The selected ten mixed rows of our explicit representative give $[224,10,96]$, so that example favors the competing construction. Both comparisons use fixed supplied puncturing sets, not claims about optimal puncturing.

\section{Running the verification}\label{supp:run}
For the commands in this section, use Python 3.10 or later. The Python scripts in the core suite require only the standard library. Full verification additionally requires \texttt{g++} with C++17 support. Magma is optional and its script is supplied as a separate implementation; it is not executed by the runner.
\begin{verbatim}
python verify_all.py --quick
python verify_all.py --full
\end{verbatim}
The quick check verifies the manifest, reconstruction and rank of all 37 matrices, and consistency of the stored spectra. It does not recompute the spectra. The full check runs all twelve computational tasks. Each task runs in a temporary copy, preserving the supplied data. Logs and measured running times are written to \path{verification_logs/}. To repeat the two principal finite checks separately, use
\begin{verbatim}
python verify_all.py --full --task registry
python verify_all.py --full --task permutation_classification
\end{verbatim}
The package-wide checks also use NumPy, SymPy and native programs. From the package root, follow \path{README.md} to install the pinned dependencies and run \texttt{bash reproduce.sh} to regenerate the registry and run the computational checks. The manuscript source is distributed separately. Checksums verify file integrity only.

The README specifies the task-to-claim mapping and the execution environment used for the supplied logs. Detailed bit-level procedures are retained in \texttt{Verification\_Methods.md}. External table bounds are dated inputs: neither command fetches current tables or proves global distance optimality.

\end{document}